\documentclass[letterpaper,11pt]{article}
\usepackage[margin=1in]{geometry}
\usepackage{authblk}
\usepackage{needspace}
\usepackage{flafter}
\usepackage{float}
\usepackage{tikz}
\usepackage{amsmath,amssymb,amsthm,mathtools,booktabs,microtype}
\usepackage[square,numbers]{natbib}
\usepackage[hidelinks]{hyperref}
\usepackage[capitalize,noabbrev]{cleveref}
\hypersetup{pdftitle={The Complexity of Discrete Colonel Blotto Games},pdfauthor={Martin Bichler, Abheek Ghosh}}
\newtheorem{theorem}{Theorem}[section]
\newtheorem{lemma}[theorem]{Lemma}
\newtheorem{corollary}[theorem]{Corollary}
\newcommand{\eps}{\varepsilon}
\newcommand{\BR}{\operatorname{BR}}

\newcommand{\E}{\mathbb E}
\newcommand{\ind}{\mathbf 1}
\newcommand{\clip}[1]{\left[#1\right]_0^1}
\newcommand{\poly}{\operatorname{poly}}
\DeclareMathOperator*{\argmax}{arg\,max}
\title{The Complexity of Discrete Colonel Blotto Games\\[0.2em]
  {\normalsize\itshape Working Paper}}
\author{Martin Bichler, Abheek Ghosh}
\affil{Technical University of Munich\\
  \nolinkurl{{m.bichler,abheek.ghosh}@tum.de}
}
\date{}
\begin{document}
\maketitle
\begin{abstract}
In a discrete Colonel Blotto game, players allocate budgets of indivisible troops across $m$ battlefields.
On each battlefield, the player who sends the most troops earns her value for it, with ties broken uniformly at random.
In the two-player case with common battlefield values, prior work gave a polynomial-time algorithm for computing an exact mixed Nash equilibrium.
In the multiplayer case with player-specific values, later work established PPAD-hardness at inverse-polynomial accuracy.
It remained open whether hardness already holds (i) for two players with player-specific values or (ii) for more than two players with common values.
We resolve both questions.
\begin{itemize}
\item With two players and player-specific values, computing an $m^{-\gamma}$-Nash equilibrium is PPAD-complete for every rational constant $\gamma > 0$, even when the budgets are equal.
\item For three players with common values and unequal budgets, computing an $m^{-\gamma}$-Nash equilibrium is also PPAD-complete for every such $\gamma$.
\item With player-specific values and a constant number of players, we compute an $\eps$-well-supported Nash equilibrium in deterministic polynomial time for arbitrary budgets and every constant $\eps>0$.
When the number of players can grow, we use the PCP-for-PPAD theorem to show that computing an $\eps_0$-Nash equilibrium is PPAD-complete for some constant $\eps_0>0$, even when every player has three troops.
\item With common values and arbitrary budgets, we can compute an $\eps$-well-supported Nash equilibrium in deterministic polynomial time for every constant $\eps>0$ and any number of players.
When the budgets are equal, we compute a symmetric $\eps$-well-supported Nash equilibrium in time polynomial in the input length and $\log(1/\eps)$.
\end{itemize}
Together, these imply a classification of the complexity of computing an $\eps$-Nash equilibrium for all combinations of four parameters: the number of players (two, any larger constant, or unrestricted), battlefield values (common or player-specific), budgets (equal or allowed to differ), and the error $\eps$ (constant, inverse-polynomial, or inverse-exponential).
\end{abstract}

\newpage
\section{Introduction}\label{sec:intro}
The Colonel Blotto game is a classical model of competition with budget constraints.
Players have limited resources and distribute them across multiple battlefields.
On each battlefield, the player who allocates the most resources wins and earns her value for that battlefield.
If several players tie for the win, each earns an equal share of her value.
Each player's payoff is the sum of her earnings across battlefields.
The model originates in Borel's work on games of strategy and the subsequent formulation of Gross and Wagner~\cite{borel1921theorie,borel1938applications,gross1950continuous}.
It has since been used to model electoral competition~\cite{myerson1993incentives,laslier2002distributive,klumpp2019dynamics,boix2021multiplayer}, advertising allocation~\cite{friedman1958game}, security allocation~\cite{schwartz2014heterogeneous,ferdowsi2017colonel,afiouni2026colonel}, research and development competition~\cite{ewerhart2021class,kovenock2021generalizations}, and other forms of strategic resource allocation~\cite{golman2009general}.

The algorithmic literature primarily focuses on the discrete model with two players and common battlefield values, where both players have the same value for each battlefield (see, e.g., \cite{ahmadinejad2019duels,behnezhad2023fast,beaglehole2023sampling,kontogiannis2025efficient}).
In the discrete model, each player has an integer budget of indivisible troops.
A pure strategy, called an allocation, distributes these troops across the battlefields, and a player's bid on a battlefield is the number of troops she sends there.
This model has two features that make it interesting from an algorithmic point of view.
On the one hand, the strategy space is large: the number of allocations can be exponential in the number of battlefields.
On the other hand, the payoff structure is simple.
Payoffs are additive over battlefields, and the outcome on each battlefield depends only on the bids there.
The battlefields are related only through the players' budget constraints.

With two players and common values, the game is constant sum, and this structure can be exploited algorithmically.
Although mixed strategies are distributions over an exponentially large set of allocations, their payoff-relevant information can be represented compactly, and an exact mixed Nash equilibrium can be computed in polynomial time~\cite{ahmadinejad2019duels,behnezhad2023fast}.
These algorithms use the constant-sum property to formulate equilibrium computation as an efficiently solvable linear program.

Many motivating applications of Blotto games are not inherently two-player or constant sum.
In political competition, several candidates or parties may allocate campaign resources across districts~\cite{myerson1993incentives,laslier2002distributive,boix2021multiplayer}.
In advertising and research and development, several firms may compete across market segments, technologies, or projects~\cite{friedman1958game,kovenock2021generalizations,ewerhart2021class}.
Moreover, the same battlefield may matter differently to different players: a district, market segment, security target, or technology may be more valuable for one competitor than another~\cite{roberson2012non,schwartz2014heterogeneous,kovenock2021generalizations,vu2019approximate,kim2018lottery,liu2024multiplayer}.
A game can have more than two players without player-specific values, and vice versa.
If every party seeks to win as many districts as possible, each district is worth the same to all parties, however many of them compete~\cite{boix2021multiplayer}.
Conversely, even when only two firms compete, a technology that complements one firm's existing products may be of little use to the other.
This motivates the study of discrete Blotto games with more than two players, with player-specific battlefield values, or with both.

These generalizations preserve the local and additive payoff structure of Blotto games.
A player's payoff is still the sum of her earnings from individual battlefields, and the outcome on each battlefield is still determined only by the bids there.
However, the polynomial-time algorithms above rely on the game being both two-player and constant sum.
Each generalization alone violates only one of these two conditions: with player-specific values, even a two-player game is generally not constant sum, whereas with common values, the game is constant sum for any number of players.

Earlier work showed that computing a Nash equilibrium to inverse-polynomial accuracy is PPAD-hard in Blotto games with more than two players and player-specific values.
The first reduction used a growing number of players~\cite{bichler2026complexity}, and a later one used a constant number~\cite{pollatos2026complexity}.
This left two natural questions open.
Does hardness already hold for two players with player-specific values?
Does it hold for more than two players with common values?

\paragraph{Our results.}
We prove hardness in both cases under uniform tie-breaking, including ties at zero.
PPAD membership follows from earlier work~\cite[Thm.~5.2]{bichler2026complexity}.
Budgets are encoded in unary, and all battlefield values are nonnegative.
For approximation guarantees, we normalize each player's values to sum to one unless they are all zero.
In an additive $\eps$-Nash equilibrium, no player can gain more than $\eps$ in expected payoff by deviating unilaterally.
Let $m$ be the number of battlefields and $N$ the input length.
\Cref{tab:classification} summarizes the complexity of computing an approximate Nash equilibrium at three accuracies.
In the rows labeled ``Unrestricted,'' the number of players can grow with the size of the input.
\Needspace{9\baselineskip}
\begin{theorem}\label{thm:hard}
For every rational constant $\gamma > 0$, computing an $m^{-\gamma}$-Nash equilibrium is PPAD-complete for both classes below.
\begin{enumerate}
\item two players with player-specific battlefield values and equal budgets,
\item three players with common battlefield values and unequal budgets.
\end{enumerate}
In both classes, hardness holds even when the battlefield values before normalization are positive integers bounded by a polynomial in the size of the source instance.
\end{theorem}

\Cref{thm:hard} shows that neither class admits a fully polynomial-time approximation scheme (FPTAS) unless every problem in PPAD has a polynomial-time algorithm.
With common values, two players admit an exact polynomial-time algorithm~\cite{ahmadinejad2019duels,behnezhad2023fast}, and the theorem gives hardness for three players with unequal budgets.
For every constant $p\ge3$, hardness extends to exactly $p$ players when values are common and budgets may differ, or when values are player-specific and budgets are equal (\cref{cor:exact-count,cor:private-count}).

\begin{table}[htbp]
\centering
\small
\setlength{\tabcolsep}{4pt}
\begin{tabular*}{\linewidth}{@{\extracolsep{\fill}}lccc@{}}
\toprule
& Constant error $\eps$ & \multicolumn{2}{c@{}}{$\eps=m^{-\gamma}$ or $\eps=2^{-q(L)}$} \\
\cmidrule(lr){2-2}\cmidrule(l){3-4}
Players & Both budget regimes & Equal budgets & Budgets may differ \\
\midrule
\multicolumn{4}{@{}l}{\emph{Common battlefield values}} \\
Two & \multicolumn{3}{c@{}}{P (exact equilibrium for arbitrary budgets)~\cite{ahmadinejad2019duels,behnezhad2023fast}} \\
Each constant $k\ge3$ & P (Thm.~\ref{thm:scheme}) & P (Thm.~\ref{thm:sym}) & PPAD (Thm.~\ref{thm:hard}, Cor.~\ref{cor:exact-count}) \\
Unrestricted & P (Thm.~\ref{thm:scheme}) & P (Thm.~\ref{thm:sym}) & PPAD (Thm.~\ref{thm:hard}) \\
\addlinespace
\multicolumn{4}{@{}l}{\emph{Player-specific battlefield values}} \\
Two & P (Thm.~\ref{thm:scheme}) & PPAD (Thm.~\ref{thm:hard}) & PPAD (Thm.~\ref{thm:hard}) \\
Each constant $k\ge3$ & P (Thm.~\ref{thm:scheme}) & PPAD (Cor.~\ref{cor:private-count}) & PPAD (Cor.~\ref{cor:private-count})\textsuperscript{*} \\
Unrestricted & PPAD (Thm.~\ref{thm:constant-hard}) & \multicolumn{2}{c@{}}{PPAD (\cref{sec:precision} extends the bound of~\cite[Cor.~4.2]{bichler2026complexity})} \\
\bottomrule
\end{tabular*}
\caption[Complexity of computing an approximate Nash equilibrium]{Computing an $\eps$-Nash equilibrium. P denotes polynomial time and PPAD denotes PPAD-completeness. In the constant-error column, P holds for every constant $\eps>0$ and PPAD for some constant $\eps_0>0$. Here $m$ is the number of battlefields, $\gamma>0$ is any rational constant, $L$ is the encoding length of the game (excluding the approximation parameter $\eps$), and $q$ is any fixed polynomial of positive degree taking positive integer values. PPAD membership in all cases follows from~\cite[Thm.~5.2]{bichler2026complexity}.
\newline\textsuperscript{*}\,For five players with player-specific values and budgets that may differ, hardness was known at error $\eps=1/p(L)$ for some polynomial $p$~\cite[Thm.~7.4]{pollatos2026complexity}.}
\label{tab:classification}
\end{table}

We give a polynomial-time approximation scheme (PTAS) for both classes in \cref{thm:hard}.
It finds an $\eps$-well-supported Nash equilibrium, in which every allocation a player uses with positive probability gives her an expected payoff within $\eps$ of her best-response payoff.
Every such equilibrium is also an $\eps$-Nash equilibrium.
\begin{theorem}\label{thm:scheme}
For every constant $\eps > 0$, we can compute an $\eps$-well-supported Nash equilibrium in deterministic polynomial time with arbitrary budgets if the number of players is constant or the battlefield values are common.
With $k\ge2$ players and $0<\eps<1$, the running time is $(N+1/\eps+2)^{O(k\log(2k)/\eps^2)}$ times a polynomial in the encoding length of $\eps$.
For every constant number of players, the exponent is therefore $O(1/\eps^2)$.
For common values and an arbitrary number of players the exponent is $O(1/\eps^3)$.
\end{theorem}

On each battlefield, take the largest of the players' normalized values.
For example, if each of $n$ players assigns all her value to a different battlefield, the maximum on each of those battlefields is one. The maxima therefore sum to $n$.
Whenever the sum of the maxima is bounded by a constant independent of the size of the game, the PTAS extends to any number of players with player-specific values (\cref{sec:envelope}).

When the players have common values and equal budgets, a polynomial-time algorithm can achieve an approximation error $\eps$ that is exponentially small in the encoding length of the game.
\begin{theorem}\label{thm:sym}
With common values and equal budgets, a symmetric $\eps$-well-supported Nash equilibrium can be computed in time polynomial in $N$ and $\log(1/\eps)$, for any number of players and $0 < \eps < 1$.
\end{theorem}

When the number $n$ of players can grow and values are player-specific, Bichler and Ghosh~\cite[Thm.~4.1 and Cor.~4.2]{bichler2026complexity} proved constant-error hardness for well-supported Nash equilibria. Their hardness bound for ordinary Nash equilibria was $\kappa/n$ for some constant $\kappa>0$.
Using the weak \textsc{Pure-Circuit} result in the PCP-for-PPAD preprint~\cite[Lem.~11.5]{openai2026pcp}, we obtain constant-error hardness for ordinary Nash equilibria as well (\cref{app:constant-hard}).
\begin{theorem}\label{thm:constant-hard}
There is a rational constant $\eps_0>0$ for which computing an $\eps_0$-Nash equilibrium with player-specific values is PPAD-complete when the number of players can grow with the input size, even if every player has three troops and all battlefield values are positive.
\end{theorem}

\subsection{Related work}
Roberson~\cite{roberson2006colonel} analyzed equilibria in the continuous-budget two-player constant-sum model, and Hart~\cite{hart2008discrete} studied discrete Colonel Blotto and General Lotto games.
In General Lotto, a player's budget constraint need only hold in expectation~\cite{kovenock2021generalizations}.
Roberson and Kvasov~\cite{roberson2012non}, Schwartz, Loiseau, and Sastry~\cite{schwartz2014heterogeneous}, and Vu, Loiseau, and Silva~\cite{vu2019approximate} study variants with player-specific objectives.
Boix-Adserà, Edelman, and Jayanti~\cite{boix2021multiplayer} study multiplayer Blotto with continuous budgets and a discrete variant in which each bid is zero or one.

For the discrete two-player constant-sum model, Ahmadinejad et al.~\cite{ahmadinejad2019duels} gave a polynomial-time algorithm for computing equilibria, and Behnezhad et al.~\cite{behnezhad2023fast} gave a faster algorithm using a compact linear program.
Vu, Loiseau, and Silva~\cite{vu2018efficient} compute approximate equilibria when there are many battlefields and the budgets are sufficiently large relative to the number of battlefields.
Dziubiński~\cite{dziubinski2025non} gives explicit equilibria for families of games with unit battlefield values and unequal budgets.
For continuous budgets, Perchet, Rigollet, and Le Gouic~\cite{perchet2024algorithmic} use couplings across battlefields to compute approximate equilibria, and Bichler and Ghosh~\cite{bichler2026efficient} give an FPTAS for arbitrary common battlefield values and budgets.

Pollatos and Kontogiannis~\cite[Thm.~7.4]{pollatos2026complexity} proved PPAD-hardness for five players with player-specific values.
Their two-player hardness result allows battlefield payoffs to depend on the bids even when the winner is the same~\cite[Secs.~4--5]{pollatos2026complexity}.

\section{Model and preliminaries}\label{sec:model}
There are $n \ge 2$ players and $m \ge 1$ battlefields.
Player $i$ has a positive integer budget $B_i$ and a nonnegative rational value $v_{ij}$ for battlefield $j$.
An allocation for player $i$ is a vector $a_i \in \mathbb Z_{\ge 0}^m$ with $\sum_j a_{ij} \le B_i$. Her bid $a_{ij}$ is the number of troops she sends to battlefield $j$.
We call an allocation full if it spends exactly $B_i$ troops.
We give the proofs for full allocations.
\Cref{cor:unused-troops} shows that the results also hold when players may leave troops unspent.
For an allocation profile $a=(a_1,\ldots,a_n)$, let $S_j(a) = \argmax_i a_{ij}$ be the set of players tied for the highest bid on battlefield $j$.
Player $i$'s payoff is $u_i(a) = \sum_{j:i \in S_j(a)}v_{ij}/|S_j(a)|$.
In particular, if everyone bids zero on battlefield $j$, player $i$ receives $v_{ij}/n$ there.
We say the values are common if all players assign the same value to each battlefield.
The input lists the players, battlefields and budgets explicitly, even when all budgets agree.
It encodes budgets in unary and values in binary.
The input length $N$ includes the encoding of any supplied accuracy parameter.

We call payoffs computed from the input values \emph{raw} payoffs.
For approximation guarantees we divide each player's values by their sum whenever it is positive.
We use $v_{ij}$ and $u_i$ for values and payoffs in these normalized units unless we specify raw units.
A player whose values are all zero earns zero from every allocation, but her bids still help determine who wins.

A mixed strategy $x_i$ is a distribution on player $i$'s allocations.
At a profile $x=(x_1,\ldots,x_n)$ the players draw their allocations independently, and $u_i(x)$ denotes player $i$'s expected payoff. Write $x_{-i}$ for her opponents' strategies and $u_i(a_i,x_{-i})$ for her expected payoff when she uses $a_i$ against them.
Her best-response payoff is $\BR_i(x_{-i}) = \max_{a_i}u_i(a_i,x_{-i})$.
The \emph{deficit} of $a_i$ is the difference $\BR_i(x_{-i}) - u_i(a_i,x_{-i})$.
Player $i$'s \emph{regret} is her expected deficit under $x_i$. Her \emph{supported regret} is the largest deficit among the allocations she plays with positive probability.
A profile is an $\eps$-Nash equilibrium (NE) if every player's regret is at most $\eps$, and an $\eps$-well-supported Nash equilibrium (WSNE) if every player's supported regret is at most $\eps$.
Any pure profile is an exact equilibrium if all values vanish, and an $\eps$-WSNE if $\eps \ge 1$, since normalized payoffs lie in $[0,1]$.
With equal budgets we may choose the same allocation for everyone in either case.
For the algorithms we may therefore assume $0 < \eps < 1$ and, when values are common, that the battlefield values sum to one.

The budget graph of player $i$ has vertices $(j,b)$ for $0 \le j \le m$ and $0 \le b \le B_i$, where $b$ is the number of troops spent on the first $j$ battlefields.
An edge from $(j-1,b)$ to $(j,b+r)$ assigns $r$ troops to battlefield $j$, for $0 \le r \le B_i-b$.
Paths from $(0,0)$ to $(m,B_i)$ are exactly the full allocations~\cite{behnezhad2023fast}.
When troops may be left unspent, we connect every vertex $(m,b)$ to a common sink, so a path can end with any total spend.
A unit flow from the source to the sink gives a mixed strategy by path decomposition. The total flow on edges that assign $r$ troops to battlefield $j$ is the probability of bidding $r$ there.
For opponent $h$, let $F_{hj}(r) = \Pr(a_{hj} < r)$ and $p_{hj}(r) = \Pr(a_{hj} = r)$.
Player $i$'s expected payoff from bidding $r$ on battlefield $j$ is
\begin{equation}\label{eq:model:share}
 q_{ij}(r)=v_{ij}\int_0^1\prod_{h\ne i}\big(F_{hj}(r)+t p_{hj}(r)\big)\,dt .
\end{equation}
If any opponent bids more than $r$, player $i$ earns zero there. If exactly $d$ opponents bid $r$ and the rest bid less, the corresponding term in the product gives her share $\int_0^1t^d\,dt = 1/(d+1)$.
Given rational bid probabilities, we can multiply these polynomial factors and integrate exactly in polynomial time.
Assign each edge for bid $r$ on battlefield $j$ the payoff $q_{ij}(r)$. A longest path from $(0,0)$ to $(m,B_i)$ then gives a full best response.
For the approximate-equilibrium problems, an output lists each player's supported allocations and their rational probabilities. For an $\eps$-NE we also accept a rational unit flow for each player.
Our algorithms return lists of full allocations under either budget convention.
To decompose a flow, we repeatedly subtract the minimum flow on a positive-flow path, removing at least one edge each time.
Every decomposition preserves the bid marginals, hence all expected payoffs and ordinary regrets.
Supported regret also depends on which allocations a player uses, so for WSNE we return the allocations whose deficits we have bounded.
In the PPAD search problems we require an output of total binary length polynomial in $N$, including when the requested error is inverse-exponential in the game description length~\cite[Thm.~5.2]{bichler2026complexity}.

The following lemma lets both algorithms shorten the list of allocations in a player's support while preserving her bid probabilities.
\begin{lemma}\label[lemma]{lem:model:support}
Given a rational distribution on a list of full allocations of budget $B$, we can preserve all its bid marginals using at most $mB$ allocations from its support, in polynomial time.
\end{lemma}
\begin{proof}
Discard any allocation listed with probability zero. Give each remaining allocation a column consisting of a constant one and the indicators for all positive bids $r = 1,\ldots,B$ on each battlefield.
Since each allocation spends exactly $B$, multiplying each indicator row for bid $r$ by $r/B$ and summing the rows gives the constant row.
While the positive-probability columns are dependent, we move their probabilities along a rational null vector until one reaches zero.
This preserves total mass and every bid marginal.
Equivalently, we may take a basic feasible solution of the rational linear system specifying those marginals on the given list, which has at most $mB$ positive entries and can be found in polynomial time.
\end{proof}

The two- and three-player reductions recover bid probabilities from the gains of increasing a bid by one troop.
Against one opponent with bid distribution $p$, raising a bid from $j-1$ to $j$ increases the bidder's expected share by $(p_{j-1}+p_j)/2$.
\begin{lemma}\label[lemma]{lem:model:adjacent}
For even $H$, any real numbers $a_1,\ldots,a_H$ determine a unique real vector $(p_0,\ldots,p_H)$ whose entries sum to one and satisfy $p_{j-1}+p_j = a_j$ for $1 \le j \le H$.
Its prefix sums are
\[
 \sum_{s=0}^t p_s =
 \begin{cases}\sum_{1\le j\le t,\,j\ \mathrm{odd}}a_j & t\ \mathrm{odd},\\
 1-\sum_{t<j\le H,\,j\ \mathrm{even}}a_j & t\ \mathrm{even}.
 \end{cases}
\]
If the adjacent sums change from $a_j$ to $a'_j$ with $\sum_j |a'_j-a_j|\le e$, each coordinate and each prefix sum changes by at most $e$.
\end{lemma}
\begin{proof}
For odd $t$, pair the coordinates from $0$ through $t$.
For even $t$, pair those from $t+1$ through $H$ and subtract from one.
Conversely, taking differences of the displayed prefixes gives a vector whose entries sum to one and whose adjacent sums are as prescribed.
Two successive prefixes use disjoint sets of indices, so their difference also changes by at most $e$.
\end{proof}

The reductions also use a zero-sum game to bound the \emph{sum} of the pure deficits across many possible bids.
\begin{lemma}\label[lemma]{lem:model:deficits}
Let $U$ be the row payoff matrix of a finite zero-sum game with strategies $x,y$ and duality gap $g = \max_a (Uy)_a - \min_b (x^\top U)_b$, the sum of the players' regrets.
If a maximin row strategy assigns every row probability at least $\beta > 0$, the row deficits $d_j = \max_a (Uy)_a - (Uy)_j$ satisfy
\[
 \sum_{j=0}^H d_j \le g/\beta,\qquad
 \sum_{j=1}^H |d_j-d_{j-1}| \le 2g/\beta
\]
in any ordering $0,\ldots,H$ of the rows.
The same bounds hold for column deficits if a minimax column strategy assigns every column probability at least $\beta$.
\end{lemma}
\begin{proof}
The maximin strategy earns at least the game value against $y$, and the value is at least $\min_b (x^\top U)_b$.
Its mean deficit is therefore at most $g$ and at least $\beta\sum_j d_j$.
For the second bound, each nonnegative $d_j$ occurs in at most two successive differences.
\end{proof}

\section{A polynomial-time approximation scheme}\label{sec:ptas}
Sampling from an exact equilibrium is a standard way to obtain approximate equilibria with small supports~\cite{lipton2003playing,babichenko2014simple,levy2022uniformly}.
We first bound the number of allocations needed in each player's support in terms of the number of players and the approximation error. The bound is independent of the number of battlefields and troops.
Even for a small support, enumerating all possible choices of its allocations can take exponential time.
We instead construct them one battlefield at a time, keeping enough information to bound the payoff of a deviation on the completed battlefields.

\subsection{How many allocations suffice?}
We call the $k$ players whose strategies we seek \emph{active}.
The strategies of the remaining players are given as rational flows or as lists of allocations and probabilities, and their encoding lengths count toward $N$.
We will use this option for players with small budgets in \cref{sec:ptas:parking}.
It suffices to consider $k \ge 2$, since a single active player can compute a best response.
Let $J = \lceil 8/\eps\rceil$ and $\theta = 1/J$.
\begin{lemma}\label[lemma]{lem:ptas:sampling}
Each active player has a multiset of $K$ allocations such that, if each independently plays a uniform element of her multiset, every active player has supported regret at most $2\theta$.
One may take $K = J^2$ for two active players and $K = J^2\lceil\log_2(3k)\rceil$ for $k \ge 3$.
\end{lemma}
\begin{proof}
Fix the strategies of the remaining players and take an exact equilibrium of the resulting game among the active players. Draw $K$ independent allocation profiles from these strategies.
We use fresh randomness to break ties in each draw.
Fix an active player $i$ and a battlefield $j$. In each draw let $M$ be the largest opposing bid there and $c$ the number of opponents bidding $M$.
Draw a threshold equal to $M$ with probability $1/(c+1)$ and to $M+1$ otherwise.
The probability that $r$ reaches the threshold is exactly player $i$'s expected winning share from that bid. The empirical distribution of the $K$ thresholds thus estimates her shares for all bids on battlefield $j$ at once.

Let $Z_{ij}$ be the supremum error of that empirical distribution function for player $i$ at battlefield $j$.
The Dvoretzky--Kiefer--Wolfowitz inequality with Massart's constant~\cite{massart1990tight} gives $\Pr(Z_{ij} > s) \le 2e^{-2Ks^2}$.
Integrating yields $\E\exp(KZ_{ij}^2) \le 3$ and $\E Z_{ij}^2 \le (1+\log 2)/(2K) < 1/K$.
Condition on the unordered multisets of the active players' complete allocations.
At any given position in the sample, each active player's allocation is now uniform on her multiset, independently across players. The other players still draw from their given strategies.
Consequently, the conditional expectation of the empirical distribution function at $r$ equals player $i$'s winning probability from $r$ against these opponents. This expectation includes the random tie-breaking.

For an active player $i$, let $\Delta_i$ be the largest absolute change in payoff of any of her full allocations when the opponents switch from the original profile to this one.
Additivity gives $\Delta_i \le \sum_jv_{ij}\E[Z_{ij}\mid\text{multisets}]$.
Jensen's inequality and the normalization give $\E e^{K\Delta_i^2} \le 3$.
For $k\ge3$, the inequality $e^{K\max_i\Delta_i^2} \le \sum_i e^{K\Delta_i^2}$ implies that some realization has $\Delta_i \le \theta$ for every active player at the stated sample size.
With two active players, each $\Delta_i$ depends only on the other player's multiset and satisfies $\E\Delta_i\le 1/\sqrt K$.
The two multisets attaining these bounds can therefore be selected independently.
Every allocation sampled from an active player's equilibrium strategy was a best response in the original active game.
Changing the payoffs of both it and a best deviation by at most $\theta$ proves the claim.
\end{proof}

\subsection{Certifying all deviations as the allocations are constructed}\label{sec:ptas:search}
The search must certify that every allocation it returns earns almost as much as any deviation.
We first describe the bound for given candidate multisets and an active player $i$, then show how to compute it while constructing the multisets.
Write $q_j(r)$ for her payoff at battlefield $j$ from bidding $r$.
For player $i$, call battlefield $j$ heavy if $v_{ij} > \theta$ and light otherwise.
Fewer than $J$ battlefields are heavy for player $i$.
Behnezhad et al.~\cite[Sec.~7.2 of the full version]{behnezhad2019optimal} also distinguish high-value and low-value battlefields in computing approximate maximin strategies.
Give bid $r$ on a heavy battlefield $j$ the integer score $\lfloor J^2 q_j(r)\rfloor$.
For each total score $t$, let $c(t)$ be the fewest troops needed to attain exactly $t$ on the heavy battlefields. Set $c(t)=\infty$ if no choice of bids within player $i$'s budget attains $t$.
Group scores into bands $u = \lfloor t/J\rfloor$ and let $c_u$ be the minimum of $c(t)$ in that band.
A band is attainable if $c_u < \infty$, that is, if some choice of heavy bids in the band costs at most $B_i$.
An allocation in band $u$ earns between $u\theta$ and $u\theta+2\theta$ on the heavy battlefields. Rounding the payoff on each of fewer than $J$ battlefields down to a multiple of $1/J^2$ loses less than $\theta$. Replacing the sum of those rounded payoffs by the lower end of its band loses less than another $\theta$.
At cost $c_u$ one can earn at least $u\theta$.
Every allocation in the band has at most $B_i-c_u$ troops left for light battlefields.

To bound the payoff on the light battlefields, allow player $i$ to choose a distribution of bids on each of them, subject to a single constraint on the expected total number of troops. Let $L(b)$ be the maximum expected payoff when this total is at most $b$.
The probability constraints give one equation per light battlefield, and the budget contributes at most one more binding constraint.
At a vertex the number of positive bid probabilities is at most the number of these constraints.
Each battlefield needs at least one bid of positive probability. Thus at an optimal vertex at most one battlefield has two such bids, and all the others have one.
Choosing the smaller bid on that battlefield, if there is one, gives a feasible deterministic choice and loses at most its value, which is at most $\theta$.
Any spare troops can be spent without decreasing a payoff.
Writing $\BR$ for the largest payoff of a legal deviation, we obtain
\[
 u\theta+L(B_i-c_u)\le\BR+\theta
 \quad\text{whenever }c_u<\infty.
\]
Conversely, $u\theta+2\theta+L(B_i-c_u)$ bounds the payoff of every deviation in this band.
By LP duality,
\[
 L(b)=\min_{0\le\lambda\le1}
 \left\{\lambda b+\sum_{j\ \mathrm{light}}\max_{0\le r\le B_i}
                   (q_j(r)-\lambda r)\right\}.
\]
A price above one cannot improve on one, since at that price zero is an optimal bid on every light battlefield.
Let $B=\max_i B_i$. Rounding an optimal price up to a multiple of $1/(JB)$ can increase only the term $\lambda b$, by at most $b/(JB)\le\theta$.
We guess one such price for each active player and each of her bands.
For any guess the displayed expression remains an upper bound.

\paragraph{Dynamic program.}
We construct $K$ equiprobable allocations for each active player, allowing repetitions.
For each candidate allocation we track how many troops it spends and what it earns. To bound deviations, we also track the minimum spend for each score on the heavy battlefields and the payoff net of troop costs at each guessed price on the light battlefields.
At battlefield $j$ we enumerate the bids of all $kK$ allocations.
Equation~\eqref{eq:model:share} now gives each active player's local payoff for every bid, including bids absent from her multiset.
Let $Q = Jm$.
A state stores the following three records for each active player after processing a battlefield.
\begin{enumerate}
\item the exact spend of each of her $K$ allocations and the sum of its rounded payoffs $\lfloor Qq_j(r)\rfloor$,
\item her heavy-battlefield table $c(t)$, updated by minimizing the previous cost at $t-\lfloor J^2q_j(r)\rfloor$ plus $r$,
\item for each of her at most $J+1$ guessed band prices $\lambda$, the sum over her light battlefields processed so far of $\lfloor Q\max_r(q_j(r)-\lambda r)\rfloor$.
\end{enumerate}
Initially all counters are zero and the only finite heavy-battlefield cost is $c(0) = 0$.
We discard states in which any allocation exceeds its budget and retain a single predecessor for each remaining state.
All future transitions depend only on these records and the new bids.
After the last battlefield, keep only states in which every candidate allocation spends its player's full budget. Compute $c_u$ from $c(t)$ for each band and divide the payoff sums in the first and third records by $Q$.
Write $\widehat U$ for the payoff recorded for an allocation and $\widehat I$ for the light-battlefield sum at its player's price $\lambda$ in band $u$, both after division by $Q$.
We accept if every allocation and every attainable band for its player satisfy
\[
                 u\theta+\lambda(B_i-c_u)+\widehat I-\widehat U\le5\theta .
\]
\begin{lemma}\label[lemma]{lem:ptas:certificate}
Every accepted profile has supported regret at most $8\theta$ for each active player.
If some multisets of size $K$ give all active players supported regret at most $2\theta$, the dynamic program accepts a profile.
\end{lemma}
\begin{proof}
Rounding down the light-battlefield terms underestimates their sum by at most $m/Q = \theta$.
Restoring that error and the $2\theta$ heavy-battlefield allowance gives the first claim.
For the second claim, follow the bids of the given multisets. For each attainable band $u$, choose the rounded optimal price for the remaining budget $B_i-c_u$.
We have $u\theta+L(B_i-c_u)\le\BR+\theta$ by rounding down the one possibly mixed bid. Rounding the price up adds at most another $\theta$.
Every allocation in a multiset earns at least $\BR-2\theta$, and rounding down its payoff costs at most another $\theta$.
This is an accepting state.
\end{proof}

By \cref{lem:ptas:sampling,lem:ptas:certificate}, an accepting state exists for the specified $K$.
There are $(JB+1)^{k(J+1)}$ price guesses.
Each of the $k$ heavy tables has $J^2+1$ entries in $\{0,\ldots,B,\infty\}$.
The $kK$ spend counters range up to $B$, and the $kK+k(J+1)$ rounded payoff sums range up to $Jm$.
There are at most $(B+1)^{kK}$ choices at each transition.
Equation~\eqref{eq:model:share} uses rational numbers of polynomial bit length, including the bid probabilities of the players whose strategies are given.
The time bound is therefore $(N+J+2)^{O(kJ^2\log(2k))}$ times a polynomial in the encoding length of $\eps$.
For constant accuracy and a constant number $k$ of active players this is polynomial in $N$, even if the total number of players grows.
Following predecessors returns the full allocations.
If $K$ exceeds $mB_i$, \cref{lem:model:support} compresses player $i$'s support to at most $mB_i$ of these allocations.
It preserves every opponent's payoffs, and every retained allocation has already passed the deviation test.

\subsection{Common values with any number of players}\label{sec:ptas:parking}
We keep the players with the largest budgets active and have each remaining player spend her whole budget on the same battlefield $f$.
We call the latter players \emph{parked}.
Their zero bids elsewhere still count in ties.
\begin{lemma}\label[lemma]{lem:ptas:parking}
Suppose the common battlefield values sum to one. Keep the $k \ge 1$ players with the largest budgets active and park the rest.
At any $\delta$-WSNE of the active game, every parked player's gain from deviating is at most $1/k+\delta$.
\end{lemma}
\begin{proof}
The players' payoffs sum to one, so at least one of the $k$ active players earns at most $1/k$.
She can imitate any parked player's proposed deviation off $f$ and spend the remainder on $f$.
Away from $f$, the only difference between the two sets of opponents is that the imitator faces the parked player's zero bid in place of her own original bid. She therefore earns at least the parked player's deviation payoff on those battlefields.
A parked player already makes her highest possible bid on $f$, so her gain is at most the imitator's best-response payoff, which is at most $1/k+\delta$.
\end{proof}

We take $k = \min\{n,\lceil 2/\eps\rceil\}$ and $\delta = \eps/2$.
This gives every player supported regret at most $\eps$, since $1/k \le \eps/2$ whenever anyone is parked.
The following bound removes the factor $\log(2k)$ from the number of samples needed for common values.
\begin{lemma}\label[lemma]{lem:ptas:common-sampling}
Under common values, for every integer $J \ge 1$ the conclusion of \cref{lem:ptas:sampling} holds with $\theta = 1/J$ and $K = 9J^2$, independently of the number of active players.
\end{lemma}
\begin{proof}
In each sampled profile rank the players on a battlefield by bid, breaking ties by independent uniform priorities.
Give a hypothetical bidder a fresh priority.
Let $h$ be the identity of the highest ranked player, and let $T_1,T_2$ be the least integer bids with which the hypothetical bidder, using this same priority, would beat the first and second players, respectively.
Against everyone except $i$ the win indicator for bid $r$ equals
\[
 \ind\{T_1\le r\}+
 \ind\{(h,T_2)\le(i,r)\}-
 \ind\{(h,T_1)\le(i,r)\},
\]
using lexicographic order.
If $h = i$ the last two terms replace the first threshold by the second, and otherwise they cancel.
Thus three scalar empirical distribution functions suffice on this battlefield for \emph{all} players.
Write $D_j$ for the sum of the three empirical distribution functions' supremum errors on battlefield $j$, so $\E D_j \le 3/\sqrt K$.
Condition on the sampled multisets $\mathcal M$ as in \cref{lem:ptas:sampling}.
For every player and every allocation she could play, the change in expected payoff between the original and sampled strategies of her opponents is at most $\sum_j v_j\E[D_j\mid\mathcal M]$, where $v_j$ is the common value.
The same upper bound applies to all players, and its expectation is at most $3/\sqrt K$ since $\sum_jv_j = 1$.
Some realization therefore changes the payoff of every allocation by at most $1/J$.
As in \cref{lem:ptas:sampling}, each sampled allocation then has deficit at most $2/J$.
\end{proof}
With $J = \lceil 8/\delta\rceil$, \cref{lem:ptas:certificate,lem:ptas:common-sampling} give the required active profile in time $(N+1/\eps+2)^{O(\eps^{-3})}$, proving \cref{thm:scheme}.

Parking all remaining players on one battlefield can require $\Omega(1/\eps)$ active players.
Let $n = (k+1)^3$ players have one troop each and let $m = \lceil\sqrt k\rceil+1$ battlefields have value $1/m$.
If $n-k$ players put their troop on any one battlefield, some other battlefield receives a troop from at most $k/(m-1)$ active players in expectation, whatever strategies the active players use.
Moving to it gives a parked player an expected share at least $(m-1)/(k+m-1)$ by convexity of $1/(1+x)$.
Her old shares on that battlefield and on the parking battlefield were at most $1/n$ and $1/(n-k)$.
The gain is at least $((m-1)/(k+m-1)-1/n-1/(n-k))/m = (1-o(1))/k$.

\section{Equal budgets and common values}\label{sec:sym}
Suppose all $n$ players have budget $B$ and assign the same value $w_j$ to each battlefield $j$, with $\sum_j w_j=1$.
If all players use the same mixed strategy independently, each earns exactly $1/n$ by symmetry.
We therefore seek a single feasible distribution for which every pure deviation against $n-1$ independent copies earns at most $1/n+\eta$.
The distribution must specify how to spend exactly $B$ on every draw.
The unit flow in the budget graph enforces that requirement.

Fix a battlefield and a bid $r$. For a draw from the flow, let $F$ be the probability of bidding below $r$ there and $p$ the probability of bidding exactly $r$.
Against $h=n-1$ independent draws, bid $r$ wins with probability $\int_0^1(F+tp)^h\,dt$ by equation~\eqref{eq:model:share}.
For fixed $t$ the integrand is convex in the marginals, and integration, nonnegative weighted sums, and the maximum over full deviations preserve convexity.
A finite symmetric game has a symmetric equilibrium~\cite{nash1951non}.
Thus the minimum of the best-response payoff over the flow polytope equals $1/n$.
We construct a rational linear program whose feasible flows give a best-response payoff of at most $1/n+\eta$. Its size is polynomial in $N$ and $\log(1/\eta)$.

\paragraph{An upper bound for the tie integral.}
We need an upper bound on the integral of $(F+tp)^h$. The next lemma lets us obtain one by comparing two polynomials at finitely many points.
\begin{lemma}\label[lemma]{lem:sym:midpoints}
For an integer $h \ge 1$, let $M = 32(h+1)^4$ and $t_\ell = (2\ell-1)/(2M)$ for $\ell = 1,\ldots,M$.
If a polynomial $P$ of degree at most $h$ is nonnegative at these nodes, then $\int_0^1 P(t)\,dt \ge 0$.
\end{lemma}
\begin{proof}
Scale a nonzero $P$ to have maximum absolute value one on $[0,1]$.
Markov's polynomial inequality on $[0,1]$ gives $|P'| \le 2h^2$.
Every point is within $1/(2M)$ of a node, so $P \ge -h^2/M$.
Its maximum must be $+1$, and a one-sided interval of length $1/(4h^2)$ from a maximizer has $P \ge 1/2$.
This gives $\int P \ge 1/(8h^2)-h^2/M > 0$.
\end{proof}
We may consequently upper-bound the tie integral by the integral of any degree-$h$ polynomial majorizing the integrand at just these nodes.
Both the evaluations and the integral of the polynomial are linear in its coefficients.

\paragraph{An upper bound for a power.}
\begin{lemma}\label[lemma]{lem:sym:power}
For every integer $h \ge 1$ and $0 < \eta < 1$, there is a rational linear system in $x$, $b$, and auxiliary variables, of size polynomial in $h$ and $\log(1/\eta)$.
For each $x \in [0,1]$, every feasible choice of $b$ satisfies $b \ge x^h$, and the system admits a choice with $b \le x^h+\eta$.
\end{lemma}
\begin{proof}
Interpolate the function $z\mapsto z^2$ linearly between consecutive points of the evenly spaced grid with $2^L$ subintervals of $[0,1]$. For $0<a\le1$ and $0\le y\le a$, let $S_L(y,a)$ be $a$ times the value of this interpolation at $y/a$. Set $S_L(0,0)=0$.
We use the dyadic square formulation of~\cite{beach2022compact} to impose $b \ge S_L(y,a)$ with only $O(L)$ inequalities.
Set $z_0 = y$ and impose
\[
 0\le z_j\le 2z_{j-1},\qquad z_j\le2(a-z_{j-1})\quad(1\le j\le L),
 \qquad b\ge y-\sum_{j=1}^L4^{-j}z_j .
\]
For $a = 1$, maximizing the subtracted sum takes $z_j = T(z_{j-1})$, where $T(z) = \min(2z,2-2z)$.
The map $T$ is $2$-Lipschitz. If subsequent choices are greedy, increasing $z_j$ by $d>0$ changes their total contribution by at most $d\sum_{k=j+1}^{L}4^{-k}2^{k-j} < 4^{-j}d$. The gain at the current step is $4^{-j}d$, so backward induction proves that the greedy choice is optimal.
In the dyadic interpolation formula~\cite[Prop.~2]{yarotsky2017error}, the $j$th iterate of $T$ equals one at each new midpoint and vanishes at the old endpoints.
Subtracting $4^{-j}$ times that iterate corrects the preceding chord exactly at the new midpoints and is affine between grid points.
This proves the description by induction and scaling.
The chord error on each small interval is the product of the distances to its endpoints, giving
\[
 y^2/a\le S_L(y,a)\le\min\{y,\ y^2/a+a4^{-L}/4\}\qquad(a>0).
\]

For $h = 1$ use $x$ itself.
For $h=2s$ or $h=2s-1\ge3$, let $y$ be the output of the recursive system for $x^s$. For an even exponent require $b\ge S_L(y,1)$, and for an odd exponent require $b\ge S_L(y,x)$.
In both cases require $0 \le y \le x$.
Every feasible output bounds the desired power from above.
Conversely there is a choice in $[x^h,x]$ with error at most $2E_s+4^{-L}/4$ if the preceding error was at most $E_s$.
In the odd case with $x > 0$, the estimate follows from $(y^2-x^{2s})/x \le 2(y-x^s)$.
At $x = 0$ the constraints force $y = 0$ and permit output zero.
At depth $\lceil\log_2 h\rceil$ the accumulated error is below $2h4^{-L}$.
Choose $L$ so this is at most $\eta$.
\end{proof}

\paragraph{The equilibrium LP.}
We use a single unit flow in the budget graph.
For each battlefield $j$ and bid $r$, the LP includes the coefficients of a polynomial $P_{jr}$ of degree at most $h$.
For each triple $(j,r,\ell)$ we introduce a separate copy of the linear system in \cref{lem:sym:power}, with $x=F_j(r)+t_\ell p_j(r)$ and error $\eta$. We require $P_{jr}(t_\ell)\ge b_{jr\ell}$, where $b_{jr\ell}$ is the upper bound on $x^h$ from this copy.
Each edge assigning bid $r$ to battlefield $j$ has linear cost $w_j\int_0^1P_{jr}(t)\,dt$.
Give each vertex of the budget graph a potential. Set the source potential to zero and require the potential at the head of each edge to be at least the potential at its tail plus its cost. Bounding the sink potential by $1/n+\eta$ then bounds the cost of every full allocation.
Applying \cref{lem:sym:midpoints} to $P_{jr}(t)-(F_j(r)+tp_j(r))^h$ shows that each edge cost bounds the true payoff of its bid. The potential constraints therefore bound the best-response payoff against the flow of any feasible LP solution by $1/n+\eta$.
Conversely, at an exact symmetric equilibrium take $P_{jr}(t) = (F_j(r)+tp_j(r))^h+\eta$.
The power inequalities have feasible representatives at all nodes, and longest-path potentials satisfy the sink bound because the battlefield values sum to one.
This proves feasibility even when the equilibrium used in the argument has irrational coordinates.
The LP has rational coefficients of polynomial bit length and polynomially many variables and inequalities in $N$ and $\log(1/\eta)$.

First consider an accuracy $\eps = 2^{-t}$ specified by a positive integer $t$.
We solve the LP with $\eta = \eps^2/(8n)$ and decompose its rational flow. Against $n-1$ independent draws from the resulting common strategy, remove every allocation whose deficit exceeds $\eps/2$.
Since the common strategy earns $1/n$ and a best response earns at most $1/n+\eta$, its mean deficit is at most $\eta$. The removed allocations therefore have total probability at most $2\eta/\eps$.
After renormalizing, the product distribution of a player's opponents changes in total variation by at most $(n-1)2\eta/\eps \le \eps/4$.
Each retained allocation has deficit at most $\eps/2+2(\eps/4) = \eps$ against the new distribution.
All players use the same distribution, and applying \cref{lem:model:support} once retains at most $mB$ of its allocations.
The running time is polynomial in $N$ and $t$.
For a rational target $0 < \eps < 1$ given in binary, we read its encoding and run the algorithm at $2^{-\lceil\log_2(1/\eps)\rceil} \le \eps$.
This proves \cref{thm:sym}.

An exact symmetric equilibrium can require irrational probabilities, even with four players, one troop each, and two battlefields of values one and two.
Let $p$ be the probability of choosing the first battlefield.
Applying equation~\eqref{eq:model:share}, the payoff of choosing it minus that of choosing the second is $(1-5p-p^2)/4$ in raw units.
It is positive at zero and negative at one, so the only symmetric equilibrium uses $p = (\sqrt{29}-5)/2$.

\section{Hardness with two players}\label{sec:private}
We first prove the two-player part of \cref{thm:hard} at inverse-polynomial error.
In this section and \cref{sec:common}, we use raw battlefield values to analyze players' incentives. At the end of each reduction we give the normalized error at which we can decode an equilibrium. \Cref{sec:precision} converts these errors to the bound $m^{-\gamma}$ in \cref{thm:hard}.
Call the players row and column.
They have the same budget and a common high-value battlefield.
Outside this battlefield we call a battlefield contested if both players value it, and private if only one values it.
Either player is free to bid on any battlefield.
Let $S$ be a player's total spend outside the common battlefield, so her bid there is $B-S$.
On any battlefield we call the increment from bid $r-1$ to bid $r$ the $r$th troop.
An allocation buys this troop if it bids at least $r$ there.
When $S$ equals a designated total $l$, the player will have two choices for where to send her last troop. Conditional on $S=l$, the probability $x$ that she chooses the first of these bid increments represents a circuit variable.
If all larger totals buy the troop and all smaller totals omit it, its unconditional purchase probability is $\Pr(S > l)+x\Pr(S = l)$.
Thus many variables can be stored by one player, provided that every designated total has positive and accurately controlled probability.

Suppose the opponent's outside spending has distribution $\pi$.
Moving one troop off the common battlefield increases a player's outside spending from $s-1$ to $s$. On the common battlefield, this changes a tie to a loss if the opponent spends $s-1$ troops outside, and a win to a tie if the opponent spends $s$ outside.
If the common battlefield is worth $W'$, the expected loss there is $W'(\pi_{s-1}+\pi_s)/2$.
Holding the opponent's reference bids on the contested battlefields fixed, we choose the private values so that increasing outside spending from $s-1$ to $s$ raises the best attainable outside payoff by exactly this loss.
After small adjustments to the values, \cref{lem:private:spending} bounds how far the equilibrium spending probabilities can differ from $\pi$ at the designated totals.

We first specify the comparisons required by the circuit. We then choose the battlefields and bid levels so that the payoff differences between the two choices implement those comparisons.

\subsection{A circuit with two types of wires}
Let $p = (3-\sqrt5)/2$, and let $\clip{z} = \min(1,\max(0,z))$.
We choose $p$ so that the two wire coefficients below have the ratio produced by adjacent bid levels in the Blotto game.
We start from the PPAD-hard version of \textsc{Pure-Circuit} with COPY, NOR and PURIFY gates in which each variable is an input to exactly one gate~\cite[Cor.~2.3]{deligkas2024pure}.
\begin{lemma}\label[lemma]{lem:private:circuit}
From an instance of this problem we can construct in polynomial time a circuit with red and blue wires and rational biases $c_i \in [0,3]$.
Each node has at most one incoming and one outgoing wire of each color.
If $x_i \in [0,1]$ satisfy
\[
 \big|x_i-\clip{c_i-x_{\mathrm{red}}-p x_{\mathrm{blue}}}\big|\le\kappa
\]
at every node for $\kappa = 10^{-4}$, thresholding designated coordinates gives a solution to the source instance.
Here $x_{\mathrm{red}}$ and $x_{\mathrm{blue}}$ are the values at the respective predecessors, and an absent input contributes zero.
For rational coordinates the decoding time is polynomial in their total binary length and the circuit size.
\end{lemma}
\begin{proof}
Each source variable is the output of exactly one gate and takes the value zero, one or undetermined.
COPY preserves a Boolean input.
NOR returns one on two zeros and zero if either input is one.
Both outputs of PURIFY must copy a Boolean input.
On an undetermined input at least one of them must be Boolean.
Decode $[0,.01]$ and $[.99,1]$ as zero and one, respectively, and all other numbers as undetermined.
A comparison node has ideal output $\clip{1/2+T-v}$, where $v$ is the sum of its inputs with coefficients $1$ on a red wire and $p$ on a blue wire.
For NOR set $T=1/6$. For a unary comparison, let $T$ be the input coefficient times the desired threshold. The threshold is $1/2$ for COPY and is $1/3$ or $2/3$ for the two outputs of PURIFY, respectively.
In the Boolean cases required for NOR, $v \le .01(1+p)$ or $v \ge .99p$.
Every input to PURIFY is at distance at least $1/6$ from at least one of its two thresholds.
Boolean inputs are on the correct side of both.
Since $p > 3/8$, each comparison required to have a definite answer has displacement at least $1/16$ from $1/2$.

An amplifier with both wires from its predecessor computes $\clip{1/2-(1+p)(x-1/2)}$.
It reverses and amplifies the displacement until an endpoint is reached.
Since $(1+p)^7 > 8$, use eight amplifiers after NOR and seven after each unary comparison to obtain the required orientations.
Approximating all biases within $10^{-5}$ adds total error at most $(\kappa+10^{-5})\sum_{j = 0}^8(1+p)^j < .006$ through a comparison and its amplifiers.
The output lies in the appropriate decoding interval.
Each node sends at most two wires, including parallel wires to an amplifier.
Make one copy of each node for its outgoing wires and another for its incoming wires. Each wire joins a producing copy to a receiving copy. The resulting bipartite multigraph has maximum degree two, so we can color the edges alternately along each path or even cycle.
Once the wires have been colored, the unary comparison biases can use the actual coefficients of their inputs.
The thresholds and $p$ are constants, so the rounded biases need only a constant number of bits.
Clipping a rounded bias to $[0,3]$ preserves the map since $0 \le x_{\mathrm{red}}+p x_{\mathrm{blue}} \le 1+p$.
Each gate uses only a constant number of nodes.
To decode a source variable, compare the final amplifier value for that output of its producing gate with $1/100$ and $99/100$.
This local rule also applies to circuits with cycles.
\end{proof}

\subsection{Reading and comparing conditional probabilities}
Fix one player and one battlefield. Write $\tau_r$ for the probability that her opponent bids at least $r$ there, with $\tau_0=1$. The gain from raising her bid from $r-1$ to $r$ is her battlefield value times $(\tau_{r-1}-\tau_{r+1})/2$.
For example, suppose column transfers probability $b$ from bid zero to bid one.
Against that mass, one row troop used to win outright and now ties, while two troops win in either case.
The expected marginal value of row's second troop increases by half her value times $b$.
On the same battlefield, if row transfers mass from bid one to bid two, column's first troop loses half her value times the transferred mass.
Bids just one level apart can therefore influence the two players' comparisons with opposite signs.
We use geometric reference tails to set the ratio of these two effects.
Choose parameters $0 < s < h < 1$.
For either player's reference bid distribution, the probability of bidding at least $r+2$ is $s$ times the probability of bidding at least $r$. We call $s$ the \emph{geometric multiplier}. Both players' tails at level $2a$ are therefore $s^a$.
The \emph{odd amplitudes} are the level-one tails, $s/h$ for row and $h$ for column.
At level $2a+1$ the tails are therefore $(s/h)s^a$ and $hs^a$, respectively.
We give row and column values $2(s/h)/(1-s)$ and $2h/(1-s)$, respectively.
The gain of each troop against the opposing reference distribution then equals its owner's reference tail at that troop.
In terms of player $i$'s battlefield value $v_i$ and the two reference tails $\tau^i,\tau^{-i}$, this identity reads
\begin{equation}\label{eq:private:geometric}
 \frac{v_i}{2}\big(\tau^{-i}_{r-1}-\tau^{-i}_{r+1}\big) = \tau^i_r
 \qquad (r \ge 1).
\end{equation}

We mark the increments that will encode a variable or affect how the opponent responds to it.
For a troop at level $r\ge2$, its opposing neighbors are the opponent's bid increments at levels $r-1$ and $r+1$ on the same battlefield. Their purchase probabilities are the two tails in \eqref{eq:private:geometric}.
To store a number in $[0,1]$, choose two bid increments for one player, one on each of two battlefields, at which her geometric tail has the same value $z$.
Call one the defining troop and the other its alternative.
The stored value is the conditional probability of buying the defining troop when exactly one of the two is bought.
We use the high-value battlefield and additional private battlefields to control when this choice occurs.
For a pair of tail value $z$ we prescribe a bias coefficient $\beta$.
When all pairs split their choices equally under the reference spending distribution, the defining troop's advantage over its alternative will be $\beta z/W'$, where $W'$ is the common battlefield's value.

The following are the marking requirements.
On each player's side, every marked geometric tail value $z$ occurs only at its designated pair or singleton.
Each paired troop is at level two or higher, and both of its opposing neighbors are marked.
For each player a defining battlefield serves only one pair, and all alternatives lie on other battlefields where we leave the values fixed.
Each marked $z$ is separated by an inverse polynomial from every unequal geometric tail on either side, including unmarked levels on other battlefields.
Equal values on opposite sides are allowed.
There is a constant $c>0$ such that each marked tail value is at least $c$ and differs by at least $c$ from the same player's tail values at adjacent levels of that battlefield.
All pairs $(s,h)$ lie in a compact subset of $\{(s,h):0 < s < h < 1\}$ chosen independently of the circuit.

\begin{lemma}\label[lemma]{lem:private:spending}
Suppose the marking requirements hold, the geometric parameters and bias coefficients are rational with polynomial encoding length, and the bias coefficients have polynomial magnitude.
For any sufficiently small constant $\omega > 0$, we can construct in polynomial time equal unary budgets, a common battlefield of raw value $W'$, private battlefield values, a reference spending distribution $\pi$, and an inverse-polynomial raw tolerance $\xi$ with the following properties.
\begin{enumerate}
\item For each pair with geometric tail value $z$, the construction gives a number $l$ of troops spent outside the common battlefield at which the player chooses between the two.
At every raw $\xi$-WSNE, $\Pr(S = l) = (z\pm\omega)/W'$.
Every supported allocation buys neither troop below $l$, both above $l$, and exactly one at $l$, where exchanging the chosen troop for the other is legal.
For each marked singleton the construction also gives a threshold $l$ for spending outside the common battlefield.
At every raw $\xi$-WSNE, a supported allocation buys it exactly when $S \ge l$.
\item The centered tail for either troop of the pair is $\Pr_\pi(S > l)+\pi_l/2$.
At every raw $\xi$-WSNE, if the defining troop is chosen with conditional probability $x$ at $l$, its actual tail differs from this center by $(x-1/2)z/W'$ with error at most $\omega/W'$.
For its alternative the shift has the opposite sign and the same error bound.
A singleton of rank $l$ has centered tail $\Pr_\pi(S \ge l)$, and its actual tail differs from this center by at most $\omega/W'$.
\item At the centered opposing tails, the defining troop's gain minus its alternative's gain is exactly $\beta z/W'$ for the pair's prescribed bias coefficient $\beta$.
The construction sets each bias by a separate small change to its owner's value on the defining battlefield.
\end{enumerate}
\end{lemma}
We prove the lemma in \cref{app:lem:private:spending:proof}.

To see how one player responds to an opposing variable, measure the defining troop's payoff advantage over its alternative in units of $z/W'$.
A variable stored one bid level lower by the opponent on the same battlefield has coefficient of magnitude $K_s = 1/(1-s)$. For a variable one level higher, the magnitude is $K_s-1$. Indeed, the opponent's reference tail at the higher level is $s$ times her tail at the lower level. By \eqref{eq:private:geometric}, half the bidder's battlefield value times the difference of these tails is $z$.
The sign is positive for the earlier neighbor and negative for the later neighbor when both marked troops are defining troops, or both are alternatives.
A singleton contributes its tail under the reference spending distribution, up to the error in \cref{lem:private:spending}.
We can make the errors in these coefficients and centered comparisons smaller than any prescribed positive constant.

For each circuit node we store a row variable $x_i$ and a column variable $y_i$ on the same defining battlefield.
Column compares the incoming row variables, and row's choice must agree with column's whenever $y_i$ is zero or one.
For each wire $e:i \to j$, add a relay with a row variable $x_e$ and a column variable $y_e$. The red and blue relay variables will enter the receiving node's comparison with opposite signs. To obtain the required negative coefficient on both source inputs, a red relay will encode $1-x_i$ and a blue relay will encode $x_i$. Each player has her own defining troop and alternative, and the two defining troops lie on the same battlefield.
There are two further battlefields per node, one for outgoing wires and one for incoming wires.
Fix a sufficiently large constant $k$.
The alternative troops connect a node to its relays on these two battlefields, as shown in \cref{fig:private:layout}.
An absent wire leaves a singleton at its level.
\begin{figure}[!htbp]
\centering
\begin{tabular}{@{}lccc@{}}
\toprule
Battlefield & Earlier level & Middle level & Later level \\
\midrule
Outgoing at $i$ & $y_{e_r}\ \xrightarrow{\,+\,}$ & $x_i$ & $\xleftarrow{\,-\,}\ y_{e_b}$\\
Incoming at $j$ & $x_{e_r}\ \xrightarrow{\,+\,}$ & $y_j$ & $\xleftarrow{\,-\,}\ x_{e_b}$\\
\midrule
Defining a node or relay $q$ & \multicolumn{3}{c}{$y_q\ \xrightarrow{\,+\,}\ x_q$ \qquad $y_q\ \xleftarrow{\,-\,}\ x_q$}\\
\bottomrule
\end{tabular}
\caption{An arrow shows how increasing the variable at its tail affects the choice at its head. A positive arrow favors the defining troop at the head, and a negative arrow favors its alternative.
The first two rows show the effects on the middle variable when the alternative troops occupy levels $2k$, $2k+1$, and $2k+2$.
In each of these rows $e_r,e_b$ denote that node's red and blue wires, outgoing in the first row and incoming in the second.
The reverse effects have opposite signs.
On a defining battlefield, column's troop for $y_q$ is one level below row's troop for $x_q$.}
\label{fig:private:layout}
\end{figure}

Let $K = 1/(1-p)$, so $(K-1)/K = p$ and $K+1 = 1/(1-\sqrt p)$.
Choose the incoming and outgoing multipliers close to $p$, and the defining multipliers close to $\sqrt p$ for original or blue pairs and $p$ for red pairs.
For an original row variable $x_i$, its partner $y_i$ has positive coefficient close to $K+1$, while the sum of the absolute values of the other coefficients is at most $K+(K-1)$ up to an arbitrarily small error.
For a red relay these two bounds are $K$ and $K-1$, and for a blue relay they are $K+1$ and $K$.
The first margin $2-K$ and both relay margins are positive.
In the ideal row comparison, we set the defining troop's advantage to zero when all variables equal $1/2$. When column's variable is zero or one, its displacement from $1/2$ has magnitude $1/2$. Its contribution then outweighs all terms of the opposite sign by at least half the corresponding coefficient margin. Thus row gains by agreeing with column at either endpoint, even after sufficiently small comparison errors.

Up to these approximation errors, the terms in column's comparisons that depend on the stored values are
\[
 \begin{array}{ll}
 \text{red relay on }e:i\to j & -(K-1)x_e-(K-1)x_i,\\
 \text{blue relay on }e:i\to j& -K x_e+K x_i,\\
 \text{original node }j& -K x_j+K x_{e_r}-(K-1)x_{e_b} .
 \end{array}
\]
Here $e_r,e_b$ are the red and blue wires entering $j$, and an absent wire contributes zero.
For example, a red relay reads a later row troop both on its defining battlefield and on its alternative battlefield.
The latter comparison subtracts the alternative gain, and an increase of $x_i$ removes mass from that alternative, giving a negative coefficient on $x_i$.
Write each variable contribution in centered form, with $x-1/2$ in place of $x$.
Set the row biases and both column relay biases to zero.
The ideal relay comparisons are then $(K-1)(1-x_i-x_e)$ on a red wire and $K(x_i-x_e)$ on a blue wire.
Let $I_r,I_b$ indicate whether node $j$ has an incoming red or blue wire, respectively, and let $\mathrm{src}(r),\mathrm{src}(b)$ be their respective source nodes when present.
Give its column comparison centered bias $K(c_j-(1+I_r+pI_b)/2)$, rounded to a rational within the chosen error.
After inserting the relay targets $1-x_i$ and $x_i$, respectively, the ideal comparison is $K(c_j-I_r x_{\mathrm{src}(r)}-pI_b x_{\mathrm{src}(b)}-x_j)$, with absent terms omitted.
Let $z_{\min}$ be the smallest marked value and $\xi$ the raw WSNE tolerance.
Write $\nu$ for a bound on the error of each comparison with the actual stored values inserted and $\rho = \xi W'/z_{\min}$ for the scaled loss permitted by the WSNE condition.
If a comparison has ideal value $\alpha(t-x)$ with $\alpha > 0$ and $x < \clip{t}-(\nu+\rho)/\alpha$, its actual value exceeds $\rho$.
Conditional on the spending total at which column chooses between the two troops, only her defining troop can then be supported. Thus $y=1$, and row's agreement with column gives $x=1$, a contradiction.
The reverse inequality follows with $y = 0$.
Thus each relay error is at most $(\nu+\rho)/(K-1)$.
At an original node the same comparison gives error at most $(\nu+\rho)/K$ when evaluated at the actual incoming relay probabilities. Replacing them by their targets changes the input to the clipping map by at most $(1+p)(\nu+\rho)/(K-1)$. Since clipping is $1$-Lipschitz, the total error is at most $(\nu+\rho)(1/K+(1+p)/(K-1)) < 4(\nu+\rho)$.
Choose the bias accuracy, parameter boxes, and tolerances in \cref{lem:private:spending} so that $\nu+\rho < \min\{\kappa/4,(2-K)/2\}$.
The second threshold is a lower bound on row's ideal payoff advantage from agreeing with column at either endpoint.
The required upper bound on $\nu+\rho$ is a positive constant independent of the circuit size.
The raw tolerance $\xi$ can shrink as the circuit grows.

\subsection{Separating the marked troops}\label{sec:private:parameters}
We give details of the geometric parameters because the decoder conditions on a choice between two troops of the same player. A third troop of hers with the same tail value would invalidate that step.
For each node $i$ we choose four parameters separately. The multipliers $s_i,t_i$ lie near $p$, and the tail values $z_i,w_i$ lie near $p^{k+1/2}$ and $1.05p^{k+1/2}$, respectively.
On the outgoing battlefield the multiplier is $s_i$ and row's geometric tail at level $2k+1$ is $z_i$.
On the incoming battlefield the multiplier is $t_i$ and column's geometric tail at that level is $w_i$.
We choose narrow intervals with rational endpoints independently of the circuit.
The entire $s_i$ interval lies above the $t_j$ interval by a positive constant, and we choose them close enough that every $(s_i/t_j)^{k+1}$ is close to one.
All first tails are then bounded away from one.
On an original defining battlefield, we place the row troop at $2d$ with $d = 2k+1$, let $P = z_i$, $Q = w_i$, and take multiplier $P^{1/d}$.
Choose column's level-one tail $h = Q P^{1/d}/P$. Her tail at level $2d-1$, immediately below row's designated level, is then $Q$. The required inequalities $P^{1/d}<h<1$ are equivalent to $1<Q/P<P^{-1/d}$.
On a relay $i \to j$ we use $l = k$ for red and $k+1$ for blue, $P = t_j^l$, $Q = s_i^l$, and $d = k+1$ for red and $2k+3$ for blue.
The same formulas give the multiplier and amplitude.
As $k$ increases the red multiplier approaches $p$ and the other defining multipliers approach $\sqrt p$.
Choosing $k$ first and the boxes sufficiently narrow gives the required coefficient margins.

To check multiplicities, the even tails on an outgoing battlefield are $s_i^a$ and the two odd sequences are $z_i s_i^{a-k}$ and $s_i^{a+k+1}/z_i$.
On the incoming battlefield use $t_i,w_i$ and exchange the players.
On a defining battlefield the even tails are $P^{a/d}$, and the odd column and row tails are respectively $QP^{(a-d+1)/d}$ and $P^{1+a/d}/Q$.
The intended equalities on the row side are the pairs at $z_i$ and $t_j^l$, and on the column side the pairs at $w_i$ and $s_i^l$.
The other relay color cannot repeat the required even power $t_j^k$ or $t_j^{k+1}$, since it would need an integer index $k(2k+3)/(k+1)$ or $(k+1)^2/k$.
The unmatched neighbors on the incoming and outgoing battlefields are $w_jt_j^{\pm1}$ or $z_i s_i^{\pm1}$.
Each absent wire leaves its even power as a singleton.
On an original defining battlefield the unmatched neighbors are $w_i z_i^{1/d}$ and $z_i^{1-1/d}$.
On a relay defining battlefield they are $s_i^l t_j^{l/d}$ and $t_j^{l-l/d}$.
In $s_i^l t_j^{l/d}$, the exponent of $s_i$ distinguishes the colors even on parallel wires.
In $t_j^{l-l/d}$, the exponent is nonintegral, and equality with the other color's even powers would require $k^2(2k+3)/(k+1)^2$ or $2(k+1)^3/[k(2k+3)]$ to be integral.
The respective numerators are $1$ modulo $k+1$ and $2$ modulo $k$.
All other formally distinct monomials differ on an independent variable or its exponent.
Only marked multiplicities on their own side matter.

The marked tails have a positive constant lower bound throughout the parameter boxes.
In the separation test we include all levels on either side whose geometric tail can exceed half that bound.
Only a constant number of levels per battlefield qualify, and the exponents in their monomials have a common denominator $D_0$ depending only on $k$.
We choose each free parameter as $(1-1/G)^{D_0 E}$, where $G$ is a polynomially large integer.
Each fixed open parameter interval admits $\Omega(G)$ choices of the integer $E$.
Each equality we must avoid between two formally different monomials gives one linear equation in the exponents.
We assign the exponents in order, avoiding each equation at its last variable with a nonzero coefficient.
There are polynomially many exclusions, and rational comparisons find suitable exponents.
Distinct resulting powers at the tested levels differ by $\Omega(1/G)$.
All battlefield values are rational with polynomial bit length.
Identically equal monomials on opposite sides need no separation.
The multiplicity check above treats equalities on each marked troop's own side, and the choice of integer exponents separates every other pair of tails required by \cref{lem:private:spending}.

To finish, let $\xi$ be the WSNE tolerance in raw payoff units from \cref{lem:private:spending}. For each player, sum the raw values she assigns to all the battlefields, and let $U$ be the larger of the two sums.
Given an ordinary normalized $(\xi/U)^2/16$-NE, we first decompose any flow into an explicit support.
We then delete from each player's strategy all allocations of normalized deficit greater than $\xi/(2U)$ and renormalize.
By Markov's inequality at most $\xi/(8U)$ mass is removed per side, so each surviving allocation has raw deficit at most $\xi$ against the opponent's renormalized strategy.
Using these renormalized strategies, for each marked pair we compute the joint probability that $S=l$ and the allocation buys the defining troop. Dividing by $\Pr(S=l)>0$ gives the encoded coordinate.
These operations compute rational coordinates of polynomial bit length for every qualifying target output.
The original row coordinates $x_i$ satisfy the inequalities of \cref{lem:private:circuit}, so its threshold decoder returns a solution of the source instance.
\Cref{sec:precision} converts this reduction and the three-player reduction to positive integer values and error $m^{-\gamma}$.

\section{Hardness with three players and common values}\label{sec:common}
With common values a battlefield cannot pay two different rewards for the same win.
Our reduction uses the different effects of two nearby bids on the equilibrium distributions of the opponents.
The three Blotto players are an encoding player $P$ and two opponents $S,T$, called guards. We use raw units for their battlefield values and payoffs in this section and in \cref{app:gates,app:guards}.
We adapt two features of the five-player construction of Pollatos and Kontogiannis~\cite[Sec.~7]{pollatos2026complexity}. The guards regulate payoffs on the encoding battlefields, and the total cost of the prescribed bids identifies the intended combinations of battlefields.
On each encoding battlefield we choose a level $H$ above which the guards will rarely bid.
We call $c = H+1$ the \emph{cap} on the bids prescribed for $P$ on this battlefield.
A bid of $H$ by $P$ is a \emph{short visit}, and a bid of $c$ is a \emph{high visit}.
A high visit outbids both guards whenever their bids are at most $H$.
A short visit can tie the guards, so its payoff depends on each guard's probability of bidding $H$.
The frequencies of both visits affect these probabilities.

The source is a polymatrix game in which each player chooses one of two actions and earns the sum of her payoffs against her neighbors.
A label $(i,a)$ stands for action $a$ of source player $i$.
A \emph{slot} specifies $P$'s bids on all encoding battlefields.
A \emph{list} of $k$ slots defines a distribution on encoding bids by choosing one slot uniformly.
A label prescribes the multiset of bids on each battlefield across these slots.

Two gate battlefields complete each slot to a legal allocation.
If $P$ bids $r_1,r_2$ on the gates and guard $S$ splits her budget $b$ as $(y,b-y)$, then $P$ beats both bids exactly when $b-r_2 < y < r_1$.
Each troop $P$ spends elsewhere reduces the difference between these endpoints by one.
We adjust $P$'s gate bids while preserving her encoding bids except on rare draws.
To account for endpoint ties, we shift each interval half a unit to the left or right with equal probability.
Near equilibrium, the probability of covering any given split is at least $1/k$ up to the error derived in the proof of \cref{lem:common:gates}. This lower bound lets us couple the intervals for $k$ slots so that, with high probability, successive intervals overlap and together span the splits from $0$ to $b$.
The distance between the outer endpoints then bounds the sum of the widths from below, giving an upper bound on the total spent away from the gates (\cref{fig:common:intervals}).
Four reserve battlefields make each troop a guard diverts to an encoding battlefield cost approximately one unit of reserve income.
The guard forgoes this income even if she loses that battlefield, as in a discrete all-pay auction~\cite{dziubinski2023discrete}.

The difficulty is to recover labels when the three players are free to bid anywhere.
The gates let us reconstruct from $P$'s equilibrium strategy a distribution on lists. Across its $k$ slots, each list spends at most one troop more on the encoding battlefields than a prescribed list.
Bounds on the guards' responses to arbitrary encoding bids let us trim any excess troop and repair nearly optimal lists to match a label.
We repeat the visits that encode the scores many times so that removing one troop has little effect on their frequencies.
With these frequencies in hand we can estimate how often each guard bids $H$ accurately enough to recover the label scores.

\subsection{Encoding the source payoffs}
We reduce from the degree-seven, two-action win-lose polymatrix games of~\cite[Thm.~4.6]{deligkas2024pure}.
The search problem we use from this theorem is to find a $1/4$-WSNE when utilities are summed over incident edges and each player's positive edge payoffs have been scaled to one.
For each player with a positive payoff entry, all positive entries in her edge matrices equal the same number $q_i \le 1$.
Replacing them by one scales her payoff differences by $1/q_i$.
A $1/4$-WSNE after rescaling is therefore one in the source.
Write $n$ for the number of source players and $\ell$ for the source length.
The payoff difference between actions 1 and 0 of $i$ has the form $d_i+\sum_j a_{ij}p_j$, where $p_j$ is the probability that $j$ uses action 1, $|d_i| \le 7$ and $|a_{ij}| \le 2$.

We order the $2n$ labels as $(1,0),(1,1),\ldots,(n,0),(n,1)$.
Call the two labels of player $i$ block $i$. For a distribution $x$ on the labels, write $m_i = x_{i0}+x_{i1}$ for the probability of this block. A block is occupied if $m_i>0$.
We construct scores $s_z(x)$ so that if every label of positive mass scores within $\tau = 1/(1000n)$ of the highest score, then every $m_i$ is positive and the probabilities $p_i = x_{i1}/m_i$ give a $1/4$-WSNE of the source game.
We first arrange that when every $m_i = 1/n$, the score difference within pair $i$ is $(d_i+\sum_j a_{ij}p_j)/n$.
We then add the same term to both labels of each pair to force its total mass close to $1/n$.
The encoding battlefields that supply these scores are called ordinary battlefields.
We later add one selector battlefield per label.
On an ordinary battlefield $f$, a short visit bids one below its cap and a high visit bids the cap.
Label $z$ prescribes $S_{zf} \in \{0,1\}$ short visits and a nonnegative integer $H_{zf}$ high visits to $f$, each in a different slot.
On each battlefield separately, labels prescribing a high visit precede all labels prescribing a short visit in the order just defined.
Write $a = 4/3$.
We choose a coefficient $k_f > 0$ for each ordinary battlefield and a bias $b_z$ for each label.
The score we want to realize is
\begin{equation}\label{eq:common:score}
 s_z(x)=b_z+\sum_f k_f S_{zf}\sum_y (S_{yf}+a H_{yf})x_y .
\end{equation}
The outer factor $S_{zf}$ counts the short visit that can tie the guards.
The inner sum is the expected number of visits to $f$ when the label is drawn from $x$, counting each short visit once and each high visit $a$ times. Both kinds of visits affect how often the guards bid at the top.

For each edge $i < j$, we give $(i,1)$ and $(j,\sigma)$ short visits on the same battlefield with coefficient $|a_{ij}|$, choosing $\sigma = 1$ for positive $a_{ij}$ and $0$ otherwise.
Writing $x_{i0}=m_i-x_{i1}$ and $x_{j0}=m_j-x_{j1}$, the coefficient of $x_{j1}$ in $s_{i1}-s_{i0}$ is $a_{ij}$, as is the coefficient of $x_{i1}$ in $s_{j1}-s_{j0}$. The other terms involve the player's own action or the mass of a block.
To adjust the reverse coefficient by $b = a_{ji}-a_{ij}$, we assign a short visit to $(j,1)$ and a high visit to $(i,\sigma)$ on a battlefield with coefficient $|b|/a$, now choosing $\sigma$ by the sign of $b$.
We omit any battlefield whose coefficient is zero.
Let $\gamma_i \ge 0$ be the resulting coefficient of $x_{i1}$ in player $i$'s own score difference.
To cancel it, we assign a short visit to $(i,1)$ and a high visit to $(i,0)$ on a battlefield with coefficient $3\gamma_i$.
It adds $4\gamma_i m_i-\gamma_i x_{i1}$ to the difference.
The difference is now $\sum_j a_{ij}x_{j1}+\sum_j\eta_{ij}m_j$ for explicit coefficients $\eta_{ij}$.
Give $(i,1)$ bias $(d_i-\sum_j\eta_{ij})/n$.
Each label visits at most fifteen such battlefields.
Indeed each of seven edges uses at most two, and there is one self correction.
Also $\gamma_i \le 7(2+3) = 35$. For player $i$, each incident edge contributes at most $2+4$ to the sum of the absolute coefficients of the masses $m_j$, and the self correction contributes at most $140$.
In particular, $\sum_j|\eta_{ij}| \le 1000$. For every distribution $x$, the contribution of these battlefields and the bias to any label's score has absolute value at most $1000$.

It remains to make $m_i$ close to $1/n$.
For each $i = 2,\ldots,n$, introduce a battlefield with coefficient $H_0 = 10^{10}n^2$.
Each label of $i$ makes one short visit there, and each label of $i-1$ makes $J = 2n$ high visits.
Add $H_0(aJ+1)/n$ to each bias of block 1.
Writing $\chi = 1/(aJ)$, the added score in units of $aJH_0$ is $c_1 = (1+\chi)/n$ in block 1 and $c_i = m_{i-1}+\chi m_i$ in block $i \ge 2$.
If each supported label is within $\tau$ of the largest score, each occupied block has $c_i$ within $e = (2000+\tau)/(aJ H_0)$ of $\max c$.
An occupied block other than the first must have an occupied predecessor since $\chi+e < c_1$.
Therefore block 1 is occupied and $m_i \le c_{i+1} \le c_1+e$ for $i < n$.
Since $(n-1)(c_1+e) < 1$, the last block is occupied and hence all blocks are.
Writing $d'_i = m_i-1/n$ gives $|d'_i+\chi d'_{i+1}| \le e$ for $i < n$.
Summing and using $\sum_i d'_i = 0$ gives $|d'_n+\chi d'_1| \le (n-1)e$.
Thus $\max_i|d'_i| \le (n-1)e/(1-\chi) < 10^{-6}/n^2$.
The added scores are the same on both labels in a block.
Condition on the pair for each player, setting $p_i = x_{i1}/m_i$.
Since $\sum_j|a_{ij}| \le 14$, the discrepancy between the within-pair difference and $(d_i+\sum_j a_{ij}p_j)/n$ is at most $1014\cdot10^{-6}/n^2$.
Every supported source action therefore has deficit below $1/4$.
Multiply each $k_f$ and each $b_z$ by four.
The coefficients $k_f$ are now integers, and a supported label gap of $4\tau$ suffices in these scaled units.

\subsection{A list of allocations for each label}\label{sec:common:lists}
A list consists of $k$ slots, each specifying a vector of bids on the encoding battlefields.
A visit is a positive bid on one battlefield in one slot.
Two gate bids complete each slot to a legal allocation.
We choose a slot uniformly to obtain a mixed deviation.
In the intended list for each label, $P$ spends a total of $D$ troops on encoding battlefields, summed over all $k$ slots.
It repeats each prescribed ordinary visit $R$ times and uses a dedicated selector battlefield once.
On a battlefield with cap $c$, a high visit bids $c$ and a short visit bids $c-1$.
The two gates in \cref{lem:common:gates} will let $P$ attach any list of total spend at most $D$ to a feasible deviation.
Conversely they let us reconstruct from her actual strategy a distribution on lists of total spend at most $D+1$.

We need one adjustable value per label to set its constant bias without changing the interaction in \eqref{eq:common:score}.
For this purpose we give each label $z$ its own ordinary calibration battlefield with coefficient $k_f = 1$.
Only $z$ visits it, always with high bids.
Let $Q = 10^5(20+J+\lceil\max_z|b_z|\rceil)$.
Choose $Q_z \in \{Q,Q+1\}$ high visits on it so that $z$ prescribes an odd number of high visits across all ordinary battlefields.
Counting at most fifteen battlefields for edges and self corrections, two for block masses and one for calibration, each label uses at most eighteen distinct ordinary battlefields.

We choose the bid amounts to meet three requirements.
Repeating each ordinary visit $R$ times amplifies the payoff differences we need to distinguish relative to the gain from one extra troop.
Rounding bids to zero or to their caps can change the total spend.
Whenever the rounded caps sum close to $D$, their multiplicities must match those prescribed by one label.
Finally, the number $k$ of slots must keep even repeated visits rare in any one draw.
Let $m$ count the ordinary and selector battlefields, and let $q_{\max}$ be the largest number of visits prescribed by any one label before repetition.
We set
\begin{align*}
 N_0&=\big\lceil 10^8(1+\ell+m+Q+J+\textstyle\sum_f k_f+\sum_z|b_z|+q_{\max})^2\big\rceil,\\
 R&=2N_0^{20}+1,\qquad C=R N_0^3,\qquad L=256(C+1),\qquad Z=10(C+1)(m+1)^{37}.
\end{align*}
Assign the ordinary battlefields distinct indices $f \in [m]$.
After removing the selector, we will use the base-$Z$ digits of the tags $t_f$ to test whether the ordinary visit counts match its label.
Set
\begin{align*}
 t_f&=\sum_{u=0}^{36}f^u Z^u,\qquad M_{\rm tag}=10^4 N_0^4 C(1+\textstyle\sum_f t_f),
       \qquad C_0=L M_{\rm tag},\\
 c_f&=L(M_{\rm tag} k_f+t_f)+1,\qquad D=8C_0 R N_0^2+L/2,\qquad k=D N_0^6,\qquad \mu=R C_0/k .
\end{align*}
The selector cap of label $z$ is $c_z = D+R d_z-R\sum_f(S_{zf}+H_{zf})c_f$, where $d_z = \sum_f S_{zf}$.
This makes the intended spend exactly $D$.
The $k$ slots are numerous enough to place all prescribed visits in distinct slots.
This placement gives one realization of a label.
A label specifies only the multiset of bids on each battlefield, so visits to different battlefields may also occupy the same slot.
For fixed guard strategies write $w(a)$ for $P$'s expected winnings on the encoding battlefields when she bids $a$.
We score a list $a^1,\ldots,a^k$ by $\sum_{s = 1}^k(w(a^s)-w(\mathbf 0))$. This is $k$ times $P$'s expected gain over bidding zero on the encoding battlefields when she draws a slot uniformly.
Since winnings add across battlefields, every placement of a label's visits has the same score.
The gate construction accommodates every placement of the same total cost.
The ordinary caps are odd, as are the selector caps by the parity choice above.
Ordinary caps lie between $C_0$ and $N_0 C_0$, and selectors exceed $3D/4$.
Also $1/(9N_0^8) \le \mu \le 1/(8N_0^8)$ and $R\mu \ge (2/9)N_0^{12}$.

\begin{lemma}\label[lemma]{lem:common:caps}
If a multiset of at most $C$ caps has sum within $L/4$ of $D$, it contains exactly one selector, for some label $z$, and exactly $R(S_{zf}+H_{zf})$ copies of the cap of each ordinary battlefield $f$.
\end{lemma}
\begin{proof}
The multiset contains exactly one selector because two are too large, while with none the residue modulo $L$ is at most $C$, too far from $L/2$.
After removing selector $z$, the sums of $M_{\rm tag}k_f+t_f$ must agree with those of the intended repeated ordinary visits.
Otherwise the discrepancy is at least $L$ before the unit residues and $Rd_z$, each bounded by $C$.
Modulo $M_{\rm tag}$ the tag sums then agree as integers.
No base-$Z$ digit carries, so the two multisets have the same moments through degree 36.
If $\Delta_j$ is the recovered multiplicity minus the prescribed multiplicity of $j$, there are at most eighteen indices $I$ with $\Delta_j < 0$.
On integer identifiers $\prod_{i \in I}(4(X-i)^2-1)$ is negative exactly on $I$.
Unless every multiplicity agrees, summing this polynomial against $\Delta$ gives a strictly positive number, contradicting the moment equalities.
This argument also covers competitors with many more distinct battlefields than any intended label.
\end{proof}

\begin{figure}[H]
\centering
\begin{tikzpicture}[x=1.0cm,y=2.0cm,font=\small]
\draw[->] (-.4,0) -- (5.9,0) node[right] {bid};
\foreach \j/\mass/\lab in {0/.8/{0},1/.93333/{1},2/1.06667/{2},3/.93333/{3},4/1.06667/{H},5/0/{H+1}} {
  \draw[very thick] (\j,0) -- (\j,\mass);
  \fill (\j,\mass) circle (1.6pt);
  \node[below] at (\j,0) {$\lab$};
}
\node[above] at (0,.8) {$\delta$};
\node[above] at (1,.93333) {$2-a\delta$};
\node[above] at (2,1.06667) {$a\delta$};
\node[above] at (4,1.06667) {$a\delta$};
\node[below] at (4,-.23) {short};
\node[below] at (5,-.23) {high};
\end{tikzpicture}
\caption{A guard's reference bids when $P$ bids zero.
The stem at $j$ has height $W\Pr(\text{guard bids }j)$, shown for $H = 4$, $\delta = 4/5$, and $a = 4/3$.
The odd and positive even masses alternate for larger even $H$.
At $H$ a short visit can tie a guard.
At $H+1$ a high visit wins outright.}
\label{fig:common:guard}
\end{figure}
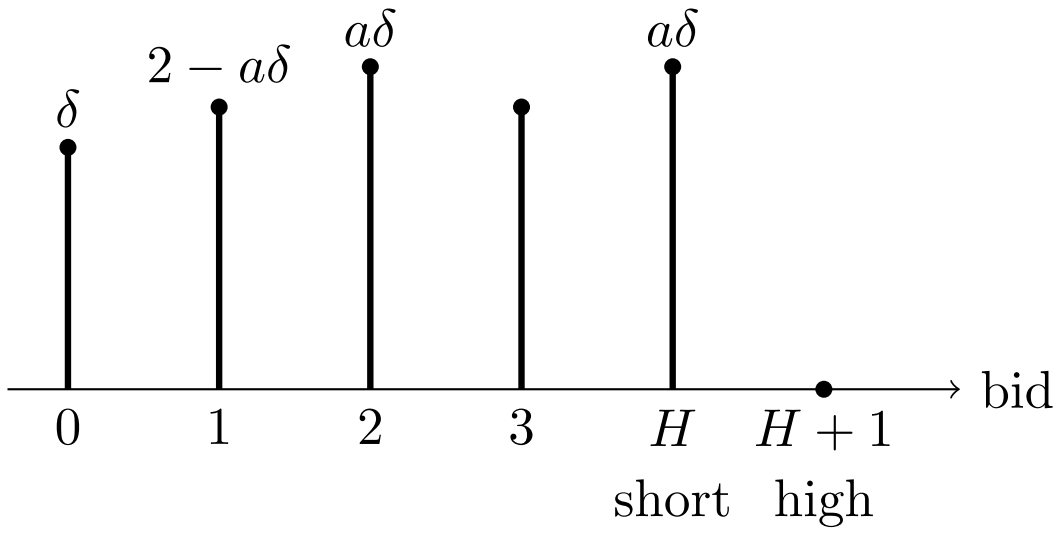

\paragraph{Setting the common values.}
On a battlefield of cap $c$ let $H = c-1$ and give every player value $W = H+\delta$.
When $P$ always bids zero and each guard pays one unit per troop, we use as reference the bid distribution on $0,\ldots,H$ that makes the other guard indifferent among these bids (\cref{app:guards}). It assigns probability $\delta/W$ to zero and $y^*=a\delta/W$ to $H$ (\cref{fig:common:guard}).
Against two independent draws from this distribution, $P$ gains $W-\delta^2/(3W)$ by raising her bid from zero to $H+1$. The last troop, which raises her bid from $H$ to $H+1$, earns $\lambda = W(y^*-(y^*)^2/3)$.
On an ordinary battlefield other than a calibration battlefield let $s_f$ be a cut index with high labels at or below it and short labels strictly above it.
Set $\delta_f = (1+s_f/N_0^2)/a$.
Then $0 \le 1+s_f/N_0^2-\lambda < 1/C_0$.
If a label prescribes a high visit on one such battlefield and a short visit on another, the first cut index is larger than the second.
Raising a bid from short to high thus earns at least $1/N_0^2-1/C_0$ more on the first battlefield than on the second.
Set $\delta = .81$ on the selectors.

To calibrate $z$, let $A_z$ be the sum of $P$'s gains over bidding zero against the reference guards from all visits except those to its calibration battlefield. This sum includes all $R$ repetitions of each other ordinary visit and the single selector visit. On its calibration battlefield, set
\[
 T_z=D-.19 RQ+R\mu b_z,\qquad
 \delta_z=(T_z-A_z)/(RQ_z)-H .
\]
At $\delta_z=.81$, the linear part $H+\delta_z$ of the gain from a high calibration visit is $.19$ below the cost $H+1$ of the bid.
Apart from calibration, there are at most $J+19$ ordinary visits before repetition and one selector visit. For each, the difference between the bid and $P$'s gain over bidding zero against the reference guards is bounded by a constant.
The needed change from $.81$ has size at most $[2R(J+21)+R\mu|b_z|]/(RQ_z) < .009$.
Thus $.80 \le \delta_z \le .82$. On every encoding battlefield $P$'s gain from raising $H$ to $H+1$ against the reference guards lies between $.95$ and $1.13$. It exceeds $1.06$ on the calibration and selector battlefields.
Against the reference guards, the score of this label's list differs from $T_z$ by $-RQ_z\delta_z^2/(3W)$.
In units of $R\mu$ its absolute error is at most $Q_z/(3C_0\mu) < 1/(10^6 n)$.
In particular all the values we have specified are rational.

\subsection{Recovering labels from an arbitrary equilibrium}\label{sec:common:repair}
We use the gates to recover lists from $P$'s equilibrium strategy and the reserves to bound what a guard could gain by changing her encoding bids (\cref{app:gates}).
Let $V$ be the total value of the encoding battlefields and $B$ the largest budget. Set $P_0 = \lceil10^6(k+D+N_0+\sum c+1)\rceil$, where the sum includes the selector caps.
A $d$-list will mean a list whose total spend over all slots is at most $d$.
At the raw regret $\eta$ of \cref{lem:common:gates}, we can construct a random $(D+1)$-list and couple its uniformly selected slot to $P$'s actual encoding allocation so that their bids agree on every encoding battlefield except on an event of probability at most $p_{\rm fail}$.
The common randomness used to recover this list belongs to $P$ and is independent of both guards' allocations.
On every encoding battlefield the mean bid of $P$ is at most $m_0 = 2N_0^{-6}$.
On each encoding battlefield, consider the game between the two guards with $P$'s bid drawn from its actual marginal. A guard may bid any nonnegative integer and receives her winnings minus one unit for each troop she bids. Write $r$ for the sum, over both guards and all encoding battlefields, of their ordinary regrets in these games.
By \cref{lem:common:coarse}, $r \le 30/k$.
Once the other construction parameters have been chosen, we can make the coupling error smaller than any prescribed inverse polynomial in them by increasing the gate value and reducing the raw regret tolerance.

Against the actual guards, $P$'s gain over bidding zero and each one-troop increment differ from the reference by at most $1240(m_0+Wr) < 1/(10N_0^2)$ on a battlefield of value $W$.
One more troop can increase $P$'s payoff by at most ten.
We trim a single troop from each recovered list that exceeds $D$.
For a trimmed list let $g$ be the difference between the best score of a $D$-list and its score, both evaluated against the actual guards.
The estimate we will use is $\E g \le 11$.
These estimates hold for arbitrary encoding bids by \cref{lem:common:coarse}.

Call a battlefield in a particular slot a \emph{site}.
At each site of a trimmed list we round the bid to the nearer of zero and the battlefield's cap.
A site rounded to its cap is a \emph{selected visit}, and a positive bid rounded to zero is a \emph{stray bid}.
Let $\Phi$ be the sum of all rounding distances plus the number of unspent troops in the list before rounding, out of its budget $D$.
For $1 \le j < c$, the two reference guard distributions bound $P$'s expected winnings from bid $j$ by $(j+2)^2/W$.
For $j \le c/2$, her gain over bidding zero against the actual guards is at most $.6j$. This follows by applying the preceding bound separately for $j\le20$ and $j>20$ and using the perturbation bound above.
For $c/2 < j \le c$, use $j^2/c \le j-(c-j)/2$, with additive slack nine including the perturbation.
Above $c$, her winnings are at most the battlefield value $W<c$.
Fewer than $C$ entries exceed half their cap since their number is at most $2D/C_0$.
The whole list thus has score at most $D-.4\Phi+9C$.
Every prescribed list has score at least $D-3RN_0$ by calibration and the per-visit error.
If $g \le L/100$, then $\Phi \le (9C+3RN_0+g)/.4 < L/4$.
The sum of the selected caps is then within $L/4$ of $D$.
By \cref{lem:common:caps}, exactly one selected visit is on a selector, which identifies the label $z$, and the ordinary visit counts match those prescribed by $z$.

For a list with $g \le L/100$, we now repair the bids it had before rounding.
On each battlefield the recovered label tells us how many selected visits must be short and how many must be high.
\begin{enumerate}
\item \emph{Clear stray bids and fill shortfalls.}
Let $F$ be the sum of the troops in stray bids, the troops spent above caps, and the unspent troops.
The bids below their selected caps lack $Rd_z+F$ troops in total.
We clear the stray bids, lower overbids to their caps and use the $F$ available troops to fill $F$ of these shortfalls.
A stray of size $j \le L/4$ earns less than $j/50$ by $(j+2)^2/W$ and the small perturbation.
Lowering an overbid to its cap loses at most $12Wr < .02$ per overbid.
Indeed, the cap wins outright unless some guard bids above $H$, an event of probability at most $12r$ by \cref{lem:common:coarse}.
Every restored near-cap troop earns more than $.9$, and a troop before the last earns more than $1.8$.
For a raise from $j-1$ to $j$ with $c-L/4 \le j \le H$, consider the event that guard $S$ bids $j-1$ or $j$ and guard $T$ bids at most $j-2$, and the event with the guards interchanged.
These events are disjoint. On either event, raising the bid increases $P$'s share by one half.
Under the reference distribution the two adjacent masses sum to $2/W$, and the probability of bidding at most $j-2$ is at least $1-(L/4+3)/W > .99$ by equation~\eqref{eq:common:guard-reference}.
The reference gain is therefore at least $2\cdot .99$ and the coarse perturbation preserves the bound $1.8$.
Clearing and filling thus gains at least $(.9-.02)F = .88F$ and changes at most $2F$ sites.
\item \emph{Leave at most one troop missing at each visit.}
If a selected visit still lacks two or more troops, we transfer one to it from another selected visit at its cap.
Such a donor exists because only $R d_z$ troops are still missing and there are more than $R d_z$ selected visits.
This transfer gains at least $1.8-1.14 = .66$, including the perturbation of the donor's last gain.
\item \emph{Match the shortfalls to the prescribed short visits.}
Whenever an intended high visit is one troop below its cap, an intended short visit must still be at its cap.
We transfer one troop from the short visit to the high visit and repeat until all visits have their prescribed bids.
The cut ordering gives an actual gain greater than $1/(3N_0^2)$ per transfer.
Calibration and selector highs also satisfy this bound, since their reference last gain exceeds $1.06$ and raising any prescribed short bid to its cap earns at most $1+2n/N_0^2$ under the reference bids.
\end{enumerate}
Each transfer in the last two steps changes at most two sites.
Across all three steps the number of changes per unit of gain is at most $\max\{2/.88,2/.66,6N_0^2\} = 6N_0^2$.
Since the total gain is at most $g$, the repair changes at most $6N_0^2g$ sites.
The initial trim can change one additional site.
Each selected visit stays in its original slot, with its final bid set to the prescribed short or high bid for that battlefield.

In particular every maximizing list is prescribed up to such placements.
Write $G_z$ for the score of a prescribed list for label $z$ against the actual guards.
This is computed from the guards' given marginals, before decoding a distribution on labels.
For each list with $g > L/100$, choose a label maximizing $G_z$ and replace the list by a fixed placement of that label's visits in the $k$ slots.
By Markov's inequality, $\Pr(g > L/100) \le 1100/L$.
We break ties deterministically when trimming, repairing and selecting a maximizing label, so these operations depend only on the entire list.
Let $x$ denote the distribution on the resulting labels.
Repairs only improve scores, so
\begin{equation}\label{eq:common:physical}
             \E_{z\sim x}[\max_y G_y-G_z]\le11 .
\end{equation}
On an ordinary battlefield $f$, couple $P$'s actual bid $X_f$ to the corresponding bid $X'_f$ in the repaired list by using the same slot index before and after repair.
The index is uniform independently of the list, and the two guards are independent of this coupled pair.
Counting changed sites gives
\begin{align}
 T_f &:=\E[(1+X_f+X'_f)\ind\{X_f\ne X'_f\}]\notag\\
 &\le(B+D+2)p_{\rm fail}+1000c_f N_0^2/k+5000D/(kL). \label{eq:common:coupling}
\end{align}
The first term charges failure of the original coupling.
On a good list $\Phi < L/4$, so even before trimming each bid on $f$ is at most $c_f+L/4+1$.
Each changed site therefore contributes at most $4c_f$ before division by $k$.
The trim and repair together contribute at most $4c_f(1+6N_0^2\E g)/k$ in expectation, giving the middle term.
On a bad list each differing site uses at least one troop in one of the two lists.
Its contribution is at most twice their combined spend at that site, and hence the sum is at most $2((D+1)+D) = 4D+2$.
Multiplying by $1100/(kL)$ gives the last term.
Thus $T_f/\mu \le 2000N_0^3/R+6000N_0^3/L+P_0^{-40}$ with the gate accuracy chosen below.
The repaired probabilities of bids $c_f-1$ and $c_f$ are
\[
 u=(R/k)\sum_z S_{zf}x_z,\qquad v=(R/k)\sum_z H_{zf}x_z,\qquad u+v\le\mu N_0/C_0 .
\]

\paragraph{Reading the equilibrium.}
We show that for every label $z$, its score $G_z$ against the actual guards satisfies
\begin{equation}\label{eq:common:score-comparison}
 \left|G_z-(D-.19 RQ)-R\mu s_z(x)\right|\le R\mu/(10^4 n).
\end{equation}
The calibration in \cref{sec:common:lists} gives the reference list score $D-.19 RQ+R\mu b_z$ up to its stated error.
For the interaction term we use the guard estimate of \cref{lem:common:fine}.
At a short visit, the actual gain over bidding zero equals the reference gain plus $W(u+av)$, up to absolute error at most $4000$ times
\[
        u+v+W(u+v)^2+T_f+Wr+m_0/W .
\]
At a high visit the gain differs from its reference value by at most $322(m_0/W+Wr)$.
Summing $W(u+av)$ over the repeated short visits and dividing by $R\mu$ gives the interaction in equation~\eqref{eq:common:score} with $W/C_0$ in place of $k_f$.
By construction of the tags, $|W/C_0-k_f|<1/(10^3N_0^4)$.

On an ordinary battlefield $Wr/\mu \le 30N_0/R$, $(u+v)/\mu \le N_0/C_0$, and $W(u+v)^2/\mu \le \mu N_0^3/C_0$.
On the selector $Wr/(R\mu) \le 60D/(R^2C_0)$, and $m_0/(W\mu) \le 18N_0^2/C_0$ throughout.
Substitute these bounds and \eqref{eq:common:coupling} in the two error estimates, using $C_0 > L > R$, $P_0 \ge R$, $\mu < 1$ and $D \le 9C_0RN_0^2$.
A label prescribes at most eighteen ordinary short visits and at most $N_0$ ordinary high visits before repetition.
Each occurs $R$ times, and the selector is visited once.
In units of $R\mu$, the total error from the guards is at most
\[
 4000\left(
 \underbrace{18\cdot \frac{8100N_0^3}{R}}_{\text{ordinary short visits}}+
 \underbrace{N_0\cdot \frac{50N_0^2}{R}}_{\text{ordinary high visits}}+
 \underbrace{\frac{560N_0^2}{R}}_{\text{one selector visit}}
 \right)\le \frac{10^9N_0^3}{R}<\frac{1}{2\cdot10^4n},
\]
where $R > 2N_0^{20}$ and $N_0 \ge \max(n,10^8)$.
After division by $R\mu$, the factors multiplying the differences $W/C_0-k_f$ sum to at most $18(1+a)N_0$ for each label $z$.
Adding their contribution and the calibration error of at most $1/(10^6n)$ proves \eqref{eq:common:score-comparison}.

Delete labels with $\max_y G_y-G_z > R\mu/(10^4 n)$ and condition on the rest.
By equation~\eqref{eq:common:physical} the discarded mass is at most $11\cdot10^4 n/(R\mu)$.
By \eqref{eq:common:score-comparison}, each retained label $z$ satisfies $\max_y s_y(x)-s_z(x) \le 3/(10^4 n)$ before conditioning.
Every coefficient of the linear part of its score is at most $N_0^3$, so conditioning changes any difference by at most four times the discarded mass times $N_0^3$, below $1/(10^4n)$.
Under the conditioned distribution, every retained label scores within $4\tau$ of the highest score. The within-pair decoding therefore gives a $1/4$-WSNE.

The decoder first decomposes any input flows.
The coupling in \cref{lem:common:gates} has a path decomposition of polynomial size. Each slot carries the bids on the other battlefields from the same draw as its adjusted gate interval, so the decoder recovers the encoding bids for each list.
Since every maximizing $D$-list realizes a label, the deficit of a trimmed list $(a^1,\ldots,a^k)$ is
\[
 g=\max_{z}G_z-\sum_{s=1}^k\bigl(w(a^s)-w(\mathbf 0)\bigr).
\]
The guards' bid marginals give $G_z$ for all $2n$ labels and the $k$ slot payoffs for each trimmed list.
The decoder can thus test $g \le L/100$ on each list, perform the repair or replacement, and compute the retained label masses and conditional source strategies in polynomial time.
The exponents in the construction are constants, so the budgets themselves and the reciprocal normalized target tolerance are polynomial in the source length $\ell$.
This completes the reduction subject to the gate and guard estimates proved below.

\section{Precision and positive integer values}\label{sec:precision}
Each reduction in \cref{sec:private,sec:common} produces a Blotto game with $n_0\in\{2,3\}$ players and an inverse-polynomial error $\delta$ in normalized payoff units. From any $\delta$-NE of that game we can recover a solution to the source instance.
To obtain \cref{thm:hard}, we first add $\lceil 2n_0/\delta\rceil^{\lceil1/\gamma\rceil}$ zero-valued battlefields.
Writing $m'$ for the resulting number, we have $(m')^{-\gamma} \le \delta/(2n_0)$.
Set $Q = \lceil4n_0m'/\delta\rceil$. For each player's normalized values $v$, including zeros on the added battlefields, give battlefield $j$ the integer value $1+\lfloor Qv_j\rfloor$. Add the remaining $Q-\sum_j\lfloor Qv_j\rfloor$ to the first battlefield so that her values sum to $Q+m'$.
The resulting vector dominates $Qv$ coordinatewise.
Its normalized row is therefore $(Qv+m'r)/(Q+m')$ for some probability vector $r$.
The change in any pure or mixed payoff is at most $m'/Q$, and identical rows receive identical values.
An $(m')^{-\gamma}$-NE in this positive-integer game has regret at most $(m')^{-\gamma}+2m'/Q \le \delta/n_0$ in the zero-padded game.

Delete the bids on the added battlefields from each returned allocation. A player may now spend less than her budget.
Every deviation spending at most its budget extends to a legal padded deviation by putting the player's unspent troops on a zero-valued battlefield.
The projected profile hence has the same regret bound for such deviations.
The next lemma shows how to spend the remaining troops while controlling every player's regret.
\begin{lemma}\label[lemma]{lem:precision:fill}
Suppose a product profile uses allocations that spend at most their budgets. For each player $i$, let $r_i$ be her regret against deviations that spend at most $B_i$ troops.
If the values are common, or there are two players whose normalized values each sum to one, we can fill every allocation to its exact budget so that each player's ordinary regret is at most $\sum_i r_i$.
The operation preserves rational probabilities and does not increase the support sizes.
\end{lemma}
\begin{proof}
First suppose the values are common. Choose a fixed battlefield on which each player spends any unused troops. If only player $h$ does so, her expected payoff against the other players' original strategies can increase by at most her regret $r_h$.
Because the values are common, the other players' total loss equals this gain.
Moreover the loss to one player when several opponents raise their bids is at most the sum of the losses from their individual raises at the old profile.
On each battlefield an original loser has nothing to lose, and one opponent overtaking a winner already causes the full loss.
If $k$ newcomers only join a tie of size $t$, then $1/t-1/(t+k) \le k(1/t-1/(t+1))$.
This includes the all-zero tie.
Taking expectations, player $i$ loses at most $\sum_{h\ne i}r_h$ when her opponents spend their remaining troops. Spending her own remaining troops can only improve her payoff. The opponents' higher bids also mean that any given deviation earns at most what it earned before.
Thus her new regret is at most $\sum_h r_h$.

For two players with player-specific values, choose for each player a battlefield she values at least as much as her opponent. Such a battlefield exists because each player's values sum to one. Send her unspent troops to that battlefield.
The two winning shares on it add to one, so the other player's loss from this unilateral fill is at most the filler's gain.
The same sum-of-regrets bound follows.
We apply the filling rule separately to each allocation with its given probability.
\end{proof}
Applying \cref{lem:precision:fill} to the projected profile gives regret at most $\delta$ for each player, so we can apply the original decoder.
For every constant $\gamma>0$, both the integer values and the number of battlefields are bounded by a polynomial in the size of the source instance.
For membership we use the PPAD search problem for discrete Blotto with uniform ties, unary budgets, and player-specific rational values~\cite[Thm.~5.2]{bichler2026complexity}. For any positive rational tolerance given in binary, its output is an approximate Nash equilibrium represented by a rational profile of polynomial encoding length.
On an input with $m$ battlefields we request the rational tolerance $m^{-\lceil\gamma\rceil}$.
The returned marginal flow for each player can be decomposed into a rational support by \cref{sec:model}, with the same ordinary regrets.
The requested solution is also polynomially verifiable.
For $\gamma = a/b$ with positive integers $a,b$, a positive rational regret $r_i$ for player $i$ meets the advertised tolerance exactly when $m^a r_i^b \le 1$.
Equation~\eqref{eq:model:share} and a longest path compute $r_i$.
Together with the two reductions, this proves \cref{thm:hard}.

\begin{corollary}\label[corollary]{cor:unused-troops}
The classification in \cref{tab:classification} also holds when players may leave troops unspent.
The algorithms give the same equilibrium guarantees and running times, and the hardness results hold under the same restrictions on the instances.
\end{corollary}
\begin{proof}
Against any fixed opponents, a player can spend her remaining troops on any battlefield without lowering her payoff.
Her best-response payoff is therefore the same under either budget convention.
Any profile of full allocations has the same ordinary and supported regrets under both conventions, which gives the algorithmic guarantees and PPAD membership.

For the hardness results of \cref{thm:hard,cor:exact-count}, take any $(m')^{-\gamma}$-NE of the positive-integer instance with $m'$ battlefields, allowing unused troops.
The rounding bound at the start of this section applies to all allocations and deviations, so returning to the values before rounding gives regret at most $\delta/n_0$.
In that game the added battlefields all have value zero to every player.
Putting all unused troops on one of them preserves every player's payoff and every deviation payoff.
The resulting full allocations thus meet the bound needed for projection and decoding, with $n_0 = p$ in \cref{cor:exact-count}.

In the player-specific constructions of \cref{cor:private-count,thm:constant-hard}, each player has a reserve battlefield valued only by her.
For \cref{thm:constant-hard} the reserves have this property before the final perturbation in \cref{app:constant-hard}.
For every allocation profile, the perturbation changes each player's normalized payoff by at most $\eps_0/2$.
Thus any $\eps_0$-NE of the positive game has regret at most $2\eps_0$ for the unperturbed values, the tolerance used by its decoder.
Now put each player's unused troops on her own reserve.
Her payoff can only increase, and the other players add troops only on battlefields worth zero to her, so her payoff from every deviation is preserved.
Her regret therefore cannot increase, even when the number of players grows.
Both completions operate on each allocation in the given support, after decomposing any input flows, so the full-budget decoders apply in polynomial time.
\end{proof}

For the last row of \cref{tab:classification}, the earlier hardness result is stated at error $\kappa/n$, where $n$ is the number of players and $\kappa>0$ is a constant. Every player has three troops and a battlefield that only she values~\cite[Thm.~4.1 and Cor.~4.2]{bichler2026complexity}.
Add battlefields worth zero to everyone until the total number $m$ satisfies $m^{-\gamma}\le\kappa/n$. For constant $\gamma>0$ this requires only polynomially many battlefields.
Given an $m^{-\gamma}$-Nash equilibrium of the enlarged game, move each player's troops from the added battlefields, along with any unspent troops, to the battlefield that only she values.
Her payoff can only increase. Every deviation in the original game was also available in the enlarged game, and the opponents have moved troops only on battlefields worth zero to her. Thus every such deviation earns the same payoff as before, and the resulting profile is a $\kappa/n$-Nash equilibrium of the original game.
All inverse-polynomial hardness results in \cref{tab:classification} also hold at error $2^{-q(L)}$, since $m\le L$ and $2^{-q(L)}\le m^{-\gamma}$ for all sufficiently large $L$.

\Needspace{9\baselineskip}
\section*{Acknowledgements}
This project has received funding from the European Research Council (ERC) under the European Union’s Horizon Europe research and innovation programme (grant agreement No.\ 101198689).

We used ChatGPT and Codex in developing the hardness reductions and approximation algorithms, and Claude in an early investigation of the two-player game.
We also used Codex to look for gaps in the proofs, write programs that checked finite examples using exact arithmetic, and draft and revise the manuscript.

\bibliography{ref}
\appendix

\section{Many players with different battlefield values}\label[appendix]{sec:envelope}
For common values, the proof of \cref{lem:ptas:parking} uses two facts. The players' payoffs sum to one. By copying a parked player's proposed deviation on all battlefields other than the parking battlefield $f$, an active player can earn at least the deviator's payoff on those battlefields. We first bound the sum of payoffs when players value battlefields differently.
Let $w_j = \max_i v_{ij}$ be the largest normalized value any player assigns to battlefield $j$, and let $A = \sum_j w_j$.
With common values, $A=1$ whenever some battlefield has positive value.
At any outcome the shares of battlefield $j$ sum to one, so the sum of the payoffs is at most $A$.
A player with a larger budget can still copy a deviation, but she might assign little value to the battlefields on which the deviator gains. We therefore select groups of players. We compare the deviator's value on each battlefield with the sum of the values assigned to it by a group.

\begin{theorem}\label{thm:envelope}
On any class of games where $A$ is bounded by a constant, there is a deterministic PTAS for well-supported equilibrium, allowing both the player count and the number of distinct value rows to grow.
For every instance with $A \ge 1$, the running time is $(N+A/\eps+2)^{O(A^4\eps^{-4}\log(2A))}$ times a polynomial in the encoding length of $\eps$.
\end{theorem}
If all rows are zero, any allocation profile works.
Otherwise $A \ge 1$.
Fix $\beta = \eps/4$ and $t = \lceil4A/\eps\rceil$, with $0 < \eps < 1$.
Start with $t$ empty groups and consider players who value at least one battlefield positively, in order of decreasing budget. Break ties arbitrarily.
Choose one battlefield $f$ for all parked players.
For a group, let $C_j$ be the sum of its members' values for battlefield $j$. Add player $i$ to the group if $\sum_j(v_{ij}-C_j)_+ > \beta$, where $(z)_+=\max\{z,0\}$.
If several groups qualify, use any one.
If none qualifies, park the player on $f$.
Players whose values all vanish also spend their budgets there.
In a group each insertion increases $\sum_j\min(C_j,w_j)$ by more than $\beta$, because on a coordinate with $C_j < v_{ij}$ both the new increment and the room below $w_j$ are at least $v_{ij}-C_j$.
Hence there are at most $k \le t A/\beta$ active players.

A player whose values vanish has zero regret.
Consider a parked player $i$ with a nonzero row and the earlier active players $H$.
Fix a deviation for $i$. On each battlefield $j\ne f$, let $s_j$ be her expected share under this deviation, and set $s_f=0$.
Each $h\in H$ was considered before player $i$ and so has a budget at least as large as hers. By copying her bids away from $f$, player $h$ can attain shares at least $s_j$ there, as in the proof of \cref{lem:ptas:parking}.
At the time $i$ was considered, each group's values covered her row except for at most $\beta$ in total.
Averaging these $t$ inequalities gives
\[
 \mathrm{gain}_i\le v_i\cdot s
 \le\beta+\frac1t\sum_{h\in H}v_h\cdot s
 \le\beta+\frac1t\sum_{h\in H}\BR_h .
\]
At a $\delta$-WSNE of the active game the last sum is at most $A+k\delta$.
Taking $\delta = \eps^2/(16A)$ bounds every parked player's gain by $\eps$, since $k/t \le A/\beta$ and $\beta+A/t+(k/t)\delta \le \eps$.
Both $k$ and $1/\delta$ are bounded in terms of $A$ and $\eps$ alone, so \cref{lem:ptas:sampling,lem:ptas:certificate} give a PTAS when $A$ is bounded by a constant.

\paragraph{Obtaining the time bound.}
To obtain the stated running time, we use one upper bound on the gains of several parked players. In the budget ordering of players with positive total value, consider each maximal consecutive group of parked players. We call such a group a run. At most $k$ runs can occur, since the first player in the ordering becomes active and a new run can begin only after an active player.
For a run with earlier active set $H$ and largest budget $b$, define
\[
 d_f=0,\qquad d_j=\min\{w_j,t^{-1}\textstyle\sum_{h\in H}v_{hj}\}\quad(j\ne f).
\]
Use the opponents of the first parked player in the run to evaluate deviations of budget $b$ with value row $d$.
This uses the correct number of bidders in an all-zero tie.
All players in the run face the same distribution of opposing bids away from $f$ and have budget at most $b$. For each such player $i$, the sum of the positive differences $\sum_{j\ne f}(v_{ij}-d_j)_+$ is at most $\beta$.
Indeed, writing $C_{gj}$ for the sum of the values that the earlier active players in group $g$ assign to battlefield $j$, we have $(v_{ij}-d_j)_+ \le t^{-1}\sum_g(v_{ij}-C_{gj})_+$ off $f$, since $v_{ij} \le w_j$.
Each group's shortfalls sum to at most $\beta$. A player in the run can copy her deviation's bids away from $f$ into a test allocation of budget $b$ by spending any surplus at $f$, where $d_f=0$. Her gain is thus at most $\beta$ plus the best payoff in this test.
Each player in $H$ can imitate a test deviation off $f$. The best payoff with budget $b$ and values $d$ is therefore at most $t^{-1}\sum_{h\in H}\BR_h$, which is at most $A/t$ at an exact active equilibrium.
It therefore suffices to find strategies under which every active player's supported regret is small and the best payoff in each test exceeds $A/t$ by at most the allowed approximation error.

Normalize the test rows to $d/A$.
For an active player use her own values, and for a test use $d/A$ and the opponents of the first parked player in its run. In either case write $z$ for the value vector. Its entries sum to at most one and $z_j\le w_j$.
Let $D_j$ be the sum of the supremum errors of the three empirical distribution functions from the proof of \cref{lem:ptas:common-sampling}. Each error $Z$ satisfies $\E\exp(KZ^2)\le3$ by the estimate in the proof of \cref{lem:ptas:sampling}.
Write $\bar D_j = \E[D_j\mid\mathcal M]$ for its conditional mean given the multisets.
Jensen's inequality applied to the average of those errors and to conditioning gives $\E\exp(K \bar D_j^2/9) \le 3$.
For any deviation by this player or test, switching its opponents from their original strategies to their sampled strategies changes its payoff by at most $\sum_j z_j\bar D_j$. Let $\Delta$ be the largest absolute change over all these deviations, for all active players and tests.
Apply convexity to each sum, giving zero the remaining coefficient $1-\sum_j z_j$. Since $z_j\le w_j$ for every player and test, we obtain
\[
 \exp\big(K\Delta^2/9\big)
 \le1+\sum_j w_j\big(\exp(K\bar D_j^2/9)-1\big).
\]
The expectation is at most $1+2A$.
Take $J = \lceil12A/\eps\rceil$, $\theta = 1/J$, and $K = 9J^2\lceil\log_2(3A)\rceil$.
Some choice of sampled multisets therefore changes every payoff by at most $\theta$, gives each active player supported regret at most $2\theta$, and gives each normalized test a best payoff of at most $1/t+\theta$.

In the dynamic program add the heavy-battlefield table and light-price counters of \cref{sec:ptas:search} for each test, with budget $b$ and row $d/A$.
The search only bounds the best payoff for a test and needs no candidate allocations for it.
For each attainable band $u$, require $u\theta+\lambda(b-c_u)+\widehat I \le 1/t+3\theta$.
For the sampled multisets, the rounded optimal price satisfies the constraint since the light relaxation and price rounding together lose at most $2\theta$.
Conversely, restoring the heavy-battlefield allowance and the error from rounding the light terms bounds every test deviation at an accepted state by $1/t+6\theta$.
A parked player's gain is at most $\beta+A(1/t+6\theta) \le \eps$, and the active supported regret is at most $8\theta$.
At most $k$ tables were added.
The exponent is $O(k(J^2+K))$, giving \cref{thm:envelope}.

\paragraph{Which valuations does the theorem cover?}
If the normalized player-by-battlefield value matrix $V$ has rank $r$, then $A \le r$.
Assign each battlefield to a player attaining its maximum.
Let $P_{ih}$ be the sum of player $i$'s values on the battlefields assigned to $h$.
The matrix $P$ is substochastic, has rank at most $r$ by its factorization through $V$, and has trace $A$.
Its eigenvalues have absolute value at most one, with at most $r$ nonzero eigenvalues counted with multiplicity, proving the bound.
A bounded $A$ can also occur when the rank grows. Take $2^d$ battlefields indexed by binary strings of length $d$.
Player $i \in [d]$ values the strings with bit $i$ set at $2/2^d$ each and the others at zero.
Then $A = 2(1-2^{-d})$, the valuation matrix has rank $d$ by the columns indexed by strings with a single one, and every pair of rows has total variation distance $1/2$.

For rank at most a constant $r$, the selection rule gives an exponent of $O(\eps^{-3}\log(2/\eps))$, where the hidden constant may depend on $r$.
Discard zero columns and set $x_{ij} = v_{ij}/\sqrt{w_j}$, so $\|x_i\|^2 \le 1$.
Consider one group just before player $i$ is considered, and write $x=x_i$. On the span of all the vectors $x_i$, let $G=\alpha I+\sum_h x_hx_h^\top$, where the sum ranges over the current group members and $\alpha=\beta^2/A$.
If $x^\top G^{-1}x \le 1$ then $x = \sum_h c_hx_h+e$ for $c_h = x_h^\top G^{-1}x$, $e = \alpha G^{-1}x$.
We have $\sum_h c_h^2+\|e\|^2/\alpha \le 1$.
By nonnegativity and $c_h \le 1$, the original uncovered mass is at most $\sum_j\sqrt{w_j}|e_j| \le \sqrt A\|e\| \le \beta$.
Every insertion must therefore more than double $\det G$ by the determinant lemma.
After $q$ insertions, the trace and the arithmetic-geometric mean inequality give $2^q \le (1+q/(r\alpha))^r$.
Writing $y = q/r$ and using $y \le 2^{y/2}$ for $y \ge 4$ gives $q = O(r\log(2+1/\alpha))$.
If $v_{ij} \le \Gamma v_{hj}$ on every battlefield $j$ for every pair of nonzero rows $i,h$, then any $\lceil\Gamma\rceil$ nonzero rows cover the next one and $A \le \Gamma$.
For constant $\Gamma$ the exponent is then $O(\eps^{-3})$, where the hidden constant may depend on $\Gamma$.

We can also allow each player's values to exceed a common bound on some battlefields, provided her total excess is small. Choose upper bounds $c_j\ge0$ to minimize $\sum_j c_j$ subject to $\sum_j(v_{ij}-c_j)_+\le\eps/2$ for every nonzero row. This is a rational LP using one slack variable per entry.
Replace each nonzero row by $\min(v_{ij},c_j)$ on each battlefield. Its entries now sum to $s_i=\sum_j\min(v_{ij},c_j)\ge1-\eps/2$. Divide by $s_i$ to normalize the row.
On each battlefield $j$, the largest resulting value is at most $c_j/(1-\eps/2)$. Summing over $j$ bounds $A$ for the new game by the LP optimum divided by $1-\eps/2$.
The original row equals $s_i$ times the normalized clipped row plus a nonnegative vector whose entries sum to $1-s_i$.
Solving the clipped game to $\eps/2$ therefore bounds supported regret in the original game by $s_i\eps/2+(1-s_i) \le \eps$.
Thus we also obtain a PTAS on any class of games for which the LP optimum is bounded by a function of $\eps$ alone.

\section{Proof of Lemma~\ref{lem:private:spending}}\label[appendix]{app:lem:private:spending:proof}
The geometric bid tails specify the two troops between which a player should be able to choose. We use them to construct a finite reference distribution $\pi$ for her total spending outside the common battlefield. We then compare the distribution of spending in an arbitrary approximate equilibrium with $\pi$. The circuit records its variables through changes of order $1/W'$ in the probabilities of buying the designated troops, so we need bounds on individual probabilities at this scale.

\subsection{A reference contest at each battlefield}
Sum the unperturbed values that the two players assign to the contested battlefields. Choose $A\ge 2$ larger than this sum plus two and larger than the reciprocal of the smallest of these values.
Let $z$ range over the distinct marked values.
By the separation hypothesis, choose inverse-polynomial $\Delta > 0$ so that the intervals $[z-4\Delta,z+4\Delta]$ are disjoint, lie in $(0,1)$, and contain no unequal geometric tail of either player.
Only a constant number of levels per battlefield can lie above half the smallest marked value, so the necessary comparisons are finite.
Take $10\Delta < \omega/10$.
We want a troop with marginal reward near $z$ to be purchased with frequency exactly $z$.
Construct an increasing marginal price as a function of the purchase frequency $q$.
Start with $\lambda(q) = q$.
On $[z-4\Delta,z)$ use slope $1/2$ ending at $z-2\Delta$, and on $(z,z+4\Delta]$ use slope $1/2$ starting at $z+2\Delta$.
At purchase frequency $z$ the left and right limiting prices are therefore $z-2\Delta$ and $z+2\Delta$.
Finally choose $\eta>0$ so that $[0,2\eta]$ lies below every marked interval, and set $\lambda(q)=\eta+q/2$ on $[0,2\eta]$.
Let $C(t) = \int_0^t\lambda(q)\,dq$.
It has strong convexity modulus $1/2$.

Let $L = \lceil8A/\eta\rceil+4$.
Fix a contested battlefield and restrict bids in its auxiliary contest to $0,\ldots,L$. Let $a,b$ be row's and column's raw values, respectively. Write $x_r,y_r$ for their probabilities of bidding at least $r$, for $1\le r\le L$, and $H(x,y)$ for row's expected winning share.
Charge each player $C(t)$ for each tail coordinate of size $t$. Row maximizes $aH(x,y)-\sum_r C(x_r)$, and column maximizes $b(1-H(x,y))-\sum_r C(y_r)$. Their best responses are those of the saddle-point problem in which row maximizes and column minimizes
\[
 \Phi(x,y)=H(x,y)-a^{-1}\sum_r C(x_r)+b^{-1}\sum_r C(y_r)
\]
on the two polytopes of decreasing tails in $[0,1]$.
The function is strongly concave in $x$ and strongly convex in $y$. Denote its saddle point by $(x^*,y^*)$.
The unique saddle is rational and computable in polynomial time.
Indeed, split each tail into variables capped at the successive segment lengths of $\lambda$.
On a segment with initial price $v$ and slope $d$ the charge is $vu+du^2/2$ for length $u$.
The optimizer fills the cheaper, earlier segments first.
Writing the joint feasible polytope as $Mz \le f$, its first-order operator is $Qz+c$ with positive semidefinite symmetric part, since the two cross blocks cancel.
Minimize $z^\top Qz+c^\top z+f^\top\mu$ subject to $Mz \le f$, $\mu \ge 0$, and $Qz+c+M^\top\mu = 0$.
The objective equals $\mu^\top(f-Mz)$ on this set, and zero is attained by the saddle optimality conditions.
Rational convex quadratic programming solves this problem in polynomial time~\cite{kozlov1980polynomial}.
Fixing the active constraints in its complementary system gives a polynomial-bit rational optimal solution.

To see that the marked tails are exact, first omit the change on $[0,2\eta]$ and cap the geometric distributions at $L$.
By equation~\eqref{eq:private:geometric}, each troop's incremental reward belongs to the subdifferential of the unmodified cost at its purchase frequency, apart from the effect of omitting the opposing tail at $L+1$.
That tail is $O(\sigma^{L/2})$ for a constant $0 < \sigma < 1$ depending only on the parameter boxes.
Restoring the change at the origin alters each one-tail cost by at most $2\eta^2$.
Since $1/a,1/b \le A$, the saddle gap at the truncated geometric profile, the sum of the two best unilateral improvements, is $O(AL\eta^2+\sigma^{L/2})$.
Strong concavity and convexity bound the squared distance to $(x^*,y^*)$ by $O(A)$ times that sum.
For example, choose $\eta = (\Delta/(cA))^8$ for a sufficiently large integer $c$ depending only on the parameter boxes and the lower bound on adjacent marked gaps.
With $L = \Theta(A/\eta)$ this makes the distance less than $\Delta/(10A)$ and less than one tenth of each neighboring gap at a marked level.
The parameter boxes also bound every geometric first tail away from one, so we may take the distance smaller than this gap as well.
Both $1/\eta$ and $L$ are polynomial.
The adjacent monotonicity constraints at any marked tail are now slack, and the raw incremental gain differs from its geometric value $z$ by less than $\Delta$.
Only at $z$ does the subdifferential of $C$ contain a reward in that range.
Thus the tail at this level in the reference contest's saddle strategy equals $z$.
For a paired troop both opposing adjacent tails are pinned, so its increment equals $z$ exactly.
For a singleton it lies within $\Delta$ of $z$.
All first tails are strictly below one.

\paragraph{Making all spending totals attainable.}
Let $V(r)$ be the gross payoff from bidding $r$ against the opponent's strategy at the saddle point.
Take the least concave majorant of $V(0),\ldots,V(L)$, and let $u_r$ be its increase from $r-1$ to $r$. These slopes are nonincreasing.
Expected gross payoff for tail vector $x$ is at most $V(0)+\sum_r u_r x_r$ by summation by parts.
Maximizing this upper bound after the costs chooses each tail to maximize $u_rt-C(t)$.
These maximizers decrease in $r$ and are equal across the interior of a straight hull segment.
Their bid distribution therefore uses only contact points and attains the bound.
Uniqueness identifies them with the saddle tails.
If the tail at level $r$ has positive value $t$, the corresponding slope $u_r$ lies in $[\lambda^-(t),\lambda^+(t)]$. If the tail is zero, $u_r$ is at most $\eta$.
Here the superscripts denote the one-sided prices.
At a marked level $r$ both adjacent tail inequalities are strict.
Thus the saddle bid has positive mass at $r-1$ and at $r$, both are contact points of the majorant, and the intervening unit slope is the actual incremental reward $u$ with $|u-z| < \Delta$.
Every other positive saddle tail on that player's side outside the designated group lies strictly below or above $z$, by the separation and distance estimates.
Its slope is at most $\lambda^-(z) = z-2\Delta$ or at least $\lambda^+(z) = z+2\Delta$.
Consequently the marked slope is separated by at least $\Delta$ from every other group on its side.
At a pair both unit slopes equal $z$.

Fix one player and one price attained by a slope with positive saddle tail. On each battlefield, group consecutive bid increments with that slope into a block. Let $d$ be the largest size of any such block across her battlefields.
Set aside $d-1$ private battlefields on which the first troop will earn this same price.
Order the blocks arbitrarily, respecting their precedence on each battlefield.
The prefix lengths have gaps of size at most $d$.
Including any number of the $d-1$ private troops makes every intermediate spend attainable at the hull value, even when buying part of a block directly would earn less.
At a marked price each block consists of one troop.

\subsection{A finite spending distribution and the private values}
Choose a large integer $W$ as specified below.
Start with $q=1$. At each step add $\lambda^-(q)/W$ to the list of masses and subtract it from $q$. Stop once $q\le0$, keeping the last mass in full.
There are at most $W/\eta+1$ atoms, with decreasing heights (mass multiplied by $W$).
At each positive-tail price $u$ on either player's side, with $c_u$ contested troops and largest block $d_u$, insert $2(c_u+d_u-1)$ atoms of height $u$ into the common list.
Sort by decreasing height and repeat the smallest if necessary to get $B+1$ atoms with $B$ even.
For $m_{\rm c}$ contested battlefields, the number of inserted atoms, including this repetition, is at most $J = 16(m_{\rm c}+1)(L+1)$.
Let $Z$ be the total mass of all $B+1$ atoms, set $W' = WZ$, and write $\pi_0,\ldots,\pi_B$ for the normalized masses in this order.
Then $1 \le Z \le 1+(J+1)/W$ and $\eta/W' \le \pi_s \le 1/W'$.
Against this distribution, increasing outside spending from $s-1$ to $s$ reduces the payoff on the common battlefield by
\[
                   g_s=W'(\pi_{s-1}+\pi_s)/2 .
\]
These prices decrease in $s$.

Assign each positive-tail contested troop and the private troops reserved above a position of its price $u$ in the list of $g_s$.
The inserted equal heights ensure enough such positions independently on both sides.
Supply each remaining position by a private battlefield worth $2g_s$ to its owner and zero to the opponent.
The reserved private troops are implemented in the same way.
If the opponent stays away, the first troop there earns $g_s$ more than a zero bid.
Also supply $4B+4$ extra private battlefields worth $2\eta$ to each owner.
Let $\zeta = \min(\eta,\Delta,\omega)/(10^6(J+1))$.
To keep a private troop from tying a marked troop, for each marked group of price $u$ we raise every private unit reward within $2\zeta$ of $u$ to $u+3\zeta$.
These neighborhoods are disjoint on each side and contain no private troops needed to fill a nontrivial hull block.
In the original descending construction at most one adjacent average crosses a given price jump, and all other adjacent averages near $u$ involve inserted atoms.
At most $3J$ private rewards change, each by at most $5\zeta$.

Write $F^*(s)$ for the largest payoff from spending $s$ troops outside the common battlefield against the reference saddle bids. Subtract the payoff from bidding zero on all private battlefields, which is independent of $s$.
Its increments are the sorted hull and private rewards through rank $B$, since the block construction attains every partial total.
Zero-tail slopes at most $\eta$ can be replaced by the extra private rewards.
The terminal saddle tail vanishes, since otherwise all $L$ slopes are at least $\eta$ and their sum would exceed the value.
Thus, against the opponent's saddle strategy, bidding more than $L$ earns the same payoff as bidding $L$.
Before raising the private rewards the optimal increments were exactly $g_s$.
Sorting cannot increase the sum of absolute changes, so
\begin{equation}\label{eq:private:reference}
 \sum_{s=1}^B|F^*(s)-F^*(s-1)-g_s|\le15J\zeta.
\end{equation}
A singleton at rank $l$ is bought for $s \ge l$.
At $s=l$ the player buys exactly one of the two troops in a marked pair at ranks $l,l+1$.
For purposes of computing a reference tail only, give each choice probability $1/2$ there under $\pi$.

Two discretization estimates are needed.
For a price $v$ let $T(v)$ be the length of $\{q:\lambda(q) < v\}$.
The distribution assigning mass $\pi_s$ to height $W'\pi_s$ has distribution function within $O((J+1)/W)$ of $T$, for either choice of strict or weak inequality at $v \in [\eta,1]$.
Indeed the original cells below that height form an end interval, with one possible straddling cell and one overshoot, each of width at most $1/W$.
Insertions and normalization cost $O((J+1)/W)$.
Write $q_s = \sum_{t > s}\pi_t$ for the probability that outside spending exceeds $s$.
Since $g_s$ lies between adjacent heights, $q_s = T(g_s)+O((J+1)/W)$.
Moving the index by $O(J)$ changes $q_s$ by only $O(J/W)$.
At a marked jump $T(u) = z$, giving this error bound for every centered tail.
In particular the partial rank $l$ of a pair is within $O(J)$ positions of an index with $g_s = u$ in the augmented list before the private rewards are raised.
Thus $\sum_{t > l}\pi_t = z+O(J/W)$.
The strict and weak distribution estimates at the height $W'\pi_l$ give $T(W'\pi_l) = z+O(J/W)$ as well.
The choice of $W$ below makes $J/W$ smaller than the distance to the ends of this marked neighborhood.
On either side of the jump the price has slope at most one.
Inverting the last estimate therefore puts the height between $z-2\Delta-O(J/W)$ and $z+2\Delta+O(J/W)$.
Thus $W'\pi_l = z\pm(2\Delta+O(J/W))$.

The centered tails are computed exactly from $\pi$.
If the defining and alternative increments evaluated there are $D_1,D_2$, we multiply the owner's defining value by $(D_2+\beta z/W')/D_1$ to obtain the prescribed bias $\beta z/W'$.
Both increments equal $z+O(AJ/W)$, and the smallest marked value $z_{\min}$ is bounded below by a positive constant independent of the circuit.
The multiplier is positive for large $W$.
Each player uses only one defining pair on her side of a defining battlefield.
Consequently these calibrations can be made independently, and the sum $E_{\rm cal}$ of the absolute changes in the calibrated values is bounded by $\poly(A,J,1/z_{\min},\max|\beta|)/W$.

\subsection{From approximate equilibrium to accurate tails}
Fix a raw $\xi$-WSNE.
No supported allocation sends troops to a battlefield valued only by the opponent.
Among the player's own extra private battlefields, her allocation uses at most $B$, and there are at most $2B$ on which the opponent bids a positive amount with probability at least $1/2$.
Moving a wasted troop to an unused extra battlefield outside that union gains at least $\eta/2$ without changing spending on the common battlefield.
Consequently, the opponent bids zero on each of the player's private battlefields. The first troop on each such battlefield gains half its value over the zero-bid tie, and later troops there gain nothing. A second troop on the same private battlefield can likewise be moved to an unused one.
The total number of contested troops in a supported allocation or a best response at a given outside spending total is below $L/2$, because moving them all to unused private battlefields gains $\eta$ per troop and loses contested gross at most $2A$.

For one player, let $P(t)$ be the sum of her $t$ largest private first-troop rewards. Let $V_l$ be the largest payoff she can earn on the contested battlefields with $l$ troops against the opponent's actual strategy.
As in $F^*$, subtract the constant payoff from bidding zero on all private battlefields. The largest outside payoff at total spend $s$ is then
\begin{equation}\label{eq:private:outside}
 F(s)=\max_{0\le l\le\min(L,s)}\{V_l+P(s-l)\}.
\end{equation}
Up to an additive term independent of the spending total $s$, $F(s)$ differs from $P_0(s) = \sum_{j \le s}g_j$ by $O(A+J+L)$.
Indeed the contested payoff is bounded by $2A$, and the private list deletes or changes $O(J)$ entries of the reference list, each of bounded reward.
Fix the opponents' equilibrium bid marginals on the contested battlefields, and let $F_A,F_B$ be the resulting functions $F$ for row and column. Consider the game in which each player chooses only her total outside spending. If row and column choose $s$ and $t$, they receive $F_A(s)$ and $F_B(t)$, respectively, in addition to their payoffs on the common battlefield.
This game is strategically equivalent to the zero-sum matrix with row payoff $W'H_G(s,t)+F_A(s)-F_B(t)$. Row's share $H_G(s,t)$ of the common battlefield is one if her outside spending $s$ is below column's $t$, one half if $s=t$, and zero otherwise.
Against the opponent's observed strategy, all allocations with outside spend $s$ earn the same expected payoff on the common battlefield.
Replacing their outside payoff by $F(s)$ can only raise the observed payoff.
Since $F(s)$ is attainable at each $s$, the best-response payoff is unchanged.
The observed spending distribution therefore has scalar regret at most $\xi$.
Replacing both outside functions by $P_0$ gives the baseline game in which $\pi$ equalizes every spend on either side.
At the two observed spending distributions, the duality gap in this baseline game is therefore $O(A+J+L+\xi)$. Against either observed strategy the opponent can earn at most this much above the game value.

Write $\widehat\pi$ for the observed spending distribution.
We bound the largest difference between the two cumulative spending probabilities, over all spending totals.
Divide $[0,1]$ into successive intervals of lengths $\pi_s$.
Define $E(0)=0$ and $E(\sum_{t\le s}\pi_t)=\sum_{t\le s}(\widehat\pi_t-\pi_t)$ for each spending total $s$. Interpolate linearly between these endpoints, so $E(1)=0$.
Its slope is at least $-1$.
Against $\widehat\pi$ the baseline score of an action $s$ changes from its equalized score by $-W'm_s$ plus a common constant, where $m_s$ is the midpoint value of $E$ on the interval for $s$.
Playing $\pi$ still earns the value, so the duality-gap bound gives
$\sum_s\pi_s m_s-\min_s m_s \le e_g = O((A+J+L+\xi)/W')$.
Each interval has length at most $1/W'$ and $E$ falls with slope at least $-1$.
At the midpoint preceding a minimum, $E$ is therefore within $1/(2W')$ of that minimum (use the final endpoint if the minimum is at zero).
The midpoint rule integrates $E$ exactly.
Hence $\int(E-\min E) \le e_g+1/(2W')$.
If $-\min E = t$, the initial interval of length $t$ contributes at least $t^2/2$.
If $\max E = t$, the interval after the maximum contributes at least that much, since $E$ returns to zero.
Thus the observed spending CDF differs from that of $\pi$ by at most $d = \sqrt{2e_g+1/W'}$.

\paragraph{Contested bids are close to the reference saddle.}
Draw an allocation from the player's actual strategy. Given its outside spend $S=s$, draw $q$ uniformly on $[\Pr(S' > s),\Pr(S' \ge s)]$, where $S'$ is an independent draw from the same spending distribution.
Then $q$ is uniform on $[0,1]$.
For $S \ge 2L$ replace one contested bid by $r^* = \#\{u:q \le \tau^*_u\}$ for its saddle tails, retaining all other contested bids and reoptimizing private spending.
It is feasible because the old contested total and the new bid each cost at most $L$.
Skip this deviation on the event $S < 2L$, which has probability at most $d+2L/W'$.

When the contested spend changes from $l$ to $l'$, the private payoff forgone is at most $P(S-l)-P(S-l')$. Equality holds if the old private bids were optimal at spend $S-l$. Otherwise reoptimizing the private bids only increases the gain from the deviation.
The marginal prices involved have ranks between $S-2L+1$ and $S$, with $O(J)$ more places of uncertainty from changed, inserted or deleted positions.
To see what this implies at a price jump, recall that $q_s$ is the reference probability of spending more than $s$.
The estimate for $T(g_s)$ implies $\lambda^-(q_s-cJ/W) \le g_s \le \lambda^+(q_s+cJ/W)$ for an absolute constant $c$, with prices extended by their endpoint values.
Deleting or changing $J_0 = O(J)$ entries changes the number above any threshold by at most $J_0$.
Thus the $k$th largest private reward lies between $g_{k+J_0}$ and $g_{k-J_0}$ for $1 \le k \le B$.
Here we extend $g$ by $1$ before the first rank and by $\eta$ after the last, where the extra private rewards all have price $\eta$.
Since $\max_s\pi_s \le 1/W'$ and the randomized rank $q$ differs from $q_S$ by at most $d+1/W'$, each price used in the deviation lies between $\lambda^-(q-e)$ and $\lambda^+(q+e)$ for $e = d+O((J+L+1)/W)$.
Thus the difference from $(l'-l)\lambda(q)$ costs at most $2L$ times the price oscillation across that interval.
The integral of this price oscillation over $q$ is at most $2e$ times the total variation of $\lambda$, which is at most one.
The skipped draws cost at most $2A+2L$ each in the comparison.
For any coupling of $q$ with an actual bid $r$, the event $r\ge u$ has probability $\tau_u$. Since $\lambda$ is increasing and $q$ is uniform, the smallest possible value of $\E[\lambda(q)\ind\{r\ge u\}]$ is $\int_0^{\tau_u}\lambda(q)\,dq=C(\tau_u)$.
It follows that $\E[\lambda(q)r] \ge \sum_u C(\tau_u)$, with equality for $r^*$ and its own saddle tails.

Apply this deviation for each player separately at the same battlefield.
On this battlefield, subtract the reference penalty $\sum_u C(\tau_u)$ from the player's raw winnings for a bid distribution with tails $\tau$. The preceding deviation bounds the gain in this quantity from switching to the saddle strategy against the actual opponent by
\[
 E_0=O\big(\xi+(A+L)(d+(J+L+1)/W)+E_{\rm cal}\big).
\]
Divide the two comparisons by the corresponding raw values and add.
The common contest terms against the actual joint distribution cancel, giving $\Phi(x^*,y)-\Phi(x,y^*) \le O(A)E_0$.
Strong saddle growth now bounds every actual tail error by $e_\tau = O(A\sqrt{E_0})$.
The comparison with the saddle point in the reference contest applies even if the actual increments fail to be concave.

\paragraph{Resolving individual spending totals.}
Against the opponent's bid tails $\tau$, a bid $r$ earns the battlefield value times $1-(\tau_r+\tau_{r+1})/2$. This includes a zero bid, where $\tau_0=1$.
Therefore $|F(s)-F^*(s)| \le b_0 = Ae_\tau+E_{\rm cal}$ for every $s$.
Summing this error over $B$ would be too costly.
In equation~\eqref{eq:private:outside} take the largest maximizing $l$ for each $s$.
It is nondecreasing, since for $l' > l$ the difference $P(s-l')-P(s-l)$ is nondecreasing by concavity, and new feasible choices have larger $l$.
There are at most $L$ changes in the maximizing $l$ for each of $F,F^*$.
Between changes their difference is a constant plus a difference of shifts of the same concave $P$ and is monotone.
Each such interval and each boundary jump contributes at most $2b_0$ to its variation.
Together with equation~\eqref{eq:private:reference}, this gives
\[
 \theta_0:=\sum_s|F(s)-F(s-1)-g_s|\le15J\zeta+(8L+2)b_0 .
\]

For a player whose outside payoff is $F$, an opponent's spending distribution $p$ makes her indifferent among all spending totals if and only if it satisfies $p_{s-1}+p_s = 2(F(s)-F(s-1))/W'$.
By \cref{lem:model:adjacent}, the unique solution whose entries sum to one lies within $2\theta_0/W'$ of $\pi$ at every atom and prefix.
For $\theta_0 < \eta/100$ it is positive, with minimum mass at least $\eta/(2W')$.
One such distribution for each side gives a fully mixed equilibrium of the frozen scalar game.
The observed duality gap there is at most $2\xi$.
\Cref{lem:model:deficits} gives $\sum_s d_s \le 4W'\xi/\eta$ for the pure deficits on either side.
The adjacent-payoff equation at $s$ changes by the difference of the two deficits $d_s-d_{s-1}$, up to sign. By the variation bound in \cref{lem:model:deficits}, the sum of the absolute changes after division by $W'/2$ is at most $16\xi/\eta$.
Every observed spending prefix and atom thus differs from $\pi$ by at most $2\theta_0/W'+16\xi/\eta$.

\paragraph{Sizes and decoding.}
Let $Q_W$ be a sufficiently large constant times the ceiling of
$1+A+J+L+\eta^{-1}+\Delta^{-1}+\zeta^{-1}+\omega^{-1}+z_{\min}^{-1}+\max|\beta|$,
and set $W = Q_W^{20}$.
For clarity, the calibration of each value uses $D_1,D_2 = z+O(AJ/W)$, divides by a quantity at least $z_{\min}/2$ and sums over at most $J$ values of size at most $A$.
Hence $E_{\rm cal} \le Q_W^6/W$.
For $\xi \le 1/W$ the preceding bounds give
\[
 d=O(\sqrt{Q_W/W}),\quad E_0=O(Q_W^{3/2}/\sqrt W),\quad
 e_\tau=O(Q_W^{7/4}/W^{1/4}),\quad b_0=O(Q_W^{-9/4}).
\]
Choosing the constant factor in $Q_W$ large enough gives $2b_0 < \zeta/2$ and $(8L+2)b_0 < \min(\eta,\omega)/1000$.
With $v = \min(\eta,\omega,\zeta,z_{\min},1)$ take $\xi = v^2/(10^6W')$.
Both the scaled prefix error and the local comparison error $\xi W'/z_{\min}$ meet the required tolerances.
Constructing the list of masses for $\pi$ takes $O(W/\eta+J)$ rational affine steps, each increasing the bit length by a polynomial amount.
All budgets, numbers of private battlefields and reciprocal raw tolerances are polynomial in the source size.

A supported allocation buying a wrong number of troops of a marked group loses at least $\zeta$ in the sorted hull relaxation against the reference distribution.
The optimum of that relaxation was attained at every total.
At the partial total it must buy all strictly higher rewards, exactly one member of the pair and no strictly lower rewards, by the same gap.
Each allocation's outside payoff differs from its reference payoff by at most $b_0$, and $2b_0+\xi < \zeta$.
These counts therefore hold on all actual supported allocations.
At the spending total $l$, all lower bid increments on the two marked battlefields have been bought, and no higher increment on either has been bought. The player can therefore move the last troop between the two battlefields to exchange the two choices.
Finally, the defining tail is $\Pr(S > l)+x\Pr(S = l)$ and its centered tail is $\sum_{s > l}\pi_s+\pi_l/2$.
The atom and prefix estimates and $W'\pi_l = z\pm(2\Delta+O(J/W))$ give \cref{lem:private:spending} for both members and for singletons.
Each circuit comparison uses at most four adjacent opposing tails and values of bounded individual size.
We can therefore choose $\omega$ independently of the number of gates.

\section{Implementing the list and the guards' troop costs}\label[appendix]{app:gates}
Fix the encoding battlefields of \cref{sec:common:lists}, with total value $V$, and let $\eps_0 = P_0^{-60}$.
Add four reserve battlefields, each worth $M = \lceil10^6(V+D+4)^2/\eps_0\rceil+1$, and two gate battlefields, each worth $W_{\rm ext}$ specified below.
Give $P$ budget $B$, $S$ budget $b$, and $T$ budget $2M$, where
\[
 h=1/k,\qquad b_\ast=2kM,\qquad d=b_\ast+D+2,\qquad
 b=(k-1)d+b_\ast,\qquad B=b+d,\qquad R_0=2M+2 .
\]
No other players or battlefields are used.

\subsection{Two gate battlefields couple the encoding bids}
The gates let $P$ implement any list of total spend at most $D$.
Conversely, from her equilibrium strategy we can recover a list with only one extra troop.
\begin{lemma}\label[lemma]{lem:common:gates}
There is a polynomial choice of the gate value $W_{\rm ext}$ and inverse-polynomial raw tolerance $\eta = 1/W_{\rm ext}$ with the following properties.
Every $D$-list extends to a deviation for $P$ that draws a slot uniformly and earns an expected payoff of at least $W_{\rm ext}(1+1/k)$ on the two gates together.
At every raw $\eta$-NE there is a random $(D+1)$-list whose uniform slot can be coupled with $P$'s encoding bids to agree except with probability at most $p_{\rm fail}$.
The coupled pair is independent of the guards' draws.
For a rationally encoded profile, we can compute the coupling in polynomial time.
Here $e = (4M+V+2\eta)/W_{\rm ext}$ and $p_{\rm fail} = 3ke+k^2(k+1)e$.
The expected nongate spends of $P$ and $S$ are at most $(D+1)/k+Bp_{\rm fail}$ and $2M+Be$, respectively.
\end{lemma}
\begin{proof}
First consider only $P$ and $S$ on the gates. If $S$ bids $(y,b-y)$ and $P$ bids $(x,z)$, the sum of $P$'s shares on the two gates is one plus the signed coverage of $y$ by $[b-z,x]$.
Count an interior point once, an endpoint half, a point interval zero, and a reversed interval as the negative of its reversal.
If $P$ spends $t$ troops away from the gates, the signed width is $d-t$.
Given a proposed list of total cost at most $D$, choose integers $t_j$ that are at least the encoding spend in slot $j$ and sum to $D$. Tile $[-1,b+1]$ with successive intervals of widths $d-t_j$.
For the interval $[l,r]$, start with gate bids $(r,b-l)$. If the encoding bids use fewer than $t_j$ troops, put the difference on a gate. This preserves the slot's encoding bids and can only increase the gate payoff.
Both bids are at least $b_\ast+1$ and beat $T$.
The original tiling has total coverage one at every integer $0,\ldots,b$. The extra gate troops and any withdrawal by $S$ can only improve $P$'s payoff.
A uniform slot therefore secures $W_{\rm ext}(1+h)$ on the gates.
Conversely, for each integer offset $a \in [R_0,b_\ast-R_0]$ the uniform full splits of $S$ at $y = a+jd$, $0 \le j < k$, secure $W_{\rm ext}(1-h)$.
Both bids beat $T$, and an interval of width at most $d$ covers at most one grid point counting halves.

At an $\eta$-NE the total expected payoff of each of $P$ and $S$ is at least her gate guarantee minus $\eta$, and $T$ has nonnegative payoff.
Subtracting the other large player's lower bound from the total value therefore bounds the actual payoff of each of $P,S$ by her own gate guarantee plus $4M+V+\eta$.
In particular deviations by $S$ that beat $T$ on both gates imply mean signed coverage at least $h-e$.
On a draw of $P$ of signed width at most $R_0$, averaging over the offsets in the preceding grids gives coverage at most $h/2$, since $(R_0+1)/(b_\ast-2R_0+1) < 1/2$.
On other draws it is at most $h$.
Thus exceptional short draws have probability at most $2ke$.

On a draw of width greater than $R_0$, raise any gate bid of $P$ below $R_0$ to $R_0$, taking the troops from her other gate bid.
Since the width is greater than $R_0$, the reduced bid still exceeds $b$.
On an exceptional draw first restore all nongate troops and then perform the same adjustment.
Call the resulting distribution $P'$.
Keep the complete vector of nongate bids with each pair of gate bids.
The adjustment preserves all nongate bids on draws of width greater than $R_0$ and sets them to zero on exceptional draws.
The two-player gate share of any two bids of $S$ against $P'$ is no larger than her share against the actual $P,T$.
Indeed, any reduced bid of $P'$ still beats $S$, and a bid of $S$ that can earn a share on any raised or unchanged gate beats $T$.
Restoring troops on exceptional draws only helps this comparison.
In particular signed coverage under $P'$ is at least $h-e$ at \emph{every} full split of $S$, including zero endpoints.

Translate both interval ends by the same fair sign times one half, preserving the expected signed coverage at integers.
Every positive translated interval hits at most one anchor $jd$, $0 \le j < k$.
The mass of positive intervals covering each anchor is at least $h-e$.
For each anchor $jd$, let $v_j$ be the mass of positive intervals covering it and let $\nu_j$ be the conditional distribution of the translated interval together with its complete nongate allocation.
Choose $W_{\rm ext}$ large enough that $e < h$.
Choosing $j$ uniformly and then drawing from $\nu_j$ gives a distribution within $ke$ in total variation of the translated interval and its complete nongate allocation under $P'$.
The anchor events are disjoint, and their common mass with the uniform mixture is $\sum_j\min(v_j,1/k) \ge 1-ke$.
The new distribution has positive-interval coverage at least $h-(k+1)e$ at every integer split of $S$, since discarding negative coverage can only help and positive coverage is bounded by one.

For the interval at anchor $jd$ write its endpoints as $jd-d+A_j,jd+C_j$.
Then $A_j,C_j$ are half-integers between $1/2$ and $d-1/2$, and its withdrawal is $A_j-C_j$.
Only the intervals drawn at anchors $jd$ and $(j+1)d$ can cover $jd+s$ for $1 \le s < d$.
The coverage bound implies $\Pr(C_j < s) \le \Pr(A_{j+1} < s)+\theta$, with $\theta = k(k+1)e$.
Couple consecutive endpoints so that $C_j \ge A_{j+1}$ except with probability $\theta$, as illustrated in \cref{fig:common:intervals}.

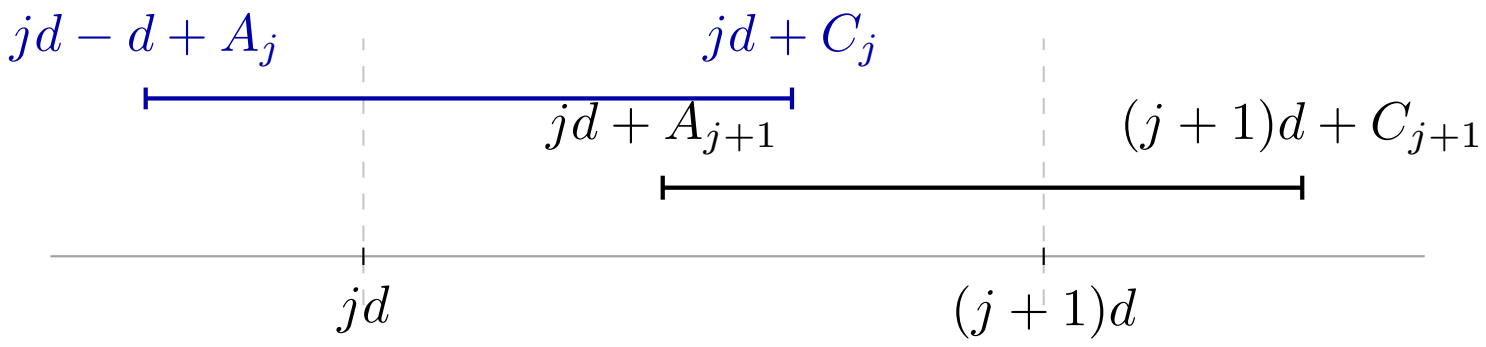
\begin{figure}[htbp]
\centering
\begin{tikzpicture}[x=0.9cm,y=0.72cm,font=\small]
\draw[gray!45,dashed] (3,-.45) -- (3,2);
\draw[gray!45,dashed] (8,-.45) -- (8,2);
\draw[gray!75] (.7,0) -- (10.8,0);
\draw (3,.08) -- (3,-.08) node[below] {$jd$};
\draw (8,.08) -- (8,-.08) node[below] {$(j+1)d$};
\draw[thick,blue!65!black] (1.4,1.45) -- (6.15,1.45);
\draw[thick,blue!65!black] (1.4,1.35) -- (1.4,1.55) node[above] {$jd-d+A_j$};
\draw[thick,blue!65!black] (6.15,1.35) -- (6.15,1.55) node[above] {$jd+C_j$};
\draw[thick] (5.2,.63) -- (9.9,.63);
\draw[thick] (5.2,.52) -- (5.2,.74) node[above] {$jd+A_{j+1}$};
\draw[thick] (9.9,.52) -- (9.9,.74) node[above] {$(j+1)d+C_{j+1}$};
\end{tikzpicture}
\caption{Two successive slots in a recovered list.
Each interval covers its own anchor.
When $C_j \ge A_{j+1}$, the intervals overlap.
In the sum of the slot withdrawals, their two intermediate endpoints contribute $A_{j+1}-C_j \le 0$.}
\label{fig:common:intervals}
\end{figure}

Here is how to couple the complete allocations in all $k$ slots.
For consecutive slots take the quantile of $C_j$ at a uniform $u$ and the quantile of $A_{j+1}$ at $u-\theta$ modulo one.
The preceding distribution-function inequality gives $C_j \ge A_{j+1}$ for $u > \theta$ (take $W_{\rm ext}$ large enough that $\theta < 1$).
Conditional on these endpoints, draw the two complete slot records from their respective conditional distributions under $\nu_j$ and $\nu_{j+1}$.
This gives a joint distribution on consecutive records with exactly those two marginals.
Use its masses as edge flows between layers $j$ and $j+1$.
At every intermediate record the incoming and outgoing masses agree, since both are its probability under $\nu_j$.
A path decomposition of this unit flow gives a single joint distribution on all $k$ records that preserves every consecutive-pair distribution, including the dependence between the two endpoints and the allocation within a slot.
Only the last slot can cover $b = (k-1)d+b_\ast$, so the coverage bound at $b$ gives $C_{k-1} \ge b_\ast+1/2$ except with probability $\theta$.
If all consecutive intervals overlap and the last interval covers $b$, the sum of the withdrawals $A_j-C_j$ is at most
$A_0-C_{k-1} \le d-b_\ast-1 = D+1$.
This follows by pairing each $-C_j$ with the next $A_{j+1}$. If an overlap or the final coverage fails, replace the tuple by a list in which every slot bids zero away from the gates.
The uniform slot differs from the original nongate allocation of $P$ with probability at most
\[
                       p_{\rm fail} = 2ke+ke+k^2(k+1)e .
\]
The uniformly chosen slot spends at most $(D+1)/k$ troops away from the gates in expectation. Thus on a draw from $P$'s actual strategy the nongate spend exceeds $D+1$ with probability at most $p_{\rm fail}$ and has mean at most $(D+1)/k+Bp_{\rm fail}$.
Dropping any reserve bids from the lists gives the required encoding lists.
All the edge masses are computable by intersecting the rational quantile intervals (splitting at the wraparound) and multiplying by the two conditional record probabilities.
Each layer has polynomially many records from the explicit support of $P$ and the two half-unit translations.
Each path extracted in the decomposition exhausts at least one edge, so the number of paths is at most the number of edges.
On each path we test the overlap and final-endpoint conditions before retaining its list.

We also need a bound on $S$'s withdrawals.
A uniform odd first bid of $P$ from $1$ through $B-1$, with its complement on the other gate, wins share $1-j/B$ against any integer gate bid $j \le b$.
Both large budgets are even.
Clamping to ensure both bids are at least $R_0$ leaves any reduced bid above $b$.
If $S$ withdraws $u$, this deviation thus earns at least $W_{\rm ext}(1+(d+\E u)/B)$ even against $T$.
The preceding payoff bound gives $\E u \le b_\ast/k+Be = 2M+Be$.
Against the actual opponents, $S$ can withdraw exactly $2M$ on every draw while securing $W_{\rm ext}(1-h)$.
Use bids $y_j = j(d+2M),z_j = b-y_j-2M$, $0 \le j < k$.
The intervals $[y_j,B-z_j]$ tile $[0,B]$ and $z_{k-1} = 0$.
Their summed coverage is at most one against any full split of $P'$.
If $P'$ spends troops away from the gates, $S$'s payoff can only increase. By the comparison defining $P'$, $S$ earns at least as much from these bids against her actual opponents.

Take $\eta = 1/W_{\rm ext}$ and double the positive integer $W_{\rm ext}$ until
\[
 (2B+2D+M+k(V+1)+2)p_{\rm fail}+Be+\eta<\eps_0/100,\qquad
 (D+1)/k+Bp_{\rm fail}\le m_0=2N_0^{-6}.
\]
All coefficients are polynomial in the parameters chosen before $W_{\rm ext}$, $e = O((4M+V+2)/W_{\rm ext})$, and $(D+1)/k < 2N_0^{-6}$ with inverse-polynomial slack.
Thus $W_{\rm ext}$ and the reciprocal normalized tolerance $(2W_{\rm ext}+4M+V)/\eta$ are polynomial in the source input.
These inequalities also give $(B+D+2)p_{\rm fail}/\mu < P_0^{-40}$ as used in equation~\eqref{eq:common:coupling}.
\end{proof}

\subsection{Four reserves give each guard a unit cost per troop}
The reserves make the cost of an encoding bid almost linear in the number of troops it uses.
\begin{lemma}\label[lemma]{lem:common:reserve}
At any raw $\eta$-NE of the game constructed in \cref{lem:common:gates}, either guard can choose any vector of encoding bids that spends $t\le V$ troops and complete it to a deviation that spends $2M-t$ troops on the reserves and earns an expected payoff there of at least
\begin{equation}\label{eq:common:reserve}
       2M-t+\E t_{\rm other}-8(h_0+t)^2/M-Be-4Mp_{\rm fail} ,
\end{equation}
where $t_{\rm other}$ is the other guard's encoding spend and $h_0 = D+2$.
\end{lemma}
\begin{proof}
We first consider the two guards alone and draw independent $X,Y$ on $\{0,\ldots,M\}$. In each draw, each interior value has probability $1/M$ and each endpoint has probability $1/(2M)$.
Take the two complementary pairs $(X,M-X),(Y,M-Y)$.
Their total is $2M$.
Against a rival bid $z \ge 1$ each coordinate earns share at least $1-z/M$ by counting wins and half the tie.
Replace $X$ by $X-t$, temporarily allowing a negative bid, which gives the bound $1-(z+t)/M$.
Raise every coordinate below $h_0$ to $h_0$.
Each pair raises at most one coordinate.
Pay its increase by deducting from the larger coordinate of the other pair, simultaneously.
The donors started at least $(M-t)/2$ and each pays at most $h_0+t$, so both finish at least $h_0$.
All four bids are legal, total $2M-t$, and beat $P$ whenever her nongate spend is at most $D+1$.
Before deductions the raised bids also yield the affine bounds at $z = 0$.

For an integer $0 \le u \le M$, $\E(u-X)_+ = u^2/(2M)$.
The first pair's expected increase is $((h_0+t)^2+h_0^2)/(2M)$ and the second's is $h_0^2/M$.
Fix a deduction $l\ge1$ required by the other pair. It is independent of the two bids in the donating pair before the adjustment. Either coordinate that could be chosen as donor had probability at most $1/M$ per bid level. Against a rival bid $z$, the donor loses share only if its bid before the deduction lies in $\{z,\ldots,z+l\}$.
A union bound charges at most $4l/M$ in share and zero when $l = 0$.
Multiplying by the reserve value $M$ and summing over both pairs bounds the expected loss on the donor battlefields by $8(h_0+t)^2/M$.
When $P$ spends more than $D+1$ troops away from the gates, the guard can lose at most the total value $4M$ of the reserves. Such draws have probability at most $p_{\rm fail}$, so the additional expected loss is at most $4Mp_{\rm fail}$.
The other guard's expected total reserve spend is at most $2M-\E t_{\rm other}+Be$ by the gate estimate and $T$'s budget.
Summing the affine bounds proves equation~\eqref{eq:common:reserve}.
\end{proof}

Give each guard an auxiliary payoff equal to her winnings on the encoding battlefields minus the number of troops she spends there. Allow all nonnegative integer bids.
A best reply spends at most $V$ troops since bidding zero has nonnegative payoff.
Let $r$ be the sum of the two guards' ordinary regrets for these payoffs. It is also the sum of their regrets on the individual battlefields, since each guard can use all her best bids together.
For each $D$-list, sum $P$'s expected winnings on the encoding battlefields over its $k$ slots against the actual guards, and let $\mathrm{OPT}$ be the largest such sum. Let $u_P$ be her expected winnings on those battlefields in one draw from the actual profile.
Attaching an optimal list to $P$'s gate deviation gives her expected encoding winnings of $\mathrm{OPT}/k$.
For each guard we use her best auxiliary reply and the reserve deviation above, with $S$ also using the gate split that withdraws $2M$.
For $i = S,T$ let $w_i$ and $t_i$ denote the actual expected encoding winnings and expected encoding spend, and let $U_i$ be the best auxiliary payoff.
Then $r = \sum_i(U_i-w_i+t_i)$.
With $h_0 = D+2$, let $E = 8(h_0+V)^2/M+Be+4Mp_{\rm fail}$.
By \eqref{eq:common:reserve}, a guard deviating to an auxiliary best reply of cost $t$ can earn at least $(U_i+t)+(2M-t+t_{\rm other}-E)$ on the encoding and reserve battlefields.
Here $t_{\rm other}$ denotes the other guard's actual expected encoding spend.
The gate guarantees in these deviations sum to $2W_{\rm ext}$ for $P$ and $S$ together.
The three players' actual payoffs on the gates and reserves sum to $2W_{\rm ext}+4M$.
Adding the three deviation inequalities and subtracting these common terms gives
\begin{equation}\label{eq:common:regret}
                     r+\mathrm{OPT}/k-u_P\le 3\eta+2E\le\eps_0 ,
\end{equation}
where the last inequality follows from the choices of $M$ and $W_{\rm ext}$.
The same inequality holds if we subtract the expected zero-bid winnings on each encoding battlefield from the scores in every slot and from $u_P$.

\section{The response of the two guards}\label[appendix]{app:guards}
Let $G$ be the largest gain to $P$ from increasing a bid by one on an encoding battlefield.
The coupling in \cref{lem:common:gates} changes $P$'s expected encoding winnings per slot by at most $Vp_{\rm fail}$, since these winnings lie between zero and $V$.
Removing one troop from a $(D+1)$-list costs at most $G$ over the whole list.
Hence equation~\eqref{eq:common:regret} gives $r \le G/k+2\eps_0$.
The trivial $G \le 2D$ first yields $r \le 4N_0^{-6}$.
To improve the bound on $r$, we bound the probability that a guard bids any particular amount in terms of $r$, and use these probabilities to bound $G$.

\subsection{A bound before the labels are known}
For a battlefield of cap $c$, write $H = c-1$ and $W = H+\delta$ as in \cref{sec:common:lists}.
Our reference distribution equalizes the guards' winnings less troop costs on this battlefield when $P$ always bids zero.
We derive it below and illustrate it in \cref{fig:common:guard}.
\begin{lemma}\label[lemma]{lem:common:coarse}
At every raw $\eta$-NE of the constructed game, $r \le 30/k$ and $G \le 10$.
Each guard bids above $H$ with probability at most $6r$.
On a battlefield of value $W$, the encoding player's gain over bidding zero and every one-troop increment differ from their reference values by at most $1240(m_0+Wr)$.
For a high visit the gain over zero differs by at most $322(m_0/W+Wr)$.
Trim one troop whenever the recovered list spends more than $D$. The expected score of the resulting random list is at least the best $D$-list score against the actual guards minus $11$.
\end{lemma}
\begin{proof}
On a battlefield of value $W$ call a supported guard bid good if its deficit from the guard's best net payoff is at most $.01$.
Each guard's total probability of bad bids is at most $100r$ and each has a good bid.
Write $x = 100Wr$ and $U_i$ for guard $i$'s best net payoff.
Let $X = X_f$ be $P$'s actual bid here, with mean $m = \E X \le m_0 < 1/4$.
Consider a guard who uses the smallest good bid $l$ of either guard.
Against a good rival bid she earns at $l$ only in a tie, and raising to $l+1$ gains at least her former gross share in that event.
Bad bids by the rival contribute at most $x$ to this guard's expected winnings at $l$.
Thus $U_i \le 1.02+x-l$.
If $t$ is the other guard's largest good bid, the first guard's probe $t+1$ wins whenever $P$ bids at most $t$ and the rival is good.
The other guard's gross at $t$ is at most $W\Pr(X \le t)$, so her best net payoff is at most $U_i+1.01+x$.
Hence each guard's best net payoff on this battlefield is at most $2.03+2x$.
In this appendix write $C_q(j) = \sum_{l = 0}^j q_l$ for the inclusive cumulative distribution of bids with masses $q$, and set $C_q(-1) = 0$.
Probing $j+1$ against either guard's bid distribution $q$ now gives
\[
 W C_q(j)\le(j+3.03+2x)/\Pr(X\le j)\le j+6+3x ,
\]
using $\Pr(X > j) \le m/(j+1)$.

A bad bid has mass at most $x/W$.
For a good bid $j > 0$ of mass $b$, if the rival also uses $j$ as a good bid, her raise gains at least $Wb(1-m)/2$ in gross.
If the rival has no good bid at or below $j$, the gross at $j$ is at most $x$, hence $j \le .01+x$ and the cumulative bound applies.
Otherwise let $l < j$ be the rival's largest good bid below $j$, assuming $j$ itself is not a good rival bid.
Lowering $j$ to $l+1$ can lose at most $x$ from bad rival bids.
Against good bids it can lose only when the rival bids at most $l$ and $P$ bids at least $l+1$, costing at most $W C_q(l)m/(l+1) \le (6+3x)m$.
Hence $j-l-1 \le .01+x+(6+3x)m$.
The rival's comparison of $l$ with $j+1$ gives $Wb(1-m) \le j+1.01-l$.
Together with the bound at zero, these cases give $Wb \le 7+4x$ for every atom.
A one-troop raise by $P$ can affect at most two adjacent levels of each guard.
Writing $W_{\max}$ for the largest value of any encoding battlefield,
\[
 G\le28+1600W_{\max}r,\qquad r\le G/k+2\eps_0,\qquad W_{\max}/k\le2N_0^{-6}.
\]
It follows that $r \le 30/k$ and $U_i \le 2.03+200Wr < 2.04$ on every battlefield.

\paragraph{The shape of the payoff for arbitrary encoding bids.}
Write $W = H+\delta$ with even $H = c-1$ and $.73 \le \delta \le .83$.
If $P$ always bids zero, the two guards equalize their net payoffs by using masses $\delta/W$ at zero, $4\delta/(3W)$ at the positive even bids through $H$, and $(2-4\delta/3)/W$ at the odd bids.
These sum to one, and consecutive net payoffs agree by counting adjacent masses and giving a three-way tie at zero share $\vartheta = 1/3$.
Thus for $0 \le j \le H$ the reference probability of bidding at most $j$ is
\begin{equation}\label{eq:common:guard-reference}
 \frac{1}{W}
 \begin{cases}
 j+\delta & j \text{ even},\\
 j+1-\delta/3 & j \text{ odd}.
 \end{cases}
\end{equation}
No bid above $H$ earns a positive net payoff.
We compare actual play to this reference distribution.

Define $A_0 = \Pr(X = 0)$, $A_j = \Pr(X < j)+\Pr(X = j)/2$ for $j > 0$, and $d_0 = \vartheta-1/2$, $d_j = \Pr(X = j)/(12A_j)$ for $j > 0$.
If the rival guard has masses $q_j$ through $H$, a bid $j$ has gross payoff divided by $WA_j$ equal to $C_q(j-1)+(1/2+d_j)q_j$.
This follows by counting the three-way tie separately.
A guard's mass $\alpha$ above $H$ is at most $6r$, since each such bid has deficit at least $1-\delta$.
On this battlefield condition each guard's bid separately on being at most $H$.
The two conditional bids and $P$'s bid remain independent.
From here on, $q$ is the rival guard's distribution conditional on bidding at most $H$. A bid $j\le H$ earns nothing if the rival bids above $H$. Its expected winnings against the original rival are therefore $1-\alpha_{\rm opp}$ times its expected winnings against $q$, where $\alpha_{\rm opp}$ is the rival's probability of bidding above $H$.
Set
\[
 f_i(j)=\frac{j+U_i}{(1-\alpha_{\rm opp})A_j}-W d_j q_j .
\]
Fix the two functions $f_i$ at this profile and consider the zero-sum game with row matrix $W\operatorname{sgn}(j-l)/2-f_S(j)+f_T(l)$.
If $u_i(j)$ is the original net payoff of bid $j$, set
\[
 D_i(j)=\frac{U_i-u_i(j)}{(1-\alpha_{\rm opp})A_j}
       = f_i(j)-W\big(C_q(j-1)+q_j/2\big).
\]
This quantity is nonnegative and has minimum zero, since a best bid costs at most $H$.
In the zero-sum game the expected payoff of $j$ is $-D_i(j)$ plus a constant independent of $j$.
Thus $D_i(j)$ is exactly its pure deficit against the observed conditioned opponent.
Taking the mean under the player's own conditioned distribution introduces a further factor $1/(1-\alpha_i)$.
Since $A_j \ge 1-m_0$ and $\alpha_i,\alpha_{\rm opp} \le 6r$, each guard's regret in the zero-sum game is at most $r/((1-6r)^2(1-m_0)) \le 2r$.

Write $f_i(j) = j+U_i+t_i\ind\{j = 0\}+e_i(j)$ with $t_i = (1/2-\vartheta)Wq_0$.
Let $E_f = m_0+Wr$ and $\operatorname{var}(h) = \sum_{j = 1}^H|h_j-h_{j-1}|$ for a sequence indexed by the bids.
The sequence $\beta_j = 1/A_j-1$ decreases, and both $\beta_0$ and $\sum_{j = 1}^H\beta_j$ are at most $m_0/(1-m_0)$, since $\sum_{j \ge 1}\Pr(X \ge j) = \E X \le m_0$.
Summing successive differences gives $\operatorname{var}((j+U_i)\beta_j) \le 2\sum_{j = 1}^H\beta_j+U_i\beta_0$.
The cost part of $e_i$ thus has variation at most $((2+U_i)m_0/(1-m_0)+\alpha_{\rm opp}H)/(1-\alpha_{\rm opp}) \le 30E_f$, using $\alpha_{\rm opp} \le 6r < .01$.
The positive-bid tie corrections have variation at most $2\sum_{j > 0}W d_j q_j \le 2m_0$ since $Wq_j \le 9$ by the atom bound and conditioning.
Hence $\operatorname{var}(e_i) \le 32E_f$.
A probe at bid one yields $W(1-\alpha_{\rm opp})q_0(1-m_0)-1 \le U_i$.
Thus $Wq_0 < 3.05$, using $U_i < 2.04$, $\alpha_{\rm opp} \le 180/k$ and $m_0 = 2N_0^{-6}$.

With $f_S,f_T$ fixed, a distribution $p$ on the rival guard's bids makes guard $i$ indifferent among $0,\ldots,H$ exactly when $W(p_{j-1}+p_j)/2 = f_i(j)-f_i(j-1)$ for $1\le j\le H$.
First set $e_i(j)=0$ for every $j$. Then $Wp_j$ equals $\delta$ at zero, $\delta+2t_i$ at positive even bids, and $2-\delta-2t_i$ at odd bids.
The last exceeds $2-.83-3.05/3 > .15$.
By \cref{lem:model:adjacent} every prefix and atom changes by at most $2\sum_j|e_i(j)-e_i(j-1)|/W$.
Consequently every equalizer atom is at least $.1/W$.
The observed duality gap is at most $4r$, so \cref{lem:model:deficits} bounds the sum of the pure deficits on either side by $40Wr$ and their variation by $80Wr$.
Bounding the sum avoids charging the largest individual deficit separately at all $H+1$ bids.

For the observed distribution the adjacent equations read
\[
 W(q_{j-1}+q_j)/2=f_i(j)-f_i(j-1)-D_i(j)+D_i(j-1),\qquad 1\le j\le H .
\]
By \cref{lem:model:adjacent}, each conditioned atom and prefix differs from that of the equalizer with the same $t_i$ and $e_i = 0$ by at most $2(32E_f+80Wr)/W \le 224E_f/W$.
In particular $|Wq_0-\delta| \le 224E_f$.
Replacing $t_i$ by its reference value $t_* = (1/2-\vartheta)\delta$ changes each atom and prefix by at most $2|t_i-t_*|/W \le 224E_f/(3W)$, since the changes at odd and positive even bids alternate.
Undoing conditioning adds at most $6r$.
Thus every actual atom and prefix differs from its reference value by at most $310E_f/W$, also for bids above $H$.
In equation~\eqref{eq:model:share} each of the two guard factors is a convex combination of two adjacent prefix probabilities.
Both factors lie in $[0,1]$, so at any bid $P$'s expected winnings against the actual guards differ from her winnings against the reference guards by at most $620E_f$ in raw units.
A gain above zero or a one-troop increment changes by at most $1240E_f$.
In particular, either guard assigns probability at most $2/W$ to each bid, since the reference probability is at most $1.11/W$ and $Wr\le 60N_0^{-6}$.
Above $H$ the entire mass is at most $6r$.
Consequently $G \le 8$, and we may use $G \le 10$.
Equation~\eqref{eq:common:regret}, the coupling and the single-troop trim give expected gap at most $k(\eps_0+Vp_{\rm fail})+10 \le 11$ on whole lists.
At a bid of $c$ or above, the raw gross changes by at most $12Wr$, since such a bid wins when both guards bid at most $H$.
The zero-bid gross is $W/3$ times the product of the two actual zero masses.
Each mass is at most $2/W$, and the reference zero mass is at most $1/W$.
The prefix bound at zero therefore gives an error of at most $310E_f/W$ in this gross.
The gain above zero at a high visit has error at most $12Wr+310E_f/W \le 322(m_0/W+Wr)$.
\end{proof}

\subsection{Reading short and high visits}\label{app:guards:response}
Fix an ordinary encoding battlefield $f$, and let $X$ and $X'$ be $P$'s actual and repaired bids coupled in \cref{sec:common:repair}.
The repaired bid has probabilities $u,v$ at $H,c$, respectively, and probability $1-w$ at zero, where $w = u+v$.
Let $T_f = \E[(1+X+X')\ind\{X \ne X'\}]$ as before.
Both means are at most $m_0$.
We use these two frequencies to estimate how often each guard bids $H$. A short visit can tie such a bid, so these probabilities enter $P$'s gain from raising her bid from zero to $H$.
\begin{lemma}\label[lemma]{lem:common:fine}
For the coupled bids in equation~\eqref{eq:common:coupling}, let $w = u+v$ and $a = 4/3$.
Against the actual guards, $P$'s gain from raising her bid from zero to $H$ equals the reference gain plus $W(u+av)$, up to an absolute error of
\[
 4000\big(w+Ww^2+T_f+Wr+m_0/W\big).
\]
\end{lemma}
\begin{proof}
We use the notation from the proof of \cref{lem:common:coarse}.
In particular, $q$ is the rival guard's distribution conditional on bidding at most $H$.
For the repaired bid define $f'_i(j) = (j+U_i)/A'_j-Wd'_jq_j$, where $A'_j,d'_j$ use $X'$ in place of $X$.
To bound the errors in the adjacent payoff differences, use the norm $\|h\|_* = \|h\|_\infty+\operatorname{var}(h)$, which satisfies $\|h_1h_2\|_* \le \|h_1\|_*\|h_2\|_*$.
Both $A$ and $A'$ increase from at least $1-m_0 \ge 3/4$ to at most one, so $\|1/A\|_*,\|1/A'\|_*,\|A'\|_* \le 2$.
Dropping the factor $1/(1-\alpha_{\rm opp})$ from the term $(j+U_i)/((1-\alpha_{\rm opp})A_j)$ in $f_i$ changes it by at most $72Wr$ in this norm, since $\alpha_{\rm opp}/(1-\alpha_{\rm opp}) \le 12r$ and $\|j+U_i\|_* \le 3W$.

For coupled bids $b \ne d$, the difference of their contributions to $A_j$ and $A'_j$ has supremum at most one, variation at most two, and vanishes for $j > \max(b,d)$.
Multiplying by $j+U_i$ on this range gives norm at most $3(2\max(b,d)+U_i) \le 10(1+b+d)$.
Averaging over the coupling and dividing by $AA'$ therefore gives $\|(j+U_i)(1/A-1/A')\|_* \le 40T_f$.
The zero-bid tie coefficient is constant.
For the other bids use $Wq_j \le 3$, $\|A-A'\|_\infty \le \Pr(X \ne X')$, and $\sum_j|\Pr(X = j)-\Pr(X' = j)| \le 2\Pr(X \ne X')$.
Since the norm is at most three times the sum of absolute entries, changing the tie term $Wd_jq_j$ costs at most
\[
 \frac34\left(\frac{2}{1-m_0}+\frac{1}{(1-m_0)^2}\right)\Pr(X\ne X')\le4T_f .
\]
Writing $u'_i(j)$ for the net payoff against $X'$ and the conditioned rival, we have
\[
 u'_i(j)-U_i=A'_j\big(f_i(j)-f'_i(j)-D_i(j)\big).
\]
The deficit sum and variation bounds give $\|D_i\|_* \le 120Wr$.
Combining the estimates yields $\|u'_i-U_i\|_* \le 2(44T_f+192Wr) \le 400(T_f+Wr)$.

Write $z = q_0$ and $y = q_H$ for the conditioned opponent's masses at zero and $H$.
Against $X'$ and this opponent, guard $i$'s gross payoff for $1 \le j < H$ is $W(1-w)(C_q(j-1)+q_j/2)$ and at zero it is $W(1-w)\vartheta z$.
At $H$ a short encoding bid ties the guard.
The extra gross payoff is $Wu((1-y)/2+y/3)$, since the other guard joins that tie with probability $y$.
Let $E_{\rm ev},E_{\rm od}$ be the sums of $u'_i(j)-u'_i(j-1)$ over the positive even and odd bids through $H$, respectively.
The two sets of increments are disjoint, so $|E_{\rm ev}|+|E_{\rm od}| \le 400(T_f+Wr)$.
Pairing adjacent masses in the two sums gives
\begin{align*}
 2E_{\rm ev}/W &= (1-w)(1-z)+u(1-y/3)-H/W,\\
 2E_{\rm od}/W &= (1-w)(1-y)+(1-2\vartheta)(1-w)z-H/W .
\end{align*}
The even sum includes the top bid. In the first increment of the odd sum, raising a guard's bid from zero to one increases her expected winnings by $W(1-w)((1-\vartheta)z+q_1/2)$ before the cost of the extra troop.
Write $s = u+av$ and recall $a = 2(1-\vartheta) = 4/3$ and $y^* = a\delta/W$.
Eliminating $z$ gives
\[
 (1-w+(a-1)u/3)y=y^*-s-2\big((a-1)E_{\rm ev}+E_{\rm od}\big)/W .
\]
The coefficient of $y$ lies between $1-w \ge 3/4$ and one.
Since $y^* \le 1.11/W$ and $s \le 4w/3$, either guard's top mass satisfies
\[
 |y-y^*+s|\le e_y:=2w/W+2w^2+1100(T_f/W+r).
\]
Let $y_1,y_2$ be the two guards' probabilities of bidding $H$ conditional on bidding at most $H$. Against these conditioned guards, $P$'s expected winnings from a bid of $H$ are $W(1-(y_1+y_2)/2+y_1y_2/3)$.
Since each $y_i \le 3/W$ and $y^* \le 2/W$, the product term changes by at most $5(s+e_y)/3$ in raw units.
At $H$, $P$'s expected winnings against the conditioned guards equal her expected winnings against the reference guards plus $Ws$, up to an error of $3We_y+3w$.
Removing the conditioning changes her expected winnings at $H$ by at most $12Wr$. At zero her expected winnings against the actual and reference guards differ by at most $310E_f/W$.
The change in the short gain above zero therefore differs from $W(u+av)$ by at most
\[
 3We_y+3w+12Wr+310E_f/W\le4000\big(w+Ww^2+T_f+Wr+m_0/W\big).
\]
\end{proof}

\section{Hardness for each constant number of players}\label[appendix]{app:exact-count}

\subsection{Common values and unequal budgets}

\begin{corollary}\label[corollary]{cor:exact-count}
Fix an integer $p \ge 3$ and a rational exponent $\gamma > 0$, both independent of the input.
For games with exactly $p$ players, common battlefield values, and positive unary budgets that may differ, computing an $m^{-\gamma}$-Nash equilibrium is PPAD-complete.
The common values can be positive integers bounded by a polynomial in the source instance size.
\end{corollary}

The case $p = 3$ is \cref{thm:hard}.
If we simply append players who always bid zero, an empty battlefield pays each of the original players $1/p$ of its value.
We first give such a player a positive budget and make her spend it all on a new battlefield with high probability at every sufficiently accurate equilibrium.
We then show how to choose the values in the three-player reduction for the empty-field share $1/p$.

\paragraph{Giving a player a positive budget.}
Consider an intermediate game with $p$ players, some of whom have only the zero allocation.
Call the others active and normalize the common battlefield values to sum to one.
Let $B_{\max}$ be the largest active budget and $0 < \rho \le 1$ the desired regret.
Activate one more player by giving her $B_{\max}+1$ troops, and add one battlefield of value $U = \lceil 32p^2/\rho\rceil$.
All active players may bid on it.
Request a normalized equilibrium of error $\eta/(1+U)$, where $\eta = \rho/(8p)$, so all raw regrets are at most $\eta$.

Write $q$ for the probability that the new player sends at least one troop to an old battlefield, and $A$ for the expected amount of the new prize awarded to everyone else.
By bidding all her troops on the new battlefield she gains $A$ there and loses at most $q$ on the old battlefields.
Hence $A \le q+\eta$.
A previously active player with budget $B_{\max}$ can bid it all on the new battlefield and receive at least $U/p$ whenever the new player sends a troop elsewhere.
Her current payoff is at most $1+A$, so
\[
       qU/p \le 1+A+\eta \le 1+q+2\eta \le 4 .
\]
Delete the new battlefield and restore the new player's zero allocation.
The previously active players now spend at most their old budgets.
Their current old-field payoffs can only rise when the new player's bids disappear.
Every deviation that spends at most the player's budget extends to a target deviation by putting her unspent troops on the new battlefield, and deleting the new player's old bids improves that deviation's old-field payoff by at most $q$.
Thus each projected regret is at most $\eta+A+q \le 2(\eta+q)$.
Fill each previously active player's surplus on a fixed old battlefield as in \cref{lem:precision:fill}.
The proof includes the players who must bid zero because the lost shares on a battlefield, including theirs, sum to the gain of a bidder who raises her bid.
By \cref{lem:precision:fill}, each player's regret after spending the remaining troops is at most the sum of the projected regrets, hence at most $2p(\eta+q) \le \rho$.
Projection and filling operate on the polynomial-support allocations obtained by flow decomposition.
We apply this construction $p-3$ times, always counting all $p$ players in empty ties.
Each step adds one battlefield, raises the largest budget by one, and takes the reciprocal tolerance from $1/\rho$ to $8p(1+U)/\rho=O(p^3/\rho^2)$.
Since $p-3$ is constant, the reciprocal tolerance after all activation steps remains polynomial in the source size whenever $1/\rho$ is polynomial.

\paragraph{The three active players with empty-field share $1/p$.}
Fix $p \ge 4$, put $\vartheta=1/p$ and $a=2(1-\vartheta)$, and use the notation of \cref{sec:common}.
The only change to a battlefield outcome with three active players is at an all-zero bid.
In particular, three active bidders tied at a positive bid still receive one third each.
We will show that, compared with the reference guards, $P$'s gain from a short visit over bidding zero increases to first order by $W(u+av)$, where $u$ and $v$ are the frequencies of short and high visits to this battlefield after the lists are repaired and $W$ is its value.
Use this $a$ in equation~\eqref{eq:common:score}.
The directed edge correction has coefficient $|a_{ji}-a_{ij}|/a$, and the self correction has coefficient $\gamma_i/(a-1)$, so its contribution is $a\gamma_i m_i/(a-1)-\gamma_i x_{i1}$.
The block-mass estimates hold since $1/(aJ)\le 1/((4/3)J)$.
Multiply the coefficients and biases by $2(p-1)(p-2)$ before computing $Q,N_0$ and the caps, so the coefficients $k_f$ are integers throughout the list construction.
This factor is at least four, so a scaled gap of $4/(1000n)$ suffices for the within-pair decoder.

The positive gate security bids and the reserve bids used for the guarantees in \cref{app:gates} beat every player who must bid zero.
When $S$ tests a split with a zero bid on one gate, $P$'s adjusted strategy $P'$ bids at least $R_0$ on that gate. The comparison with $P'$ therefore assigns $S$ zero payoff there.
The sum of actual gate and reserve winnings of the three active players is at most $2W_{\rm ext}+4M$, which is the upper bound used in equation~\eqref{eq:common:regret}.
Thus the list coupling and the bound $m_0=2N_0^{-6}$ on $P$'s mean bid on each encoding battlefield hold with this tie rule.
The sum $r$ of the two guards' regrets for winnings less troop cost again satisfies $r\le G/k+2\eps_0$, where $G$ is $P$'s largest gain from one more troop.

Consider an encoding battlefield of value $W=H+\delta$, where $H$ is the largest bid in the guards' reference distribution and is even. Suppose $P$ bids zero.
The distribution $q^*$ supported on $0,\ldots,H$ that makes the other guard indifferent among these bids has masses
\[
      \frac{\delta}{W}\ \text{at zero},\qquad
      \frac{a\delta}{W}\ \text{at positive even bids},\qquad
      \frac{2-a\delta}{W}\ \text{at odd bids}.
\]
Indeed, the first adjacent payoff difference is zero because $(1-\vartheta)Wq^*_0+Wq^*_1/2=1$, and every later adjacent pair of masses sums to $2/W$.
Against two independent draws from $q^*$, the reference gain to $P$ from a high visit above bidding zero is $W-\vartheta\delta^2/W$.
Raising $P$'s bid from $H$ to $H+1$ earns her an additional $\lambda=a\delta-(a\delta)^2/(3W)$, since three positive top bids share equally.

The change in the empty tie also affects how we prove closeness to this reference.
In the auxiliary zero-sum game of \cref{app:guards}, first set the error terms $e_i(j)$ to zero. The indifference equations for guard $i$ then require each odd bid of her rival to have probability $(2-\delta-(1-2\vartheta)Wq_0)/W$. Here $q_0$ is the probability that the rival guard bids zero conditional on bidding at most $H$.
To keep this quantity positive even for small $\vartheta$, we lower the fractional parts $\delta$ of the battlefield values and sharpen the bound on $Wq_0$.
Choose $\delta_f=(1/2+s_f/N_0^2)/a$ on each noncalibration ordinary battlefield with cut index $s_f$, and $\delta_*=(3/5)/a$ on a selector.
Use $\delta_*$ as the center for the calibration in \cref{sec:common:lists}, setting $T_z=D-(1-\delta_*)RQ+R\mu b_z$ and $\delta_z=(T_z-A_z)/(RQ_z)-H$ with the reference gains just computed.
As in \cref{sec:common:lists}, there are at most $J+19$ other ordinary visits before repetition. This bounds $|\delta_z-\delta_*|$ by $[2R(J+21)+R\mu|b_z|]/(RQ_z)<.009$.
The calibration error is at most $RQ_z\vartheta\delta_z^2/W$.
All fractional parts lie in $[.24,.41]$.
The regular last-troop gains are within $1/C_0$ of $1/2+s_f/N_0^2$, while the selector and calibration gains lie between $.58$ and $.62$.

We verify that the guards' actual bids remain close to this reference.
The good-bid comparisons at the start of \cref{app:guards} use only that raising a lowest tied bid gains at least its previous share and that a positive two-way tie pays half.
They give $r\le 30/k$ and $Wr \le 60N_0^{-6}$.
Each guard bids above $H$ with probability at most $6r$, since any such bid has net payoff at most $\delta-1$.
The following bound supplies the full-support equalizer used in the remainder of that proof.

Let guards $S,T$ use unconditioned laws $x,y$, respectively, and put $E=m_0+Wr$.
Suppose $Wy_0>1.43$.
For $S$, raising zero to one gains at least $(1-\vartheta-m_0)Wy_0-1>.07$ in net payoff, so $x_0\le15r$.
For $T$, zero earns at most $\vartheta Wx_0$ and has deficit at most $r/y_0\le Wr$.
Yet bidding $H$ earns at least $\delta-Wx_H/2-6Wr-2m_0$ in net payoff, since $S$ exceeds $H$ with probability at most $6r$ and $P$ reaches $H$ with probability at most $m_0/H$.
These comparisons force $Wx_H>.4$.
For $S$, however, bid one earns at least $(1-m_0)Wy_0-1$ and bid $H$ earns at most $\delta\le .41$.
Thus $H$ has deficit greater than $.019$, giving $Wr\ge .019Wx_H>.0076$ in contradiction to $Wr\le60N_0^{-6}$.
Interchanging the guards and conditioning on bids through $H$ gives $Wq_0<1.44$ for either guard.

The odd equalizer numerator is therefore greater than $.15$.
The zero and positive-even numerators are at least $\delta$.
The variation error in each numerator is at most $64E$, so every equalizer mass exceeds $.1/W$.
The auxiliary game's duality gap is at most $4r$, so \cref{lem:model:deficits} bounds the sum of pure deficits by $40Wr$.
By the adjacent-sum comparison in \cref{app:guards}, each conditional bid probability and each cumulative probability differs by at most $224E/W$ from its value in the equalizing distribution with $e_i=0$ and zero-bid tie correction $t_i=(1/2-\vartheta)Wq_0$.
At zero this gives $|Wq_0-\delta|\le224E$.
Replacing $t_i$ by $(1/2-\vartheta)\delta$ changes any atom or prefix by at most $(1-2\vartheta)224E/W$. Removing the conditioning changes it by at most another $6r$.
The total error from reference is at most $500E/W$.
The reference distribution assigns probability at most $1.51/W$ to each bid, so each guard's actual probability at any bid is below $2/W$ and $G\le 8$.
The resulting errors in an increment and in a high gain above zero are at most $2000E$ and $1000(m_0/W+Wr)$, respectively, by the same two-guard payoff calculation.

The expected whole-list gap after trimming is consequently at most eleven.
For the repair in \cref{sec:common:repair}, an interior near-cap troop still earns more than $1.8$ because the two adjacent reference masses sum to $2/W$ and the other guard is below them with probability above $.99$.
A last troop earns more than $.48$ and less than $.63$, and clearing a stray or an overbid costs at most $.02$ per troop.
The first repair thus gains at least $.46$ per restored troop and changes at most two sites per troop.
Transferring a last troop from a capped visit to an interior shortfall gains at least $1.8-.63$.
For each label the cut indices still give a gain of at least $1/(3N_0^2)$ when a troop moves from an intended short visit at cap to an intended high visit one below cap.
These margins give the same bound of $6N_0^2g$ changed sites for list gap $g$, and hence the same weighted coupling bound $T_f$ in equation~\eqref{eq:common:coupling}.

Finally, the odd sum in \cref{app:guards:response} uses the zero-bid coefficient $1-2\vartheta$, and the even sum uses the positive three-way tie at $H$.
Write $u,v$ for the repaired short and high frequencies, $w=u+v$, and $y$ for the rival guard's conditioned top mass.
Eliminating her conditioned zero mass from these two sums gives
\[
 \bigl(1-w+(a-1)u/3\bigr)y = a\delta/W-u-av+e,\qquad
 |e|\le 800(T_f/W+r).
\]
Indeed $a-1\le 1$ and $|E_{\rm ev}|+|E_{\rm od}|\le 400(T_f+Wr)$ by the same variation estimate, since the zero-bid coefficient is the same for the actual and repaired bids.
Using $a\le2$ and $1-w\ge 3/4$, the change from reference in $P$'s gain from raising zero to $H$ is $W(u+av)$ with absolute error at most $10^4(w+Ww^2+T_f+Wr+m_0/W)$.
Summing as in \cref{sec:common:repair} gives error in units of $R\mu$ at most $3\cdot10^9N_0^3/R<1/(2\cdot10^4n)$ before the coefficient and calibration errors.

At the raw tolerance of \cref{lem:common:gates}, the same score comparison and conditioning yield a $1/4$-well-supported equilibrium of the source game from every equilibrium of that accuracy with three active players and $p-3$ players who must bid zero.
Dividing this tolerance by the total value of all the battlefields gives the inverse-polynomial starting tolerance $\rho$ for activation.
Giving each such player a positive budget as above yields an ordinary game with exactly $p$ players.
As in \cref{sec:precision}, we add zero-valued battlefields and round the values to positive integers, now with $n_0=p$. This preserves the number of players and gives the claimed error $m^{-\gamma}$.
Membership follows from~\cite[Thm.~5.2]{bichler2026complexity}.

\subsection{Player-specific values and equal budgets}

\begin{corollary}\label[corollary]{cor:private-count}
For every integer constant $p\ge3$ and rational constant $\gamma>0$, computing an $m^{-\gamma}$-Nash equilibrium with exactly $p$ players, equal budgets, and player-specific values is PPAD-complete.
\end{corollary}
\begin{proof}
Start with a common-value hard instance from \cref{cor:exact-count} on $p$ players, with values summing to one and budgets $B_i$.
Let $\eta$ be a rational inverse-polynomial error sufficient for its decoder, for example the reciprocal of its battlefield count using \cref{cor:exact-count} at exponent one.
Give every player $B=\max_i B_i$ troops, and write $S=pB$, $J=2(S+1)$ and $a=\eta/(8S)$.
For each player $i$, add $B-B_i$ battlefields of value four to her and $J$ reserve battlefields of value $a$ to her. The other players value these new battlefields at zero and may bid on all of them.
For each player, sum the raw values she assigns to all the battlefields and divide her values by that sum. Let $W$ be the largest of these sums before normalization.

Set $d=a/8$ and $\tau=(d/W)^2/(8p)$. Append zero-valued battlefields until the resulting count $m$ satisfies $m^{-\gamma}\le\tau$. This takes only polynomially many battlefields.
Take any $m^{-\gamma}$-Nash equilibrium of this game. Delete allocations of normalized deficit greater than $d/(2W)$ and condition each strategy on the rest. Each player loses probability mass at most $d/(4pW)$.
Coupling the old and new draws shows that any deviation's normalized payoff changes by at most $d/(4W)$, so each remaining deficit is at most $d/W$.
Under the raw values, every remaining allocation is therefore within $d$ of a best response.
All these operations run in polynomial time on the explicit supports or decomposed flows of \cref{sec:model}.

No supported allocation now spends a troop on a battlefield worth zero to its bidder.
Moving it to a uniformly chosen one of her $J$ reserves finds an empty reserve with probability at least $1-S/J$, since at most $S$ battlefields are occupied in any outcome.
On an empty reserve her share rises from $1/p$ to one, giving expected gain at least $a(1-S/J)(1-1/p)>d$.
Thus only the owner bids on an added battlefield of positive value to her.
If she leaves one of her value-four battlefields empty, she can move a troop there at cost at most one from an old battlefield, a reserve, or a duplicate bid on another value-four battlefield.
She gains $4(1-1/p)$ there. Likewise, a duplicate bid on a value-four battlefield can move to an unused reserve for gain $a(1-1/p)>d$.
Each supported allocation therefore spends exactly one troop on each of its owner's value-four battlefields and at most $B_i$ on the original ones.

Project the strategies onto the original battlefields. Fix any deviation of player $i$ on those battlefields that spends at most $B_i$ troops. She can extend it to a full allocation by sending one troop to each of her value-four battlefields and the remaining troops to her reserves.
She then earns the full value of her value-four battlefields and at least $Ja/p$ on her reserves, the payoff she receives when all $J$ reserves are empty. A supported allocation can earn at most $aB_i$ more than this on her reserves.
Thus her projected regret against all deviations that spend at most $B_i$ is at most $d+aB_i$.
Since the original values are common, \cref{lem:precision:fill} restores the original budgets with regret at most $pd+a\sum_i B_i<\eta$ for every player.
This yields a source solution. Membership follows as in \cref{sec:precision}.
\end{proof}

\section{Constant-error hardness with many players}\label[appendix]{app:constant-hard}

We prove \cref{thm:constant-hard}. In the construction of Bichler and Ghosh~\cite[Sec.~4]{bichler2026complexity}, a small group of players represents each gate of a circuit.
Their analysis decodes an assignment satisfying every gate from a sufficiently accurate well-supported equilibrium.
An ordinary approximate equilibrium allows players to bid occasionally on battlefields outside their groups. We show how to decode an assignment satisfying all but a small fraction of the gates.

\paragraph{The circuit.}
The weak \textsc{Pure-Circuit} result of~\cite[Lem.~11.5]{openai2026pcp} gives a rational constant $\delta>0$ and a polynomial-time reduction from \textsc{End-of-Line} to circuits with \textsc{Nand} and \textsc{Purify} gates.
Each wire is the output of one gate and the input of one gate, and the wires within each gate are distinct. The circuit may have cycles.
An assignment takes values in $\{0,1,\bot\}$. A \textsc{Nand} gate must output one if either input is zero, and zero if both inputs are one.
A \textsc{Purify} gate has one input and two outputs. At least one output must be Boolean, and both must copy the input when it is Boolean.
From any assignment violating at most a $\delta$ fraction of gates one can compute a solution to the original \textsc{End-of-Line} instance in polynomial time.
Replace each \textsc{Nand} by an \textsc{And} followed by a \textsc{Not} on a fresh wire. An \textsc{And} must output zero if either input is zero, and one if both inputs are one. A \textsc{Not} must complement a Boolean input.
A violation at an original gate requires at least one violation in its own replacement.

\paragraph{The players and battlefields.}
Let $\eta>0$ be a rational constant to be chosen below. From an instance with $M>0$ original gates take $R$ disjoint copies of the expanded circuit, where $R$ is the least positive integer giving at least $1/\eta$ players in the construction below. This ensures that a player's share of an empty battlefield is at most $\eta$. An empty circuit already has a solution.
Each wire has a primary player with three troops and two bit battlefields, numbered zero and one, worth one each to her.
For each input wire of a gate and each side $s\in\{0,1\}$, add two auxiliary battlefields $A_s,B_s$ and the following players. These battlefields are separate for every input and gate. The table gives the troop counts before we raise all budgets to three.
\begin{center}
\small
\begin{tabular}{@{}llp{.60\linewidth}@{}}
\toprule
Player & Troops & Gate battlefields and their values\\
\midrule
Detector & 1 & Her input's bit battlefield $s$ (value one) and $A_s$ (value $1/20$)\\
Blocker & 2 & $A_s$ (value one) and $B_s$ (value $11/10$)\\
Guard & 1 & $B_s$ (value one)\\
Pressure player & 1 & $B_s$ (value one) and one output bit battlefield (value $3/10$)\\
\bottomrule
\end{tabular}
\end{center}
For a \textsc{Not} gate, two pressure players on each input side $s$ value side $1-s$ of the output.
For an \textsc{And}, each input has three pressure players on side zero and one on side one. A pressure player on input side $s$ values output side $s$.
For a \textsc{Purify}, four pressure players on side zero value side zero of the first output, and four on side one value side one of the second output.
Add two one-troop bias players valuing side one of the first output at one, and two valuing side zero of the second output at one.

Give each player four new reserve battlefields valued only by her. Each guard values her reserves at $b=10^{-4}$ apiece, and every other player values hers at $1/1400>b$ apiece.
If her stated troop count is $B_i<3$, give her three troops and $3-B_i$ more battlefields worth $3/2$ each to her.
All unspecified values are zero, and everyone can bid on every battlefield.
Write $v_{ij}$ for these raw values. For each player, the sum of her values for all the battlefields is at most six. For each battlefield, the sum of all players' values for it is at most seven.
Indeed, a bit battlefield can have one primary, one detector, and up to six pressure players or two bias players. On $B_s$ there is one blocker, one guard, and at most four pressure players.
The number of expanded gates over the copies is $G\le2RM$, and there are $n\le22G$ players since each gate has at most two output wires and twenty auxiliaries.
The game uses the normalized rows and splits all ties uniformly.

\paragraph{Bounding the effect of bids on zero-valued battlefields.}
Let $x$ be any $\eta$-Nash equilibrium for the normalized values with uniform ties. For the following payoff and deficit calculations, consider an auxiliary game with the raw values in which each player earns zero on every battlefield where all bids are zero.
Restoring uniform empty ties increases any allocation's payoff by an amount in $[0,6/n]$.
Each player's mean deficit in the auxiliary game is therefore at most $r=6\eta+6/n\le12\eta$.
Let $z_i$ be the probability that player $i$ sends any troop to a battlefield she values at zero, and $q_i$ the expected number of rival troops on her four reserves.
Each allocation counted by $z_i$ leaves at least two reserves unused. One of these receives an expected number of rival troops at most $q_i/2$.
With probability at least $1-q_i/4$ that reserve receives at most one rival troop, so moving a troop there from the zero-valued battlefield gains at least $b/2$ on this event.
Consequently $r\ge z_i(b/2)(1-q_i/4)$ and $z_i\le 2r/b+q_i/4$. A rival troop on a reserve is worth zero to its bidder, who sends at most three troops in any draw. Hence
\[
   \sum_i q_i\le 3\sum_i z_i,\qquad \sum_i z_i\le 8nr/b .
\]

Set $h=1/200000$. From each strategy delete the allocations counted by $z_i$ and those with deficit greater than $h$ against $x_{-i}$ in the auxiliary game. Denote their combined probability by $d_i$.
Condition on the remaining allocations, or put all three troops on one of the player's reserves if none remain. Call the new product profile $y$.
At $y$ every troop goes to a battlefield its bidder values, and $D=\sum_i d_i\le nr(8/b+1/h)$ by the mean deficit bound.
Couple the old and new draws independently for each player by keeping every surviving draw.
If $t_j$ is the probability that any bid on $j$ changes, then $\sum_j t_j\le6D$, since a changed draw has positive bids on at most three battlefields before and three after.
For every fixed allocation of player $i$, changing her opponents' strategies from $x_{-i}$ to $y_{-i}$ changes her expected raw payoff by at most $L_i=\sum_j v_{ij}t_j$. Since $\sum_i v_{ij}\le 7$ on each battlefield, $\sum_i L_i\le42D$.

Call a player exceptional if $d_i=1$ or $L_i>h/2$. Their number $E$ satisfies
\[
     E\le D+(2/h)\sum_iL_i\le Hnr,\qquad H=(1+84/h)(8/b+1/h).
\]
For each other player, every surviving allocation had deficit at most $h$ against $x_{-i}$. Its payoff and the best-response payoff each change by at most $h/2$.
Thus its deficit against $y_{-i}$ is at most $2h=10^{-5}$ against all legal deviations.
Each such allocation sends exactly one troop to each of its owner's battlefields of value $3/2$.
If one is empty, the three troops include one on a battlefield worth at most $11/10$ or a duplicate on another battlefield of value $3/2$. Moving this troop to the empty battlefield costs at most $11/10$ at its origin.
A duplicate can also move to an unused reserve for gain at least $b$. Only the owner bids on these battlefields at $y$, so both improvements exceed $2h$.
These players therefore have exactly their stated troop counts available for the gate and reserve battlefields, and any deviation using that count lifts to a full allocation.

\paragraph{Reading the intact gates.}
For each wire, let $p$ be the probability under $y$ that its primary player bids at least two on the battlefield numbered one. Assign the wire zero if $p\le 1/50$, one if $p\ge49/50$, and $\bot$ otherwise.
Consider a gate whose input and output primaries are nonexceptional, and whose own auxiliaries and those of all gates sharing one of its wires are nonexceptional.
At $y$ only these players send troops to that gate's auxiliary battlefields and the bit battlefields of its wires, since no player sends troops to a battlefield she values at zero.
We verify why the local comparisons of~\cite[Lems.~4.2--4.7 and Sec.~4]{bichler2026complexity} imply that the gate is satisfied under just these conditions.

First consider a primary player on an input or output wire of the gate. If she bids all three troops on one bit battlefield, moving the third troop to the other gains at least $1/8$, since at most seven one-troop auxiliaries can visit either battlefield.
With only three troops she cannot bid two or more on both sides. On at least one side she therefore bids at most one with probability at least $1/2$. The detector on that side earns at least $1/16$ there and at most $1/20$ elsewhere, so she always bids on that bit battlefield.
A primary using a reserve can move that troop to a bit battlefield where she bids zero for a return of at least $1/8$, or raise her bid from one to two on the detector's side for a gain of at least $1/2$. Either gain exceeds the foregone reserve payoff plus $2h$.
This rules out reserve bids as well, so the only supported pairs of bit bids are $(2,1)$ and $(1,2)$. For an output wire, the detector belongs to the gate that consumes it. This is why we require the neighboring auxiliaries to be nonexceptional.

For an input side, write $p_s$ for its primary's probability of doubling there. The detector's payoff on the bit is between $(1-p_s)/8$ and $(1-p_s)/2$.
The blocker only splits her two troops across $A_s,B_s$ or doubles on $B_s$. A troop on a reserve can move to an unused auxiliary battlefield for a return of at least $\min(1/2,11/60)$, and doubling on $B_s$ earns $11/10$, more than doubling on $A_s$.
Thus the detector earns between $1/40$ and $1/20$ on $A_s$.
The detector bids on the bit if $p_s\le11/20$ and on $A_s$ if $p_s\ge20/21$.
Whenever the detector bids only on the bit, the blocker splits (earning at least $1+11/60$), and each pressure player earns at least $1/6$ on $B_s$, above the $3/20$ she can earn on her output bit.
Whenever the detector bids only on $A_s$, the blocker must double on $B_s$ with probability at least $1-6(b+2h)$. If the blocker split with probability $\lambda>6(b+2h)$, the guard would earn at least $\lambda/6>b+2h$ on $B_s$ and always enter. Doubling would then earn the blocker at least $11/10-(1/2+11/20)=1/20$ more than splitting, ruling out any split.
Each pressure player now earns at most $3(b+2h)$ on $B_s$, less than $1/1400-2h$.

In this second case, if the output primary doubles on a pressure player's target bit with probability $p<49/50$, the pressure player earns at least $(1-p)(3/10)/8>1/1400+2h$ there and so always bids there.
A bias player's choice depends only on her own target bit. If the primary doubles there with probability $p<49/50$, the bias player earns at least $(1-p)/4>1/1400+2h$ there and so always enters.
Suppose the primary bids one on the target side and two on the opposite side. If at least $k$ rivals bid on the target side and at most $\ell$ can bid on the opposite side, exchanging the primary's two bids gains at least $1/(1+\ell)-1/(1+k)$.
For example, a zero input to an \textsc{And} sends all three of its zero-side pressure players to output zero under the supposition $p<49/50$, and none to output one. The only rivals who can visit output one are the other input's one-side pressure player and the output detector. This gives $(k,\ell)=(3,2)$ even if the other input is $\bot$.
Two one inputs to an \textsc{And} give $(2,1)$ for output one. A Boolean input to a \textsc{Not} likewise gives $(2,1)$ for its complement.
For a \textsc{Purify}, a detector that always bids on $A_s$ forces its pressure players' target with $(4,3)$, and a detector that always bids on the input bit forces the opposite side of that output through the bias players with $(2,1)$.
Every listed gain exceeds $2h$, which would force the primary always to double on the target, contradicting $p<49/50$.
A Boolean input to \textsc{Purify} therefore forces both outputs to copy it. For any input, $\min(p_0,p_1)\le1/2$, so at least one detector bids on its bit and forces a Boolean output.
This proves the required gate relations without any equilibrium condition on players outside the specified neighborhood.

\paragraph{Decoding and positivity.}
Each exceptional primary occurs on at most two gates. Each exceptional auxiliary can affect its own gate and at most three gates sharing a wire with it.
Hence at most $4E$ expanded gates fail. The replacement for each failed original gate contains a failed expanded gate, and the replacements in each copy are disjoint.
Since $r\le12\eta$ and $n\le22G\le44RM$, at most $2112H\eta RM$ original gates fail over all copies.
Choose the rational constant $\eta=\min(1,\delta)/(1+2112H)$. The copy with the fewest violations gives an assignment violating at most $\delta M$ gates.
For this fixed $\eta$, $R$ is bounded by a constant, and the construction has polynomial size.
With three troops there are only $\binom{m+2}{3}$ full allocations per player.
Starting with explicit rational strategies, or decomposing rational flows as in \cref{sec:model}, we can compute every deficit, condition the strategies, and evaluate the gates in polynomial time.

Finally, multiply each player's normalized battlefield values by $1-\eta/4$ and add $\eta/(4m)$ to her value on each of the $m$ battlefields.
All resulting values are positive rationals. Every allocation's payoff changes by at most $\eta/4$, so any ordinary $(\eta/2)$-Nash equilibrium of the positive game is an $\eta$-Nash equilibrium of the original game.
Applying the decoder to the original rows proves hardness with $\eps_0=\eta/2$. Membership follows from~\cite[Thm.~5.2]{bichler2026complexity}.
\end{document}